\documentclass[11pt,a4paper,onecolumn]{article}
\usepackage[T1]{fontenc}
\usepackage{lmodern,amsmath,amssymb,bm,graphicx,dcolumn,microtype}
\usepackage[hmargin=20mm,top=19mm,bottom=21mm,footskip=11mm]{geometry}
\usepackage{titlesec,caption,needspace}
\usepackage[numbers,sort&compress]{natbib}
\titleformat{\section}{\large\bfseries}{\thesection}{.65em}{}
\titleformat{\subsection}{\normalsize\bfseries}{\thesubsection}{.65em}{}
\titlespacing*{\section}{0pt}{12pt plus 3pt minus 3pt}{5pt}
\titlespacing*{\subsection}{0pt}{9pt plus 2pt minus 2pt}{3pt}
\DeclareCaptionFont{plotfont}{\fontsize{9.5}{11.3}\selectfont}
\newenvironment{plotblock}{\par\addvspace{7pt}\noindent
  \begin{minipage}{\linewidth}\captionsetup{type=figure}\centering}
  {\end{minipage}\par\nobreak\vskip 5pt\nobreak\ignorespacesafterend}
\allowdisplaybreaks[3]
\newcommand{\compactmath}{%
  \setlength{\abovedisplayskip}{6pt plus 2pt minus 3pt}%
  \setlength{\belowdisplayskip}{6pt plus 2pt minus 3pt}%
  \setlength{\abovedisplayshortskip}{3pt plus 1pt}%
  \setlength{\belowdisplayshortskip}{4pt plus 2pt minus 2pt}%
  \setlength{\jot}{2pt}}
\usepackage[dvipsnames]{xcolor}
\usepackage[
  colorlinks=true,
  citecolor=Green,
  linkcolor=Green,
  urlcolor=Green
]{hyperref}
\usepackage{refcount}
\newcommand{\splitappnum}[2]{#1(#2)}
\def\printappnum#1#2\stopappnum{\splitappnum{#1}{#2}}
\newcommand{\appref}[1]{\begingroup
  \edef\appvalue{\getrefnumber{#1}}%
  \hyperref[#1]{Appendix~\expandafter\printappnum\appvalue\stopappnum}\endgroup}
\newcommand{\calcsection}[1]{\Needspace{5\baselineskip}\section{#1}\setcounter{equation}{0}%
  \renewcommand{\theequation}{\Alph{section}\arabic{equation}}%
  \renewcommand{\theHequation}{calc.\Alph{section}.\arabic{equation}}}
\begin{document}
\compactmath
\noindent\begin{minipage}{\linewidth}
\centering
{\LARGE\bfseries Krylov complexity in three-field inflation\par}
\vspace{9pt}
{\large Tao Li$^{1*}$, Hai-Bing Fu$^{1}$ and Lei-Hua Liu$^{2}$\par}
\vspace{5pt}
{\small\itshape
$^{1}$Department of Physics, Guizhou Minzu University, Guiyang 550025, China\par
$^{2}$Department of Physics, College of Physics, Mechanical and Electrical Engineering,\\
Jishou University, Jishou 416000, China\par}
\vspace{5pt}
{\footnotesize
\href{mailto:2022700450@stu.jsu.edu.cn}{\texttt{2022700450@stu.jsu.edu.cn}}\par}
\end{minipage}
\par\nobreak\medskip
\noindent\begin{minipage}{\linewidth}
\small\noindent\textbf{Abstract.}\enspace We investigate the quantum dynamics of primordial perturbations in three-field inflation through Krylov complexity. From the quadratic Hamiltonian, we construct a six-mode squeezed state retaining all same-field and cross-field pairings. The Lanczos coefficients and squared commutator response reveal that inflationary squeezing enhances state spreading and dynamical sensitivity within a closed linear operator space, distinguishing expansion-induced instability from sustained chaotic operator growth. We derive Krylov entropy bounds and show that weaker squeezing channels contribute appreciably to quantum entanglement despite the dominance of a single channel in Krylov complexity. The approximate exponential growth of Krylov complexity observed in single-field and coupled two-field inflation persists in three-field inflation. The effective mass hierarchy produces unequal amplification rates, with the fastest growing channel governing the overall growth. These findings demonstrate the robustness of late-time Krylov complexity growth against increasing scalar degrees of freedom and the sensitivity of its channel distribution to field dynamics. They extend the physical interpretation of Krylov complexity from quantifying the overall amplification of quantum fluctuations to resolving the distribution of state spreading among multiple dynamical channels.
\end{minipage}\par
\section{Introduction}
\label{introduction}
Inflation provides a mechanism for generating primordial fluctuations from an early accelerated expansion. Measurements constrain the scalar spectrum, the tensor contribution, and primordial non-Gaussianity, but do not determine the number of scalar degrees of freedom active during inflation \cite{Planck:2018nkj,Planck:2018jri,Planck:2019kim}. A single adiabatic field need not provide a complete description if additional fields contribute fluctuations. Early analyses established how the spectral index, correlated adiabatic and isocurvature modes, and superhorizon transfer depend on the multi-field background \cite{Sasaki:1995aw,Langlois:1999dw,Wands:2002bn,GrootNibbelink:2000vx,GrootNibbelink:2001qt}. The perturbations of several scalar fields are coupled even when their kinetic terms are canonical. Nonlinear and second-order treatments show that the lapse and shift constraints contribute to the fluctuation dynamics, while generalized multi-field actions distinguish adiabatic and entropy directions \cite{Rigopoulos:2005xx,Seery:2005gb,Langlois:2006vv,Langlois:2008mn,Langlois:2008qf}. Reviews and model studies have examined the evolution of curvature and isocurvature perturbations, nonstandard kinetic terms, non-minimal couplings, and covariant field-space formulations \cite{Langlois:2008sg,Choi:2008et,Renaux-Petel:2008wwd,Kaiser:2010yu,Peterson:2010np,Gong:2011uw}. Further work has developed higher-order gauge-invariant perturbations, heavy-mode effects, and the conditions for an adiabatic limit \cite{Tzavara:2011hn,Gao:2012uq,Elliston:2012ab,Tzavara:2013wxa,Renaux-Petel:2014htw}. For more than two fields, the entropy sector has more than one direction. General analyses beyond two fields and an explicit interacting three-field model demonstrate why a two-field truncation does not automatically preserve all mixing channels \cite{Gong:2016qmq,Pinol:2020kvw,Ashoorioon:2025iid}.

The magnitude of this mixing can depend on turns, heavy fields, and the chosen initial trajectory. These mechanisms have been studied through effective theories, turning solutions, and statistical multi-field models \cite{Achucarro:2010da,Achucarro:2012sm,Pi:2012gf,McAllister:2012am,Cespedes:2013rda}. Geometrical destabilization, rapid-turn solutions, scaling attractors, and initial-condition dependence provide further examples of multi-field behavior, although none of these effects is assumed to occur in the benchmark used below \cite{Renaux-Petel:2015mga,Christodoulidis:2019mkj,Christodoulidis:2019jsx,Christodoulidis:2019hhq,Aragam:2020uqi}. Numerical transport methods and curved-field-space calculations offer complementary tools for evolving coupled perturbations and their correlators \cite{Dias:2016rjq,Seery:2016lko,Mulryne:2016mzv,Ronayne:2017qzn,Butchers:2018hds,Garcia-Saenz:2019njm}. Our calculation instead uses the canonical three-field quadratic action and follows the complete Gaussian state of one momentum pair. In particular, off-diagonal entries of its effective mass matrix contain both direct potential couplings and contributions from the gravitational constraints.

Time-dependent backgrounds admit a quantum-optical description of linear fluctuations through squeezed states. Such states encode amplification and correlations between opposite momenta \cite{Albrecht:1992kf,Polarski:1995jg,Lesgourgues:1996jc,Kiefer:1998qe,Martin:2007bw}. Canonical transformations and explicit four-mode constructions provide a route from coupled perturbations to Gaussian state amplitudes \cite{Martin:2015qta,Grain:2019vnq,Colas:2021llj,Agullo:2022ttg,Hsiang:2021kgh}. We fix the canonical variables and reference vacuum through the quadratic Hamiltonian. This choice defines the squeezing strengths $r_{ik}$, their principal occupation probabilities, and the momentum-sector partition used for entropy \cite{Grain:2019vnq,Agullo:2022ttg,Botero:2003wov}. The appropriate language for three interacting fields is a pure six-mode Gaussian state. Symplectic transformations, multi-mode squeezing operators, Gaussian entanglement measures, and mode-wise decompositions supply the mathematical setting \cite{Arvind:1995ab,Qin:2001mms,Botero:2003wov,Serafini:2003ke,Demarie:2012hxi}. Gaussian-state reviews, local-mode normal forms, entropy methods, and differential parametrizations clarify which quantities are invariant under passive field rotations and which depend on the chosen basis \cite{Weedbrook:2011wxo,Serafini:2007qan,Fabre:2019nza,Eisert:2008ur,Lopez-Saldivar:2020nbe}. For a fixed momentum pair, each additional field contributes two modes. In the three-field model of Ref.~\cite{Ashoorioon:2025iid}, the symmetric pairing matrix contains three same-field amplitudes and three cross-field amplitudes. Its principal directions depend on the quantum state. They need not coincide with the adiabatic and entropy directions defined by the background trajectory.

Krylov complexity measures the spread of a quantum state over a specified Krylov basis. Its value therefore depends on the reference state and the basis used to resolve the state. Lanczos coefficients determine the transitions between successive Krylov sectors. Their dependence on the chain index is widely used to study operator growth and quantum chaotic dynamics \cite{Caputa:2021sib,Adhikari:2022whf,Rabinovici:2020ryf,Dymarsky:2021bjq,Rabinovici:2021qqt,Hornedal:2022pkc,Dymarsky:2019elm,Avdoshkin:2019trj,Magan:2020iac}. State-based definitions require the reference state and basis to be specified explicitly \cite{Balasubramanian:2022tpr,Adhikari:2022oxr,Zhai:2024odw}. Early investigations of cosmological complexity explored the effects of nontrivial sound speeds and noncanonical kinetic terms on quantum fluctuations \cite{Liu:2021nzx,Li:2021kfq}. Subsequent studies applied this framework to squeezed curvature perturbations with modified dispersion relations, nontrivial sound speeds and thermal initial states \cite{Li:2023ekd,Li:2024kfm,Li:2024iji,Li:2024ljz,Li:2026uni,Liu:2025caj,Liu:2026mzz}. The evolution of quantum information measures has also been investigated throughout different cosmological epochs \cite{Zhai:2024odw,Liu:2025caj}. Recent extensions include scalar and tensor perturbations in Einstein--Gauss--Bonnet inflation \cite{Li:2026hkn} and gravitational particle production across different inflationary exit scenarios \cite{Li:2026uni}. The coupled curvature--entropy four-mode construction further extends the investigation of circuit complexity and Krylov complexity to two-field inflation~\cite{Li:2026cry,Li:2026cgb}. The introduction of a third scalar field provides an additional entropy direction and new inter-field pairing channels. This raises a natural question concerning the distribution of quantum fluctuations. Can we distinguish three occupied channels from two when one channel dominates the total Krylov complexity? We address this question by deriving an entropy bound at fixed Krylov complexity. The bound exploits the different dependence of Krylov complexity and entropy on the squeezing strengths. We also compare the instantaneous vacuum Lanczos chain with the commutator chain of a linear field probe. This comparison distinguishes the amplification of quantum fluctuations from the growth of the operator space generated by the Hamiltonian.

The remainder of this paper is organized as follows. In Sec.~\ref{sec:three_field_hamiltonian}, we introduce the interacting three-field inflationary model and derive the quadratic action for scalar perturbations. We then construct the six-mode Hamiltonian and investigate the evolution of the effective mass matrix across horizon exit. In Sec.~\ref{sec:six_mode_squeezing_evolution}, we construct the general six-mode squeezed vacuum and derive the coupled evolution equations for the squeezing strengths, squeezing angles and inter-field mixing parameters. In Sec.~\ref{sec:three_field_krylov}, we investigate the evolution of Krylov complexity and Krylov entropy and examine the contributions of the three principal squeezing channels. We further derive the Krylov entropy bounds and study the Lanczos coefficients and squared commutator response to characterize quantum state spreading and operator growth. In Sec.~\ref{sec:kinematic_three_field}, we recover the two-field and single-field limits to verify the consistency
of the three-field framework. Finally, we summarize our main results in Sec.~\ref{sec:conclusions_outlook}. The detailed derivations are presented in the appendices.

\section{Three-field inflation and the quadratic Hamiltonian}
\label{sec:three_field_hamiltonian}

\subsection{Three-field action and its explicit expansion}

In multi-field inflation, the background evolution is determined by the collective dynamics of several scalar fields. The interactions among these fields can modify the inflationary trajectory and induce correlations between their perturbations. In contrast to two-field inflation, a three-field system contains one adiabatic direction and two independent entropy directions. This additional degree of freedom allows for a richer coupling structure among the perturbations and provides a natural extension of the four-mode squeezed state to a six-mode squeezed state. In this work, we consider the interacting three-field inflationary model introduced in \cite{Ashoorioon:2025iid}. The model consists of three real scalar fields $\phi$, $\chi$, and $\sigma$ with canonical kinetic terms and a flat field-space metric. Each scalar field has its own self-interaction potential. The three fields are directly coupled through the pairwise interactions $\phi^2\chi^2$, $\phi^2\sigma^2$, and $\chi^2\sigma^2$. These interactions contribute to both the homogeneous background evolution and the effective mass matrix of the field perturbations. Additional couplings arise from the gravitational constraints at the perturbative level. The resulting coupled system provides a suitable framework for investigating how inter-field mixing affects the squeezing parameters and Krylov complexity during inflation.

We adopt the metric signature $(-,+,+,+)$ and retain the reduced Planck mass $M_{\rm Pl}$ explicitly throughout the calculation. We denote the coupling constant by $g_{\rm int}$ instead of $g$ in \cite{Ashoorioon:2025iid} to distinguish it from the determinant of the spacetime metric. The total action describing gravity and the three interacting scalar fields is given by
\begin{equation}
    \begin{split}
        S =\int d^{4}x\,\sqrt{-g}\Bigg[\frac{M_{\rm Pl}^{2}}{2}R-\frac{1}{2}g^{\mu\nu}\partial_{\mu}\phi\partial_{\nu}\phi-\frac{1}{2}g^{\mu\nu}\partial_{\mu}\chi\partial_{\nu}\chi-\frac{1}{2}g^{\mu\nu}\partial_{\mu}\sigma\partial_{\nu}\sigma-V(\phi,\chi,\sigma)\Bigg]+S_{\rm GHY},
\label{eq:complete_three_field_action}
    \end{split}
\end{equation}
where $R$ is the four-dimensional Ricci scalar and $g=\det(g_{\mu\nu})$ is the determinant of the spacetime metric. The first term represents the Einstein--Hilbert action, which governs the gravitational dynamics of the inflationary background. The Gibbons--Hawking--York boundary term $S_{\rm GHY}$ cancels the boundary contributions involving normal derivatives of the metric variation and ensures a well-defined variational principle under Dirichlet boundary conditions. Together, these two terms constitute the gravitational action used in the subsequent Arnowitt--Deser--Misner decomposition. The three kinetic terms describe the canonical dynamics of the scalar fields $\phi$, $\chi$, and $\sigma$. Their diagonal structure corresponds to a flat field-space metric $\mathcal G_{IJ}=\delta_{IJ}$, where $I,J\in\{\phi,\chi,\sigma\}$. All three scalar fields are minimally coupled to gravity and share the same spacetime geometry. The scalar potential $V(\phi,\chi,\sigma)$ determines the potential energy of the system and governs the interactions among the three fields. Its first derivatives enter the background equations of motion, while its second derivatives contribute to the effective mass matrix of the field perturbations. In particular, the mixed derivatives $V_{,\phi\chi}$, $V_{,\phi\sigma}$, and $V_{,\chi\sigma}$ describe the direct couplings between different scalar perturbations. These couplings contribute to the cross-field pairing terms in the quadratic Hamiltonian and subsequently affect the evolution of the six-mode squeezed state. For the interacting three-field inflationary model considered in this work, the scalar potential consists of three self-interaction terms and three pairwise interaction terms and takes the following form
\begin{equation}
    \begin{split}
        V(\phi,\chi,\sigma)&=\frac{\lambda_{\phi}}{4}\phi^{6}-\frac{\lambda_{\phi}\mu_{\phi}}{2}\phi^{4}+\frac{\lambda_{\phi}\mu_{\phi}^{2}}{4}\phi^{2}
+\frac{\lambda_{\chi}}{4}\chi^{6}-\frac{\lambda_{\chi}\mu_{\chi}}{2}\chi^{4}+\frac{\lambda_{\chi}\mu_{\chi}^{2}}{4}\chi^{2}\\
&+
\frac{\lambda_{\sigma}}{4}\sigma^{6}-\frac{\lambda_{\sigma}\mu_{\sigma}}{2}\sigma^{4}+\frac{\lambda_{\sigma}\mu_{\sigma}^{2}}{4}\sigma^{2}
+g_{\rm int}\phi^{2}\chi^{2}+g_{\rm int}\phi^{2}\sigma^{2}+g_{\rm int}\chi^{2}\sigma^{2}.
\label{eq:fully_expanded_potential}
    \end{split}
\end{equation}
The potential consists of three single-field self-interaction sectors and three pairwise interaction terms. The terms proportional to $\lambda_{\phi}$, $\lambda_{\chi}$, and $\lambda_{\sigma}$ determine the self-interaction potentials of $\phi$, $\chi$, and $\sigma$, respectively, while $\mu_{\phi}$, $\mu_{\chi}$, and $\mu_{\sigma}$ set the corresponding characteristic field scales. The remaining terms, $g_{\rm int}\phi^{2}\chi^{2}$, $g_{\rm int}\phi^{2}\sigma^{2}$, and $g_{\rm int}\chi^{2}\sigma^{2}$, describe direct pairwise interactions between the three fields. No independent interaction involving all three fields simultaneously, such as a $\phi\chi\sigma$ vertex, is included.
The coupling $g_{\rm int}$ is dimensionless. Each $\mu_I$ has mass dimension two and each $\lambda_I$ has mass dimension minus two. For a spatially flat expanding universe, let $H=\dot a/a$ and $(\bar\varphi_\phi,\bar\varphi_\chi,\bar\varphi_\sigma)=(\bar\phi,\bar\chi,\bar\sigma)$. The homogeneous equations are
\begin{equation}
    \begin{split}
\ddot{\bar\varphi}_I+3H\dot{\bar\varphi}_I+V_{,I}=0,~~
3M_{\rm Pl}^2H^2=V+\frac12\sum_I\dot{\bar\varphi}_I^2,~~
\dot H=-\frac{1}{2M_{\rm Pl}^2}\sum_I\dot{\bar\varphi}_I^2,
    \end{split}
    \label{eq:friedmann_first}
\end{equation}
where the scalar potential and its derivatives are evaluated along the homogeneous background trajectory. The Klein--Gordon equations describe the evolution of the three scalar fields under the combined effects of Hubble friction and the potential gradients. The inter-field interactions enter through $V_{,I}$ and couple the background evolution of the three fields. The Friedmann equations relate the expansion rate to the total energy density of the scalar fields and determine its time variation through their kinetic energies. The evolution of the inflationary background is characterized by the Hubble slow-roll parameter $\epsilon_H=-\dot H/H^2$, where $\epsilon_H<1$ corresponds to accelerated expansion and $\epsilon_H=1$ determines the end of inflation.

In the spatially flat gauge the gauge-invariant field perturbations are $Q_I=\delta\varphi_I$. We write the lapse as $N=1+\alpha$ and the shift as $N_i=\partial_i\beta$. The spatial metric is $h_{ij}=a^2\delta_{ij}$. The potential expansion in \appref{eq:potential_quadratic_expansion} supplies the direct couplings. The quadratic action in \appref{eq:quadratic_action_before_constraints} also includes the metric constraints \cite{Langlois:2008mn,Gong:2011uw}. Neither $\alpha$ nor $\beta$ has a kinetic term. We contract spatial indices with $\delta^{ij}$ and write $\partial^2=\delta^{ij}\partial_i\partial_j$. The potential in Eq.~\eqref{eq:fully_expanded_potential} gives
\begin{equation}
    \begin{split}
&V_{,I}=\frac{\lambda_I}{2}\bar\varphi_I
\bigg(3\bar\varphi_I^4-4\mu_I\bar\varphi_I^2+\mu_I^2\bigg)
+2g_{\rm int}\bar\varphi_I\sum_{K\ne I}\bar\varphi_K^2,~~~V_{,IJ}=V_{,JI}=4g_{\rm int}\bar\varphi_I\bar\varphi_J,\\
&V_{,II}=\frac{\lambda_I}{2}
\bigg(15\bar\varphi_I^4-12\mu_I\bar\varphi_I^2+\mu_I^2\bigg)
+2g_{\rm int}\sum_{K\ne I}\bar\varphi_K^2,\qquad (I\ne J),
    \end{split}
    \label{eq:potential_derivatives_indexed}
\end{equation}
where $I,J,K\in\{\phi,\chi,\sigma\}$ and only $K$ is summed. All derivatives are evaluated on the homogeneous background. The gradient couples the field perturbations to the lapse. The diagonal Hessian entries give the potential contribution to each effective mass. The mixed derivatives describe direct coupling between distinct perturbations. The full component expressions are given in \appref{app:potential_derivatives_full}.

In the ADM formalism, the lapse function determines the proper time separation between neighboring spatial hypersurfaces. The shift vector describes the spatial displacement of the coordinates between these hypersurfaces. Their perturbations $\alpha$ and $\beta$ enter the quadratic action without time derivatives. They therefore act as nondynamical variables that impose the linearized gravitational constraints. Varying the quadratic action with respect to $\beta$ yields the momentum constraint
\begin{equation}
    \begin{split}
        \alpha=\frac{\dot{\bar\phi}Q_{\phi}
        +\dot{\bar\chi}Q_{\chi}
        +\dot{\bar\sigma}Q_{\sigma}}
        {2M_{\rm Pl}^{2}H},
    \label{eq:lapse_constraint}
    \end{split}
\end{equation}
where the numerator represents the projection of the field perturbations along the background field velocity.
This projection determines the adiabatic component of the field perturbations. The momentum constraint therefore relates the lapse perturbation to the collective motion of the three scalar fields. A purely entropy perturbation is orthogonal to the background trajectory and gives no direct contribution to $\alpha$ at linear order in the spatially flat gauge. The time evolution of the lapse perturbation follows from the coupled dynamics of the background fields and their perturbations. Variation of the quadratic action with respect to $\alpha$ gives the Hamiltonian constraint, which determines the scalar shift perturbation as
\begin{equation}
    \begin{split}
        \frac{\partial^{2}\beta}{a^{2}}=-\frac{1}{2M_{\rm Pl}^{2}H}\bigg(
        \dot{\bar\phi}\dot Q_{\phi}  +\dot{\bar\chi}\dot Q_{\chi} +\dot{\bar\sigma}\dot Q_{\sigma}+V_{,\phi}Q_{\phi}+V_{,\chi}Q_{\chi} +V_{,\sigma}Q_{\sigma}\bigg)
        -\frac{V(\bar\phi,\bar\chi,\bar\sigma)}{M_{\rm Pl}^{2}H}\alpha,
    \label{eq:shift_constraint}
    \end{split}
\end{equation}
where $\partial^{2}=\delta^{ij}\partial_i\partial_j$ is the spatial Laplacian in comoving coordinates. The terms involving $\dot Q_I$ describe the contribution of the perturbed field velocities to the kinetic energy density. The terms proportional to $V_{,I}Q_I$ represent the linear perturbation of the potential energy density. The last term contains the contribution of the lapse perturbation after using the background Friedmann equation. The Hamiltonian constraint thus relates the scalar shift to the energy density perturbations of the three-field system and the perturbation of the local proper time.  The two gravitational constraints allow us to eliminate $\alpha$ and $\beta$ from the quadratic action. Since the lapse perturbation depends on a linear combination of all three field perturbations, its substitution generates additional couplings between different fields. These gravitational couplings depend on the background field velocities and their time evolution. They can remain nonzero even when the mixed derivatives of the scalar potential vanish. Consequently, the effective mass matrix contains contributions from both the direct potential interactions and the gravitational constraints.

Substituting Eqs.~\eqref{eq:lapse_constraint} and~\eqref{eq:shift_constraint} into the quadratic action, using the background equations of motion, and integrating by parts, we obtain the reduced quadratic action for the three dynamical scalar perturbations
\begin{equation}
    \begin{split}
        S^{(2)}=&\frac{1}{2}\int dt\,d^{3}x\,a^{3}\Bigg[\dot Q_{\phi}^{\,2}+\dot Q_{\chi}^{\,2}+\dot Q_{\sigma}^{\,2}
-\frac{\partial_{i}Q_{\phi}\partial_{i}Q_{\phi}+\partial_{i}Q_{\chi}\partial_{i}Q_{\chi}+\partial_{i}Q_{\sigma}\partial_{i}Q_{\sigma}}{a^{2}}\\
&-
\mathcal{C}_{\phi\phi}Q_{\phi}^{2}-\mathcal{C}_{\chi\chi}Q_{\chi}^{2}-\mathcal{C}_{\sigma\sigma}Q_{\sigma}^{2}-
2\mathcal{C}_{\phi\chi}Q_{\phi}Q_{\chi}-2\mathcal{C}_{\phi\sigma}Q_{\phi}Q_{\sigma}-2\mathcal{C}_{\chi\sigma}Q_{\chi}Q_{\sigma}\Bigg].
\label{eq:fully_expanded_quadratic_action}
    \end{split}
\end{equation}
The kinetic and gradient matrices in Eq.~\eqref{eq:fully_expanded_quadratic_action} are diagonal and canonically normalized. All nontrivial effects of the background evolution, the potential curvature, the direct field interactions, and the gravitational constraints are collected in the symmetric effective mass matrix $\mathcal C_{IJ}$. Its diagonal entries determine the effective masses of the three perturbations, whereas its off-diagonal entries describe their linear mixing. The effective mass matrix can be written in the general form
\begin{equation}
    \begin{split}
\mathcal C_{IJ}={}&V_{,IJ}-\frac{1}{a^{3}M_{\rm Pl}^{2}}\frac{d}{dt}\left(
\frac{a^{3}}{H}\dot{\bar\varphi}_{I}\dot{\bar\varphi}_{J}\right),
\quad I,J\in\{\phi,\chi,\sigma\}.
\label{eq:general_effective_mass_matrix}
    \end{split}
\end{equation}
where the first term in Eq.~\eqref{eq:general_effective_mass_matrix} is the Hessian of the potential and contains both the single-field potential curvatures and the direct pairwise interactions. The second term is a gravitational correction generated by eliminating the lapse and shift. It depends on the background field velocities and may produce off-diagonal mixing even when the mixed potential derivative $V_{,IJ}$ vanishes. For the three-field system, it is useful to collect the diagonal and off-diagonal entries into two indexed expressions. With no summation over the repeated index in the first line, they read
\begin{equation}
    \begin{split}
\mathcal C_{II}={}&V_{,II}+\frac{3\dot{\bar\varphi}_{I}^{\,2}}{M_{\rm Pl}^{2}}
+\frac{2\dot{\bar\varphi}_{I}V_{,I}}{M_{\rm Pl}^{2}H}
-\frac{\dot{\bar\varphi}_{I}^{\,2}}{2M_{\rm Pl}^{4}H^{2}}
\sum_{K=\phi,\chi,\sigma}\dot{\bar\varphi}_{K}^{\,2},
\end{split}
\label{eq:compact_diagonal_effective_mass}
\end{equation}
The three diagonal entries are obtained by setting $I=\phi$, $\chi$, and $\sigma$, respectively. The three independent off-diagonal entries are written in the same indexed form,
\begin{equation}
    \begin{split}
\mathcal C_{IJ}={}&V_{,IJ}+\frac{3\dot{\bar\varphi}_{I}\dot{\bar\varphi}_{J}}{M_{\rm Pl}^{2}}
+\frac{\dot{\bar\varphi}_{I}V_{,J}+\dot{\bar\varphi}_{J}V_{,I}}{M_{\rm Pl}^{2}H}
-\frac{\dot{\bar\varphi}_{I}\dot{\bar\varphi}_{J}}{2M_{\rm Pl}^{4}H^{2}}
\sum_{K=\phi,\chi,\sigma}\dot{\bar\varphi}_{K}^{\,2},
\end{split}
\label{eq:compact_offdiagonal_effective_mass}
\end{equation}
where $I\ne J$ and $\mathcal C_{IJ}=\mathcal C_{JI}$. The diagonal entries are given in \appref{eq:Cphiphi} to \appref{eq:Csigmasigma}. The mixed entries are given in \appref{eq:Cphichi} to \appref{eq:Cchisigma}.

To investigate the effects of the effective mass hierarchy on the evolution of coupled scalar perturbations, we adopt the scalar potential of Ref.~\cite{Ashoorioon:2025iid} with an independent set of model parameters. In reduced Planck units, we choose $(\mu_\phi,\mu_\chi,\mu_\sigma)=(200,100,50)$, $(\lambda_\phi,\lambda_\chi,\lambda_\sigma)=(1.0\times10^{-17},9.4\times10^{-14},1.8\times10^{-13})$ and $g_{\rm int}=5\times10^{-19}$. We introduce the e-folding variable $n=\log a$, where $\log$ denotes the natural logarithm throughout. At $n_i=-80$, the initial field values are $(\bar\phi_i,\bar\chi_i,\bar\sigma_i)\simeq(38.3,10.8,7.9)$, and their initial velocities are determined by the slow-roll relation $d\bar\varphi_I/dn=-M_{\rm Pl}^2V_{,I}/V$. The exact background equations are subsequently evolved until $\epsilon_H=1$, which determines the end of inflation. The conformal time is obtained by integrating $d\eta/dn=e^{-n}/H(n)$ backward from $\eta(n_{\rm end})=0$. We choose the reference mode $k=e^{-55}H(-55)$ and initialize the perturbations in the adiabatic vacuum at $n=-60$. The evolution is followed until $n=-50.5$ using the horizontal variable $x=-\log(-k\eta)$, with horizon exit at $x_*\simeq-0.02$. To examine the relative importance of the effective masses and inter-field couplings, we normalize the effective mass matrix $\mathcal C_{IJ}$ by $H^2$. Its diagonal elements contribute to the effective frequencies of the individual perturbations, while its off-diagonal elements describe the mixing induced by the scalar potential and gravitational constraints. Their evolution determines the time-dependent coefficients of the quadratic Hamiltonian and provides the basis for investigating the subsequent six-mode squeezing dynamics.

\begin{plotblock}
    \centering
    \includegraphics[width=.86\linewidth]{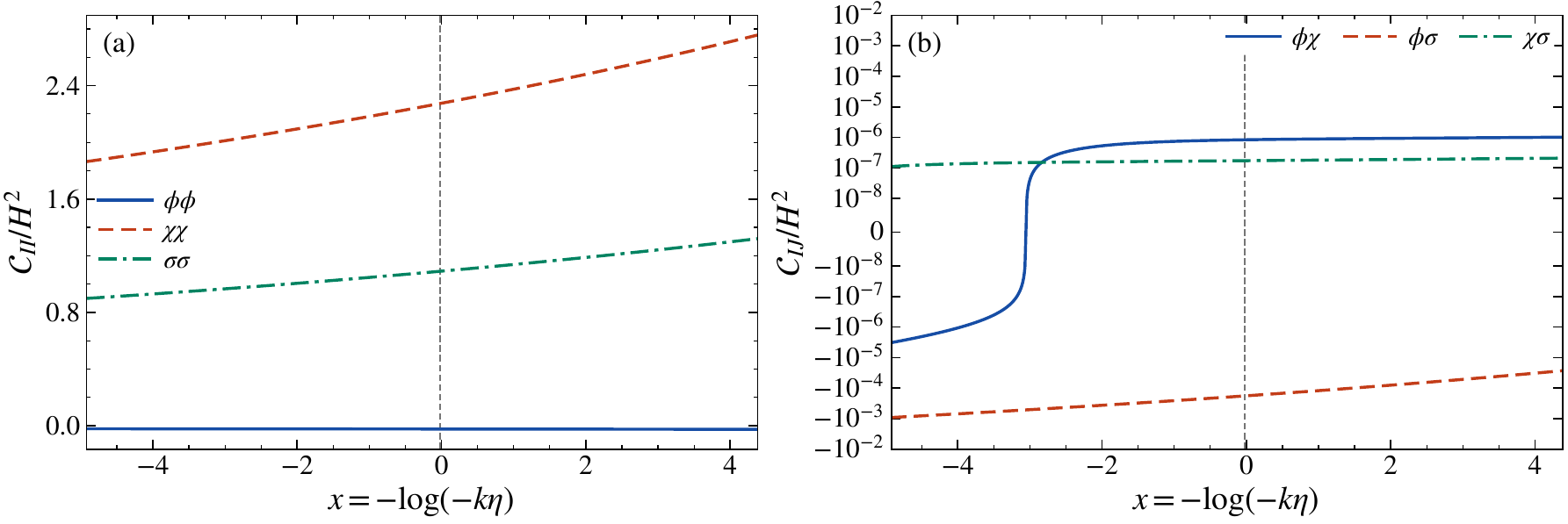}
    \caption{Effective mass matrix in units of $H^2$ in the original field basis. Panel (a) shows the diagonal entries on a linear scale. Panel (b) uses a symmetric logarithmic scale to resolve the sign change of $\mathcal C_{\phi\chi}$ and the hierarchy among the mixing terms. The vertical line marks horizon exit.}
    \label{fig:effective_mass_evolution}
\end{plotblock}

Fig.~\ref{fig:effective_mass_evolution}(a) shows that $\mathcal C_{\phi\phi}$ stays negative on both sides of horizon exit. The other two diagonal entries remain positive. Their effect on the canonical perturbations follows from $\Omega_{II}^2/(aH)^2=(k/aH)^2-(2-\epsilon_H)+\mathcal C_{II}/H^2$. The gradient term dominates deep inside the horizon. As it decreases, the negative mass correction lowers the squared frequency in the $\phi$ direction. The positive corrections in the $\chi$ and $\sigma$ directions oppose the expansion term. These are diagonal entries in the field basis rather than eigenfrequencies. The off-diagonal terms $\Omega_{IJ}^2=a^2\mathcal C_{IJ}$ couple different perturbations. Each receives contributions from the potential Hessian and the gravitational constraints in Eq.~\eqref{eq:general_effective_mass_matrix} \cite{Langlois:2008mn,Gong:2011uw,Ashoorioon:2025iid}. In Fig.~\ref{fig:effective_mass_evolution}(b), the $\phi$--$\sigma$ entry has the largest magnitude. The $\phi$--$\chi$ entry changes sign when its two contributions cancel. These entries determine the coefficients of field conversion and cross-field pairing in the Hamiltonian.

With $dt=a\,d\eta$, the canonical variables are $v_I=aQ_I$. A prime denotes $d/d\eta$. Integrating the mixed kinetic term by parts yields
\begin{equation}
    \begin{split}
S_v^{(2)}&=\frac12\int d\eta\,d^3x\,
\bigg[v'{}^Tv'-(\partial_i v)^T(\partial_i v)
-v^T\bigg(a^2\mathcal C-\frac{a''}{a}\mathbb I_3\bigg)v\bigg],
    \end{split}
    \label{eq:canonical_v_action}
\end{equation}
where $v=(v_\phi,v_\chi,v_\sigma)^T$ is the vector of the canonically normalized field perturbations and $\mathbb I_3$ denotes the $3\times3$ identity matrix in field space. The prime denotes differentiation with respect to conformal time $\eta$.
The term $a''/a=a^2H^2(2-\epsilon_H)$ arises from the time-dependent rescaling of the field perturbations. It contributes equally to the three diagonal components of the effective mass term without introducing additional inter-field mixing. For an eigenvalue $\lambda_s(\mathcal C)$ of the effective mass matrix satisfying $|\lambda_s(\mathcal C)|\ll H^2(2-\epsilon_H)$, the expansion term dominates the corresponding mass correction. The canonical momentum conjugate to $v$ is given by $\pi=\partial\mathcal L_v^{(2)}/\partial v'=v'$. Performing the Legendre transformation, we obtain the
quadratic Hamiltonian
\begin{equation}
    \begin{split}
H_v^{(2)}&=\frac12\int d^3x\,
\bigg[\pi^T\pi+(\partial_i v)^T(\partial_i v)
+v^T\bigg(a^2\mathcal C-\frac{a''}{a}\mathbb I_3\bigg)v\bigg].
    \end{split}
    \label{eq:canonical_v_hamiltonian}
\end{equation}
Next we use the Fourier convention $\hat v_{A}(\eta,\bm{x}) =\int d^{3}k\,(2\pi)^{-3}\hat v_{A,\bm{k}}(\eta) e^{i\bm{k}\cdot\bm{x}}$ for $A\in\{\phi,\chi,\sigma\}$. Reality requires $\hat v_{A,\bm{k}}^{\dagger}=\hat v_{A,-\bm{k}}$. Canonical quantization then gives $[\hat v_{A,\bm{k}},\hat\pi_{B,\bm{p}}] =i(2\pi)^{3}\delta_{AB}\delta^{(3)}(\bm{k}+\bm{p})$. For $k=|\bm{k}|>0$, the field and momentum operators become
\begin{equation}
    \begin{split}
        &\hat v_{\phi,\bm{k}}=\frac{1}{\sqrt{2k}}\left(\hat a_{\phi,\bm{k}}+\hat a_{\phi,-\bm{k}}^{\dagger}\right),~~
\hat\pi_{\phi,\bm{k}}=-i\sqrt{\frac{k}{2}}\left(\hat a_{\phi,\bm{k}}-\hat a_{\phi,-\bm{k}}^{\dagger}\right),~~
\hat v_{\chi,\bm{k}}=\frac{1}{\sqrt{2k}}\left(\hat a_{\chi,\bm{k}}+\hat a_{\chi,-\bm{k}}^{\dagger}\right),\\&
\hat\pi_{\chi,\bm{k}}=-i\sqrt{\frac{k}{2}}\left(\hat a_{\chi,\bm{k}}-\hat a_{\chi,-\bm{k}}^{\dagger}\right),~~
\hat v_{\sigma,\bm{k}}=\frac{1}{\sqrt{2k}}\left(\hat a_{\sigma,\bm{k}}+\hat a_{\sigma,-\bm{k}}^{\dagger}\right),~~
\hat\pi_{\sigma,\bm{k}}=-i\sqrt{\frac{k}{2}}\left(\hat a_{\sigma,\bm{k}}-\hat a_{\sigma,-\bm{k}}^{\dagger}\right).
    \end{split}
\end{equation}
These definitions imply $[\hat a_{I,\bm{k}},\hat a_{J,\bm{p}}^{\dagger}] =(2\pi)^{3}\delta_{IJ}\delta^{(3)}(\bm{k}-\bm{p})$. Commutators of two annihilators or two creators vanish. For a real field the two momentum sectors must not be counted twice. We therefore write $\hat H_{v}^{(2)} =\int_{\mathbb{R}^{3}_{+}}d^{3}k\,(2\pi)^{-3} \hat H_{\{\bm{k},-\bm{k}\}}$. The domain $\mathbb{R}^{3}_{+}$ contains one member of each $\{\bm{k},-\bm{k}\}$ pair. The explicit six-mode Hamiltonian is given in \appref{app:bare_six_mode_hamiltonian}. Its number-conserving terms describe mode conversion, while its pairing terms create opposite-momentum quanta. The scalar number $1$ in each diagonal sector of \appref{app:bare_six_mode_hamiltonian} is the sum of the two zero-point contributions, $1/2+1/2$, associated with the modes $\bm{k}$ and $-\bm{k}$. It is not a field-space identity matrix. It is removed if the Hamiltonian is normal ordered.

The terms $\hat a_{A,\bm{k}}\hat a_{A,-\bm{k}}$ and their Hermitian conjugates generate ordinary two-mode squeezing within each field. The terms proportional to $\mathcal{C}_{\phi\chi}$, $\mathcal{C}_{\phi\sigma}$, and $\mathcal{C}_{\chi\sigma}$ generate both inter-field mode conversion and inter-field pair creation. Consequently, the state generated by \appref{app:bare_six_mode_hamiltonian} is a six-mode Gaussian state. It cannot in general be represented as a product of three independent two-mode squeezed states of the original fields. Spatial translation invariance requires the total comoving momentum of each created pair to vanish. For three interacting scalar fields, each momentum sector contains three annihilation operators associated with the individual field perturbations. To describe the coupling between the opposite-momentum sectors, we introduce the operator vectors
\begin{equation}
    \begin{split}
\hat{\boldsymbol a}_{+,\bm{k}}= \left(\hat a_{\phi,\bm{k}},\hat a_{\chi,\bm{k}}, \hat a_{\sigma,\bm{k}}\right)^{T}, \hat{\boldsymbol a}_{-,\bm{k}}= \left(\hat a_{\phi,-\bm{k}},\hat a_{\chi,-\bm{k}}, \hat a_{\sigma,-\bm{k}}\right)^{T}.
    \end{split}
\end{equation}
where the subscripts $+$ and $-$ denote the momentum sectors $\bm{k}$ and $-\bm{k}$, respectively. The quadratic Hamiltonian contains both number-conserving terms and pair-creation and annihilation terms. The coefficients of the latter define the squeezing matrix $\mathcal B_{\bm{k}}$. Its six independent components are given by
\begin{equation}
    \begin{split}
&\mathcal B_{\phi\phi,\bm{k}}= \frac{a^{2}\mathcal{C}_{\phi\phi}-a''/a}{2k},~~
\mathcal B_{\chi\chi,\bm{k}}= \frac{a^{2}\mathcal{C}_{\chi\chi}-a''/a}{2k},~~
\mathcal B_{\sigma\sigma,\bm{k}}= \frac{a^{2}\mathcal{C}_{\sigma\sigma}-a''/a}{2k},\\&
\mathcal B_{\phi\chi,\bm{k}}= \frac{a^{2}\mathcal{C}_{\phi\chi}}{2k},
~~~~~~~~~~~~\mathcal B_{\phi\sigma,\bm{k}}= \frac{a^{2}\mathcal{C}_{\phi\sigma}}{2k},
~~~~~~~~~~~~\mathcal B_{\chi\sigma,\bm{k}}= \frac{a^{2}\mathcal{C}_{\chi\sigma}}{2k}.
\label{eq:explicit_six_squeezing_kernels}
    \end{split}
\end{equation}
where the diagonal components describe the squeezing of opposite-momentum modes belonging to the same field. They receive contributions from both the effective masses and the expansion of the Universe. The off-diagonal components describe the creation and annihilation of pairs belonging to different fields. Their magnitudes are determined by the corresponding off-diagonal effective masses. The number-conserving matrix $\mathcal A_{\bm{k}}$ governs the phase evolution of individual modes and the conversion between different field modes with the same momentum. Its components satisfy $\mathcal A_{IJ,\bm{k}}=k\delta_{IJ}+\mathcal B_{IJ,\bm{k}}$. The two coefficient matrices therefore take the form
\begin{equation}
    \begin{split}
\mathcal A_{\bm{k}}=
\begin{pmatrix}
k+\mathcal B_{\phi\phi,\bm{k}}&\mathcal B_{\phi\chi,\bm{k}}&\mathcal B_{\phi\sigma,\bm{k}}\\
\mathcal B_{\phi\chi,\bm{k}}&k+\mathcal B_{\chi\chi,\bm{k}}&\mathcal B_{\chi\sigma,\bm{k}}\\
\mathcal B_{\phi\sigma,\bm{k}}&\mathcal B_{\chi\sigma,\bm{k}}&k+\mathcal B_{\sigma\sigma,\bm{k}}
\end{pmatrix},~~
\mathcal B_{\bm{k}}=
\begin{pmatrix}
\mathcal B_{\phi\phi,\bm{k}}&\mathcal B_{\phi\chi,\bm{k}}&\mathcal B_{\phi\sigma,\bm{k}}\\
\mathcal B_{\phi\chi,\bm{k}}&\mathcal B_{\chi\chi,\bm{k}}&\mathcal B_{\chi\sigma,\bm{k}}\\
\mathcal B_{\phi\sigma,\bm{k}}&\mathcal B_{\chi\sigma,\bm{k}}&\mathcal B_{\sigma\sigma,\bm{k}}
\end{pmatrix}.
\label{eq:explicit_A_and_B_matrices}
    \end{split}
\end{equation}
where both matrices are real and symmetric as a consequence of the symmetry of the effective mass matrix. The equality of their off-diagonal components indicates that the same inter-field coupling contributes to both
mode conversion and cross-field squeezing. Using these matrices, the six-mode Hamiltonian in \appref{app:bare_six_mode_hamiltonian} can be expressed as
\begin{equation}
    \begin{split}
\hat H_{\{\bm{k},-\bm{k}\}}= \hat{\boldsymbol a}_{+,\bm{k}}^{\dagger}\mathcal A_{\bm{k}}\hat{\boldsymbol a}_{+,\bm{k}}+\hat{\boldsymbol a}_{-,\bm{k}}^{\dagger}
\mathcal A_{\bm{k}}\hat{\boldsymbol a}_{-,\bm{k}}+\hat{\boldsymbol a}_{+,\bm{k}}^{T}\mathcal B_{\bm{k}}\hat{\boldsymbol a}_{-,\bm{k}}
+\hat{\boldsymbol a}_{+,\bm{k}}^{\dagger}\mathcal B_{\bm{k}}\hat{\boldsymbol a}_{-,\bm{k}}^{\dagger T}+\operatorname{Tr}\mathcal A_{\bm{k}}.
\label{eq:matrix_form_six_mode_hamiltonian}
    \end{split}
\end{equation}
where the first two terms describe the number-conserving evolution within each momentum sector. The third and fourth terms describe the annihilation and creation of opposite-momentum pairs, respectively. These terms generate quantum correlations between the two momentum sectors and drive the evolution of the six-mode squeezed state. The trace term $\operatorname{Tr}\mathcal A_{\bm{k}}$ represents the zero-point contribution of the three field pairs and affects only the overall phase of the state. This matrix representation provides the starting point
for deriving the coupled evolution equations of the six-mode squeezed state.

\section{Construction and evolution of the six-mode squeezed state}
\label{sec:six_mode_squeezing_evolution}

\subsection{Correlated pairs in the original field basis}

In single-field inflation, the time dependence of the inflationary background leads to a time-dependent effective frequency of the canonical perturbation. The corresponding quadratic Hamiltonian contains both number-conserving and pair-creation terms \cite{Albrecht:1992kf}. Spatial translation invariance requires the two excitations created from the vacuum to carry opposite momenta. Consequently, the quantum evolution of each momentum sector $\{\bm{k},-\bm{k}\}$ can be described by a two-mode squeezed vacuum \cite{Martin:2015qta}. The squeezing strength characterizes the amplification of quantum fluctuations, while the squeezing angle determines the relative phase between successive pair-number states \cite{Albrecht:1992kf,Martin:2015qta}. In the four-mode squeezed state of Ref.~\cite{Colas:2021llj}, mode conversion and cross-field pairing preserve equal total occupations in the two momentum sectors. The occupations of an individual field can nevertheless differ between sectors. In three-field inflation, the two entropy perturbations can mix with each other as well as with the adiabatic perturbation.

We extend Ref.~\cite{Colas:2021llj} to three fields at each of the two opposite momenta.
The quadratic Hamiltonian in Eq.~\eqref{eq:matrix_form_six_mode_hamiltonian} preserves the Gaussian character of the vacuum. Spatial homogeneity excludes displacements for $k\ne0$. The pair-creation operators $\hat a_{I,\bm{k}}^\dagger\hat a_{J,-\bm{k}}^\dagger$ give nine ordered pairing combinations, including three same-field and six cross-field contributions. Parity symmetry
relates the two momentum assignments of each mixed pair, leaving six independent complex pairing amplitudes. The corresponding canonical transformations form a representation of $Sp(6,\mathbb R)$, whose subgroup $U(3)$ preserves the vacuum up to an overall phase. The resulting pure Gaussian states are therefore parametrized by the quotient space $Sp(6,\mathbb R)/U(3)$ with $21-9=12$ independent real parameters \cite{Colas:2021llj,Weedbrook:2011wxo}. At each conformal time, the general six-mode squeezed vacuum can be constructed by applying a single multi-mode squeezing operator to the initial vacuum
\begin{equation}
    \begin{split}
\hat{\mathcal S}_{6,\bm k}=\exp\bigg[\sum_{I,J}\big(
\Lambda_{IJ,\bm k}^*\hat a_{I,\bm k}\hat a_{J,-\bm k}
-\Lambda_{IJ,\bm k}\hat a_{I,\bm k}^\dagger\hat a_{J,-\bm k}^\dagger\big)\bigg],
~~|\Psi_{6,\bm k}\rangle=e^{i\gamma_{\bm k}}\hat{\mathcal S}_{6,\bm k}|0\rangle,
    \end{split}
    \label{eq:original_field_six_mode_operator}
\end{equation}
where $\gamma_{\bm k}$ is the overall phase  and the symmetric generator $\Lambda_{\bm k}$ contains the accumulated effect of the Hamiltonian. In particular, the rotations generated by $\mathcal A_{\bm k}$ change the field content of pairs created at earlier times. The operator above prepares the state from the vacuum. Its action on an arbitrary excited state need not coincide with the time-ordered evolution.

We determine the wavefunction by requiring the transformed annihilation operators to annihilate the evolved vacuum. The commutators in \appref{app:generator_transform} give the pairing matrix $Z_{\bm k}$ in \appref{app:generator_pairing}. In the original field basis the result is
\begin{equation}
    \begin{split}
&|\Psi_{6,\bm k}\rangle=e^{i\gamma_{\bm k}}\mathcal N_{\bm k}\exp\bigg[\sum_{I,J}Z_{IJ,\bm k}\hat a_{I,\bm k}^\dagger\hat a_{J,-\bm k}^\dagger\bigg]|0\rangle,
    \end{split}
    \label{eq:six_mode_state_with_Z_entries}
\end{equation}
where $\mathcal N_{\bm k}=\prod_s(\cosh r_{s,\bm k})^{-1}$ and $Z_{IJ,\bm k}=-\sum_{s=1}^3 U_{Is,\bm k}U_{Js,\bm k}e^{i\varphi_{s,\bm k}}\tanh r_{s,\bm k}$. The squeezing strengths $r_{s,\bm k}$ fix the singular values of $Z_{\bm k}$. The unitary matrix $U_{\bm k}$ specifies the field content of each principal direction. The angles $\varphi_{s,\bm k}$ give the phases in the convention defined below. Each pair receives a coherent sum of three contributions. The two factors of $U_{\bm k}$ arise from the two creation operators. The fully expanded state is given in \appref{app:bare_six_mode_state}. For example, a final state with one excitation in each of the six modes can arise from three same-field pairs or from pairs of different fields. The two cyclic assignments contribute the same product $Z_{\phi\chi,\bm k}Z_{\chi\sigma,\bm k}Z_{\phi\sigma,\bm k}$. Their amplitudes add before we take the modulus squared. The Fock amplitude in \appref{app:bare_original_fock_amplitude} includes both paths. This interference is a direct consequence of the three available field labels.

\subsection{Evolution of squeezing parameters in three-field inflation}

We insert the state in Eq.~\eqref{eq:six_mode_state_with_Z_entries} into $i\partial_\eta|\Psi_{6,\bm k}\rangle=\hat H_{\{\bm k,-\bm k\}}|\Psi_{6,\bm k}\rangle$. Commuting an annihilation operator through the exponential replaces it by a superposition of creation operators with the opposite momentum. The double contraction in \appref{app:contraction} also produces a scalar term. Matching the scalar and pair coefficients gives
\begin{equation}
    \begin{split}
-\gamma_{\bm k}'+i\mathcal N_{\bm k}'/\mathcal N_{\bm k}
=\operatorname{Tr}(\mathcal A_{\bm k}+\mathcal B_{\bm k}Z_{\bm k}),
~~~iZ_{\bm k}'=\mathcal B_{\bm k}+\mathcal A_{\bm k}Z_{\bm k}
+Z_{\bm k}\mathcal A_{\bm k}^{T}+Z_{\bm k}\mathcal B_{\bm k}Z_{\bm k},
    \end{split}
    \label{eq:six_mode_matrix_riccati_equation}
\end{equation}
where the scalar equation fixes the phase and normalization. The direct source $\mathcal B_{\bm k}$ determines the initial slope of the pairing matrix. The two linear terms act on the two members of each pair. Pair annihilation produces the quadratic term. The six independent complex equations are given in \appref{eq:riccati_phiphi} to \appref{eq:riccati_chisigma}. To follow the principal directions, we write $Z_{\bm k}=-U_{\bm k}D_{\bm k}U_{\bm k}^T$ with $D_{\bm k}=\operatorname{diag}(d_{1,\bm k},d_{2,\bm k},d_{3,\bm k})$ and $d_{s,\bm k}=e^{i\varphi_{s,\bm k}}\tanh r_{s,\bm k}$. A column resembling $U_{Is}\to e^{i\alpha_s}U_{Is}$ shifts $\varphi_s$ by $-2\alpha_s$. We remove this freedom by parallel transport. We suppress the common momentum label in the following equations. The evolution of the six-mode squeezed state is determined by both the amplification of the principal squeezing channels and the rotation of their directions in field space. To distinguish these two contributions, we introduce the anti-Hermitian matrix $K=U^\dagger U'$, where the prime denotes differentiation with respect to conformal time. The indices $I,J\in\{\phi,\chi,\sigma\}$ label the original scalar fields, while $s,t\in\{1,2,3\}$ label the three principal squeezing channels. Accordingly, $U_{Is}$ describes the contribution of the original field $I$ to the $s$-th principal direction. The diagonal elements $K_{ss}$ describe the phase rotation of each principal direction. The off-diagonal elements $K_{st}$ describe the rotation between two different principal directions.

The phase of each principal direction can be absorbed into the corresponding squeezing angle. We fix this freedom by imposing the parallel-transport condition $K_{ss}=0$. This prescription removes the arbitrary phase rotation of the principal directions during the evolution. Differentiating the decomposition $Z=-UDU^T$ and projecting the Riccati equation onto the instantaneous principal directions gives
\begin{equation}
    \begin{split}
&~~~~~~~~\mathcal W=U^\dagger(iZ')U^*=-i\bigg(D'+KD+DK^T\bigg),\\
&r_s'=-\cosh^2r_s\,\operatorname{Im}\bigg(e^{-i\varphi_s}\mathcal W_{ss}\bigg),\quad
\varphi_s'=\coth r_s\,\operatorname{Re}\bigg(e^{-i\varphi_s}\mathcal W_{ss}\bigg),
    \end{split}
    \label{eq:three_squeezing_strength_equations}
\end{equation}
where $\mathcal W_{ss}$ denotes the diagonal projection of the Riccati equation onto the $s$th principal direction. Its imaginary and real parts after the phase rotation $e^{-i\varphi_s}$ determine the evolution of the squeezing strength and squeezing angle, respectively. The squeezing strength characterizes the amplification of the corresponding principal pair. The squeezing angle determines the relative phase between successive pair states. Both quantities depend on the field composition of the principal direction through $U$. The explicit expressions for $r_1$, $r_2$, $r_3$ and $\varphi_1$, $\varphi_2$, $\varphi_3$ in terms of the original pairing amplitudes are given in
\appref{app:bare_squeezing_one} to \appref{app:bare_squeezing_three}. equations are given in \appref{app:bare_strength_angle_evolution}. The diagonal projections entering these equations are explicitly evaluated in \appref{eq:explicit_W_diagonal_entries}.

The interaction between different scalar perturbations also changes the orientation of the principal squeezing channels. This contribution is contained in the off-diagonal projections $\mathcal W_{st}$ with $s\neq t$. For two distinct principal directions, the anti-Hermitian property $K_{ts}=-K_{st}^*$ gives $i\mathcal W_{st}=d_tK_{st}-d_sK_{st}^*$, where $d_s=e^{i\varphi_s}\tanh r_s$ is the complex squeezing amplitude of the $s$-th channel. Combining this relation with its complex conjugate gives
\begin{equation}
    \begin{split}
K_{st}&=i\frac{d_t^*\mathcal W_{st}-d_s\mathcal W_{st}^*}{|d_t|^2-|d_s|^2},
\quad s<t,\quad U'=UK,
    \end{split}
    \label{eq:three_mixing_generators}
\end{equation}
where the three independent complex elements $K_{12}$, $K_{13}$ and $K_{23}$ describe the instantaneous rotation
rates between the corresponding principal directions. Their real and imaginary parts provide six independent realrotation rates. The explicit off-diagonal projections are given in \appref{eq:explicit_W_off_diagonal_entries}. The evolution of the individual field components of $U$ is given in \appref{eq:nine_output_rotation_equations}. To characterize the field composition of the principal directions independently of their arbitrary column phases, we introduce three complex mixing parameters
\begin{equation}
    \begin{split}
w_1&=U_{\chi1}/U_{\phi1},\quad
w_2=U_{\sigma1}/U_{\phi1},\quad
w_3=U_{\phi2}/U_{\sigma2},
    \end{split}
    \label{eq:mixchart}
\end{equation}
where $w_1$ and $w_2$ determine the relative contributions of the $\chi$ and $\sigma$ perturbations to the first principal
direction with respect to the $\phi$ perturbation. The parameter $w_3$ determines the relative contribution of the $\phi$ perturbation to the second principal direction with respect to the $\sigma$ perturbation. The orthogonality of the principal directions fixes the remaining field components. The explicit reconstruction of the three principal directions is given in \appref{app:chart}. The real and imaginary parts of $w_1$, $w_2$ and $w_3$ constitute the six real mixing parameters. Their evolution follows from differentiating the ratios in Eq.~\eqref{eq:mixchart} and substituting $U'=UK$. The resulting six real evolution equations are given in \appref{app:chart_rates}. Together with the three squeezing strengths and three squeezing angles, these parameters provide a complete description of the six-mode squeezed state in the chosen phase convention. At the initial vacuum, all three squeezing strengths vanish. The corresponding squeezing angles and principal directions are then undefined. A similar ambiguity occurs when two squeezing strengths become degenerate. We therefore integrate the Riccati equation for the regular pairing matrix $Z$. The twelve real parameters are subsequently extracted from the evolving state. We order the principal channels according to their squeezing strengths at horizon exit and follow their continuous evolution using the overlap of neighboring principal
directions, as described in \appref{app:tracking}.

The twelve parameters enter the evolution of Krylov complexity and Krylov entropy through different mechanisms. The three squeezing strengths directly determine the principal pair occupations $\bar n_s=\sinh^2r_s$. The squeezing angles control the phase projections that govern the amplification of each principal pair. The six mixing parameters determine how the original Hamiltonian is projected onto the instantaneous principal directions. Their evolution therefore modifies $\mathcal W_{ss}$ and subsequently affects the growth of $r_s$. Although the squeezing angles and mixing parameters do not appear explicitly in the principal occupation probabilities, their coupled dynamics influence Krylov complexity and Krylov entropy through the squeezing strengths. To investigate how the inflationary background and inter-field interactions affect the six-mode squeezed state, we present the evolution of all twelve parameters before and after horizon exit.

\begin{plotblock}
    \centering
    \includegraphics[width=.83\linewidth]{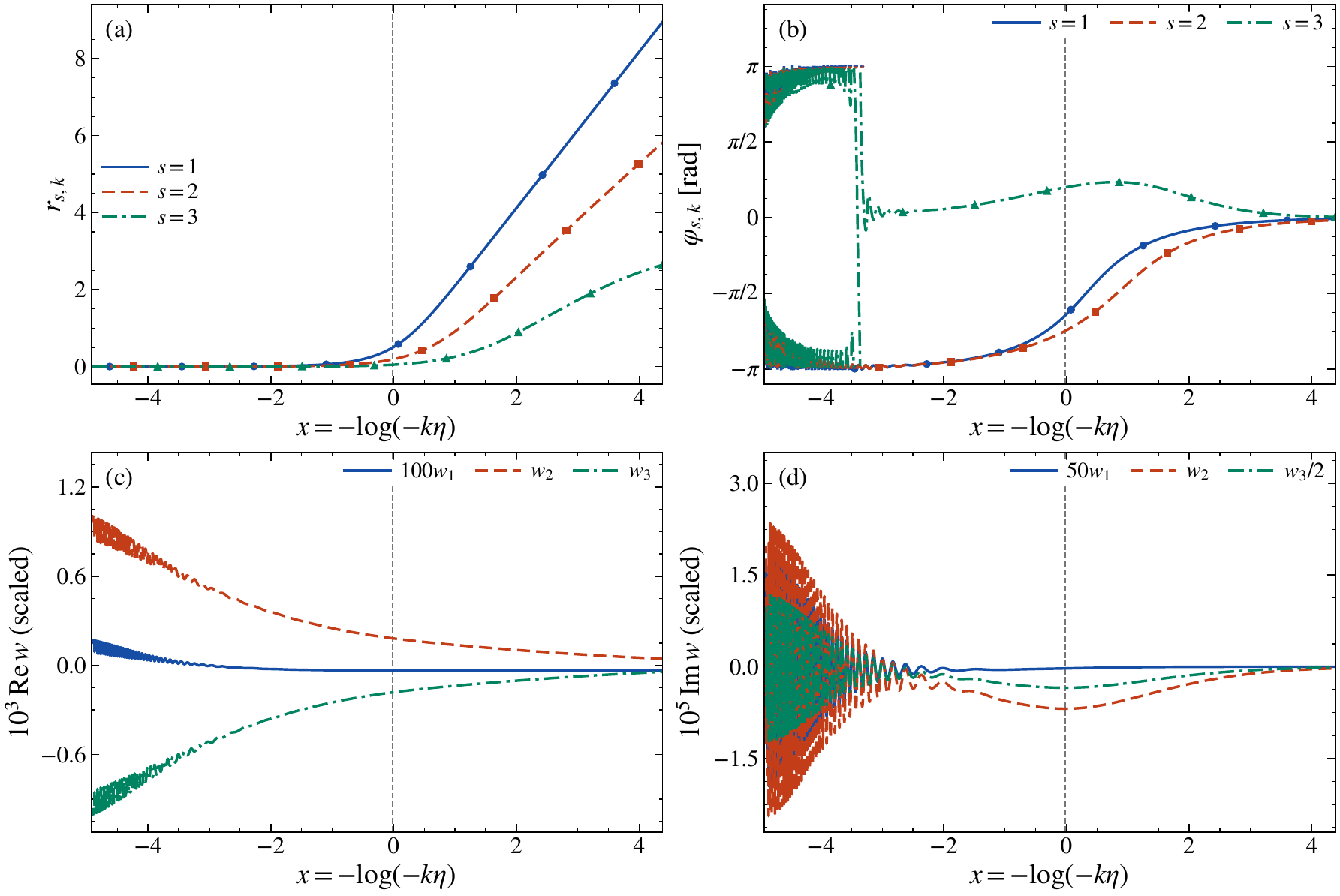}
    \caption{Twelve real parameters of the six-mode squeezed state. Panels (a) and (b) show the three strengths and the principal values of the angles in radians. Panel (c) shows $10^3\operatorname{Re}(100w_1,w_2,w_3)$. Panel (d) shows $10^5\operatorname{Im}(50w_1,w_2,w_3/2)$. The scale factors apply only to the plotted ratios in Eq.~\eqref{eq:mixchart}. The vertical line marks $k=aH$.}
    \label{fig:squeezing_parameters_evolution}
\end{plotblock}

In Fig.~\ref{fig:squeezing_parameters_evolution}(a), all three squeezing strengths remain small deep inside the horizon, where the gradient term $k^2$ dominates the effective frequencies of the perturbations. As the physical wavelength increases, the expansion term $a''/a$ becomes increasingly important. The three squeezing strengths subsequently grow at different rates due to the unequal effective mass contributions $a^2\mathcal C_{II}$. The first principal channel exhibits the strongest amplification, followed by the second and third channels. Panel (b) shows rapid variations of the squeezing angles inside the horizon. The apparent discontinuities arise from the principal-value representation of the angles. After horizon exit, the first two squeezing angles approach zero from below, while the third approaches zero from above. According to Eq.~\eqref{eq:three_squeezing_strength_equations}, the squeezing angles regulate the amplification of each principal pair through the phase-dependent projection $\operatorname{Im}(e^{-i\varphi_s}\mathcal W_{ss})$. Their gradual stabilization accompanies the sustained growth of the squeezing strengths. Panels (c) and (d) show the real and imaginary parts of the three complex mixing parameters. Their oscillations are gradually suppressed as the perturbations evolve outside the horizon. Since these parameters characterize the relative field components of the principal directions, their small magnitudes indicate that the principal directions remain approximately aligned with the original field directions. The separation of the squeezing strengths therefore originates mainly from the hierarchy of the effective masses in the present benchmark.

\section{Krylov complexity, entropy, and Lanczos coefficients}
\label{sec:three_field_krylov}

\subsection{Three-field Krylov complexity}
\label{subsec:three_field_pair_occupation_complexity}

Krylov complexity provides a quantitative measure of the spread of a quantum state in Hilbert space with respect to an ordered Krylov basis~\cite{Balasubramanian:2022tpr}. Starting from an initial reference state $|K_0\rangle=|\Psi(\eta_i)\rangle$, the orthonormal Krylov basis is constructed through successive applications of the evolution generator followed by Lanczos orthogonalization. For a normalized quantum state $|\Psi(\eta)\rangle=\sum_{n=0}^{\infty}\psi_n(\eta)|K_n\rangle$, the state Krylov complexity is defined as $C_{\rm K}(\eta)=\sum_{n=0}^{\infty}n|\psi_n(\eta)|^2$ ~\cite{Balasubramanian:2022tpr}, where $\psi_n(\eta)=\langle K_n|\Psi(\eta)\rangle$ denotes the probability amplitude associated with the $n$-th Krylov level. The resulting complexity measures the mean depth of the evolving quantum state along the Krylov chain relative to its initial reference state.

In inflationary cosmology, the time-dependent gravitational background drives the evolution of quantum fluctuations through squeezing. The initial vacuum gradually evolves into a superposition of states with different numbers of excitation pairs. Krylov complexity characterizes the resulting spread of the quantum state over these paired excitation levels. In single-field inflation, this evolution involves a single squeezing channel and the corresponding Krylov complexity is determined by the squeezing strength through $C_{\rm K}=\sinh^2r_k$. In three-field inflation, the interactions among the scalar perturbations introduce additional pairing and mode-conversion processes. The resulting six-mode squeezed state contains three principal squeezing channels with different amplification rates. As shown in Fig.~\ref{fig:squeezing_parameters_evolution}, the hierarchy of the squeezing strengths becomes increasingly pronounced after horizon exit. It is therefore of interest to investigate how the three principal channels contribute to the growth of Krylov complexity and how the inter-field interactions modify its evolution. To this end, we extend the single-channel construction to the product of the three principal squeezing chains. We define the multichannel Krylov complexity as the expectation value of the total Krylov level operator in this product basis. This construction retains the contributions from all three principal channels and allows their individual contributions to be evaluated within the same six-mode quantum state.

At each conformal time, the creation operators associated with the principal squeezing directions are defined as $\hat c^\dagger_{s,\pm\bm k}=\sum_I U_{Is,\bm k} \hat a^\dagger_{I,\pm\bm k}$, where $s=1,2,3$ labels the principal squeezing channels and $I=\phi,\chi,\sigma$ denotes the original scalar fields. The pair generator $G_s=\hat c^\dagger_{s,\bm k}\hat c^\dagger_{s,-\bm k} +\hat c_{s,\bm k}\hat c_{s,-\bm k}$ connects neighboring paired states $|m\rangle_s=|m,m\rangle_s$. Each application of its pair-creation term increases the total occupation by two and advances the state by one level along the corresponding Krylov chain. In the product basis $|\boldsymbol n\rangle$, the recurrence relation and the total Krylov level operator are given by
\begin{equation}
    \begin{split}
&~~~~G_s|m\rangle_s=(m+1)|m+1\rangle_s+m|m-1\rangle_s,\\
&\hat{\mathcal K}|\boldsymbol n\rangle=(n_1+n_2+n_3)|\boldsymbol n\rangle,
\quad \hat{\mathcal K}=\sum_{s=1}^3\hat c^\dagger_{s,\bm k}\hat c_{s,\bm k},
    \end{split}
    \label{eq:product_chain}
\end{equation}
where the lowering term vanishes at $m=0$. The first line is the vacuum Lanczos recurrence for each pair generator up to a phase convention. The second defines the sum of the three chain indices. We call its expectation the multichannel Krylov complexity $C_{{\rm K},\bm k}^{(3)}$ \cite{Adhikari:2022oxr,Li:2026cry}. At level $m$ the product basis contains $(m+1)(m+2)/2$ triples. A single Lanczos recursion generates one vector at each step \cite{Balasubramanian:2022tpr}. We treat that recursion for the physical Hamiltonian separately below. The principal basis follows the state in time. The sum of its number operators is invariant under the passive rotation.

The probability in \appref{app:bare_occupation_probability} follows by squaring the principal amplitudes. The mean level of chain $s$ is $\bar n_s=\sinh^2r_s$. Hence $C_{\rm K}^{(3)}=\sum_s\bar n_s$ as shown in \appref{app:bare_pair_complexity}. This sum counts each pair once, irrespective of its field labels. To see how the other nine parameters enter, we differentiate the mean level and use Eq.~\eqref{eq:three_squeezing_strength_equations}. We find
\begin{equation}
    \begin{split}
\frac{d C_{{\rm K},\bm{k}}^{(3)}}{d\eta}
=-\sum_{s=1}^{3}\sinh(2r_{s,\bm{k}})\cosh^{2}r_{s,\bm{k}}\,
\operatorname{Im}\!\left(e^{-i\varphi_{s,\bm{k}}}\mathcal W_{ss,\bm{k}}\right),
\label{eq:three_field_krylov_evolution}
    \end{split}
\end{equation}
where the angles select the part of the projected source that changes each strength. More explicitly, define $B_s=(U^\dagger\mathcal B U^*)_{ss}=\sum_{I,J}U_{Is}^*\mathcal B_{IJ}U_{Js}^*$. Projecting the Riccati equation gives $\mathcal W_{ss}=B_s-2d_s(U^\dagger\mathcal A U)_{ss}+d_s^2B_s^*$. The middle term contributes only to the phase since $\mathcal A$ is Hermitian. The two remaining terms give $r_s'=-\operatorname{Im}(e^{-i\varphi_s}B_s)$. Thus all six mixing coordinates enter through the field weights in $B_s$. An instantaneous rotation at fixed strengths leaves the total unchanged. During evolution the orientation relative to $\mathcal B$ determines which combinations of fields are amplified.  The three-field Krylov complexity can also be expressed directly in terms of the pairing matrix $Z_{\bm{k}}$. Since the singular values of $Z_{\bm{k}}$ are $\tanh r_{s,\bm{k}}$, the eigenvalues of $Z_{\bm{k}}Z_{\bm{k}}^\dagger$ are $\tanh^2r_{s,\bm{k}}$. Using the identity $\sinh^2r=\tanh^2r/(1-\tanh^2r)$, we obtain
\begin{equation}
    \begin{split}
C_{{\rm K},\bm{k}}^{(3)}(\eta)
&=\operatorname{Tr}\bigg[
Z_{\bm{k}}(\eta)Z_{\bm{k}}^{\dagger}(\eta)
\bigg(\mathbb I_3-Z_{\bm{k}}(\eta)
Z_{\bm{k}}^{\dagger}(\eta)\bigg)^{-1}\bigg],
    \end{split}
    \label{eq:three_field_krylov_from_pairing_matrix}
\end{equation}
where the trace collects the contributions from all three principal squeezing channels. The diagonal elements of $Z_{\bm{k}}$ describe pairing within the same scalar field, while the off-diagonal elements characterize cross-field
pairing between different scalar perturbations. Both contributions enter the eigenvalues of $Z_{\bm{k}}Z_{\bm{k}}^\dagger$ and consequently affect the growth of Krylov complexity. The invariance of the trace under unitary transformations ensures that the total Krylov complexity is independent of the choice of field basis. This expression therefore establishes a direct connection between the quantum correlations of the six-mode squeezed state and the evolution of Krylov complexity.

The common analytic value $C_{\rm N}=C_{\rm R}=C_{{\rm K},\bm k}^{(3)}$ equals the mean occupation of either momentum sector and half the mean occupation of all six modes. The field-resolved occupation is $\langle\hat a_{I,\bm{k}}^{\dagger}\hat a_{I,\bm{k}}\rangle=\sum_{s=1}^{3}|U_{Is,\bm{k}}|^{2}\sinh^{2}r_{s,\bm{k}}$ for $I\in\{\phi,\chi,\sigma\}$. Hence the principal contributions to Krylov complexity differ from individual original-field occupations. Inter-field mixing affects both $U_{Is,\bm{k}}$ and the three strengths. The original-field Fock amplitudes in \appref{app:bare_original_fock_amplitude} further illustrate
how cross-field pairing contributes to the three-field Krylov complexity. Evaluating the mean Krylov level in the original field basis gives
\begin{equation}
    \begin{split}
C_{{\rm K},\bm k}^{(3)}
=\sum_{\boldsymbol n,\boldsymbol m\in\mathbb N_0^3}
(n_\phi+n_\chi+n_\sigma)
\bigg|\langle\boldsymbol n_{\bm k},\boldsymbol m_{-\bm k}
|\Psi_{6,\bm k}\rangle\bigg|^2=\sum_{p=1}^{\infty}\operatorname{Tr}\bigg[
(Z_{\bm k}Z_{\bm k}^{\dagger})^p\bigg],
    \end{split}
    \label{eq:original_field_pair_occupation_sum}
\end{equation}
where the convergence of the series is guaranteed by the normalization condition $s_{s,\bm k}<1$. The leading contribution is given by $\operatorname{Tr}(Z_{\bm k}Z_{\bm k}^{\dagger})
=|Z_{\phi\phi}|^2+|Z_{\chi\chi}|^2+|Z_{\sigma\sigma}|^2
+2(|Z_{\phi\chi}|^2+|Z_{\phi\sigma}|^2+|Z_{\chi\sigma}|^2)$,
where the factor of two counts both momentum assignments of each mixed pair. Higher orders include interference between pairings, as in the amplitude $Z_{\phi\phi}Z_{\chi\chi}+Z_{\phi\chi}^{2}$. The original-field probabilities therefore need not factorize.

\begin{plotblock}
    \centering
    \includegraphics[width=.82\linewidth]{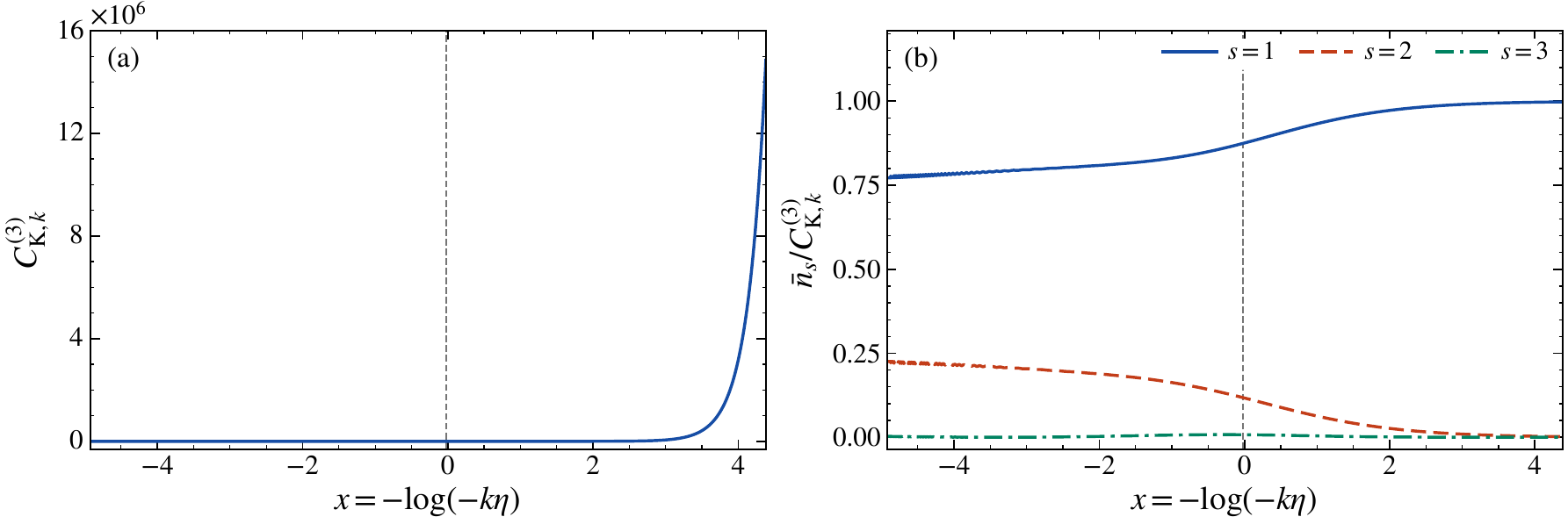}
    \caption{Evolution of Krylov complexity in three-field inflation before and after horizon exit. Panel (a) shows the total Krylov complexity $C_{{\rm K},\bm k}^{(3)}$. Panel (b) shows the relative contributions of the three principal squeezing channels, $\sinh^2r_{s,\bm k}/C_{{\rm K},\bm k}^{(3)}$, with $s=1,2,3$. The vertical dashed line marks horizon exit at $k=aH$.}
    \label{fig:three_field_krylov_evolution}
\end{plotblock}

Fig.~\ref{fig:three_field_krylov_evolution} shows the evolution of the total Krylov complexity and the relative contributions of the three principal squeezing channels. As shown in panel (a), the Krylov complexity remains small inside the horizon and exhibits approximately exponential growth at late times after horizon exit. From the perspective of state spreading, Krylov complexity measures the mean position of the evolving quantum state along the Krylov chain \cite{Balasubramanian:2022tpr}. Its growth therefore characterizes the spreading of the six-mode squeezed state toward higher excitation levels. Deep inside the horizon, the gradient term dominates the evolution of the perturbations. The squeezing strengths remain small and the corresponding Krylov complexity satisfies $C_{{\rm K},\bm k}^{(3)}\simeq\sum_{s=1}^{3}r_{s,\bm k}^{2}$. After horizon exit, the cosmological expansion drives the amplification of quantum fluctuations. In the large-squeezing regime, the Krylov complexity approaches $C_{{\rm K},\bm k}^{(3)}\simeq\frac{1}{4}\sum_{s=1}^{3}e^{2r_{s,\bm k}}$. The approximately linear growth of the dominant squeezing strength with $x$ therefore leads to the exponential growth of Krylov complexity. A similar late-time behavior is obtained in single-field inflation \cite{Li:2024kfm} and in our coupled two-field calculation. This common behavior originates from the expansion-driven squeezing of quantum fluctuations and the exponential dependence of Krylov complexity on the squeezing strength. The introduction of additional scalar fields further modifies the distribution of Krylov complexity among the principal squeezing channels. As shown in panel (b), the relative contribution of the first channel gradually increases and eventually dominates the total Krylov complexity. The relative contributions of the other two channels decrease accordingly. This behavior follows from the relation $\bar n_s/\bar n_t\simeq e^{2(r_s-r_t)}$ in the large-squeezing regime. The hierarchy of the effective masses leads to different amplification rates of the principal channels. Consequently, the inflationary expansion drives the overall growth of Krylov complexity, while the effective mass hierarchy largely determines its distribution among the three principal squeezing channels.

To compare the three-field result with single-field inflation \cite{Li:2024kfm} and the coupled two-field case \cite{Li:2026cry}, we write the late-time complexity for $N$ strongly squeezed channels as
\begin{equation}
    \begin{split}
C_{{\rm K},\bm k}^{(N)}
&=\sum_{s=1}^{N}\sinh^2r_{s,\bm k}
\simeq\frac{1}{4}\sum_{s=1}^{N}e^{2r_{s,\bm k}}
\simeq\frac{1}{4}\sum_{s=1}^{N}
e^{2\beta_s}e^{2\alpha_s x},
    \end{split}
    \label{eq:general_multifield_krylov_growth}
\end{equation}
where $r_{s,\bm k}\simeq\alpha_s x+\beta_s$ describes the approximately linear growth of the squeezing strength at late times. The coefficient $\alpha_s$ characterizes the amplification rate of each principal squeezing channel. When one channel grows faster than the others, the logarithmic growth rate of the total Krylov complexity approaches $d\log C_{{\rm K},\bm k}^{(N)}/dx\simeq2\max_s\alpha_s$. Thus the fastest growing channel sets the leading growth rate. The distribution among channels remains sensitive to the effective masses and field interactions.

\subsection{Three-field Krylov entropy}
\label{subsec:three_field_krylov_entropy}

Krylov entropy is defined as the Shannon entropy of the probability distribution in the Krylov basis,
$S_{\rm K}=-\sum_n p_n\log p_n$, where $p_n=|\psi_n|^2$ denotes the probability of occupying the $n$-th Krylov level \cite{Balasubramanian:2022tpr,Fan:2022mdw}. While Krylov complexity measures the mean position of the evolving state along the Krylov chain, Krylov entropy characterizes how broadly the probability is distributed over the accessible Krylov levels. For the six-mode squeezed state, we extend this definition to the joint probability distribution of the three principal squeezing channels. The corresponding Krylov entropy is given by $S_{\rm K}^{(3)}=-\sum_{n_1,n_2,n_3}P_{n_1n_2n_3} \log P_{n_1n_2n_3}$. Since the paired states associated with different occupation numbers are orthogonal, tracing over the negative-momentum sector yields a reduced density matrix with
eigenvalues $P_{n_1n_2n_3}$. The Krylov entropy therefore equals the entanglement entropy between the two opposite-momentum sectors for the present pure Gaussian state~\cite{Serafini:2003ke,Demarie:2012hxi,Botero:2003wov}. Substituting the joint probability distribution in \appref{app:bare_occupation_probability} and performing the summation, we obtain
\begin{equation}
    \begin{split}
&~~~~~~S_{\rm K}^{(3)}
=\sum_{s=1}^{3}f(\bar n_s),\quad
f(y)=(1+y)\log(1+y)-y\log y,\\
&\frac{dS_{\rm K}^{(3)}}{d\eta}
=-\sum_{s=1}^{3}\log\bigg(1+\frac{1}{\bar n_s}\bigg)
\sinh(2r_s)\cosh^2r_s\,
\operatorname{Im}\bigg(e^{-i\varphi_s}\mathcal W_{ss}\bigg),
    \end{split}
    \label{eq:three_field_krylov_entropy_evolution}
\end{equation}
where $\bar n_s=\sinh^2r_s$ and $f(0)=0$ by continuity. The explicit expression in terms of the squeezing parameters is given in \appref{app:bare_pair_entropy}. The factor $f'(\bar n_s)=\log(1+1/\bar n_s)$ implies that the same increase in the mean occupation produces a larger entropy increment in a less populated channel.

\begin{plotblock}
    \centering
    \includegraphics[width=.88\linewidth]{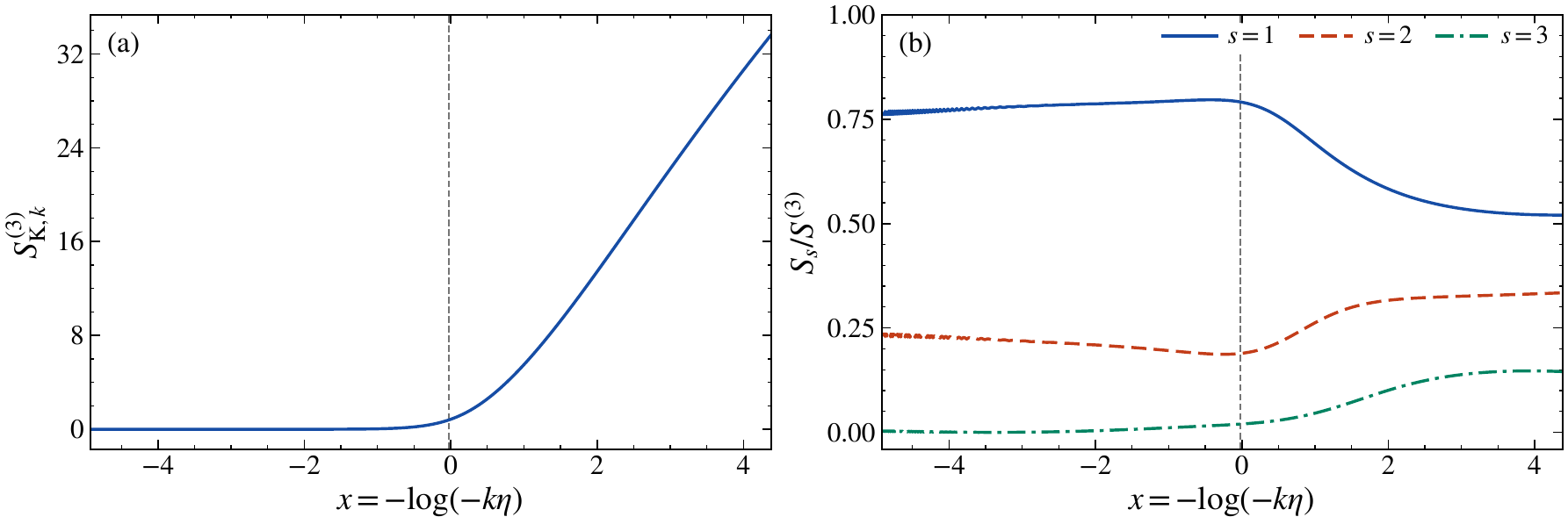}
    \caption{Evolution of Krylov entropy in three-field inflation before and after horizon exit. Panel (a) shows the total Krylov entropy $S_{\rm K}^{(3)}$. Panel (b) shows the relative contributions of the three principal squeezing channels, $f(\bar n_s)/S_{\rm K}^{(3)}$, with $s=1,2,3$. The vertical dashed line marks horizon exit at $k=aH$.}
    \label{fig:three_field_krylov_entropy_evolution}
\end{plotblock}

As shown in Fig.~\ref{fig:three_field_krylov_entropy_evolution}(a), Krylov entropy remains small inside the horizon. In this regime, the quantum state is predominantly localized near the initial vacuum, and the probability distribution is concentrated at the lowest Krylov levels. After horizon exit, the amplification
of quantum fluctuations drives the quantum state toward higher Krylov levels and broadens its probability distribution. The resulting increase in Krylov entropy reflects the growing uncertainty in the distribution of the quantum state over the accessible Krylov levels. For the present six-mode squeezed state, this growth also characterizes the enhancement of quantum entanglement between the two opposite-momentum sectors. In the large-squeezing regime, the Krylov entropy contribution of each principal channel satisfies $f(\bar n_s)\simeq1+\log\bar n_s\simeq2r_s+1-\log4$. The approximately linear growth of the squeezing strengths therefore explains the late-time linear growth of Krylov entropy, in contrast to the exponential growth of Krylov complexity. As shown in panel (b), the relative Krylov entropy contribution of the first channel decreases after horizon exit, while those of the other two channels increase. The logarithmic dependence of entropy on the mean occupation reduces the sensitivity to the hierarchy of the squeezing strengths. Consequently, although the first principal channel dominates the mean displacement of the quantum state along the Krylov chains, the other two channels still contribute appreciably to the broadening of the probability distribution and the quantum entanglement between opposite-momentum sectors.

The different channel contributions to Krylov complexity and Krylov entropy can be further understood from the concavity of the entropy function. For a fixed momentum pair, we denote the total Krylov complexity and entropy by $C=\sum_s\bar n_s$ and $S=\sum_s f(\bar n_s)$, respectively. Since $f''(y)=-1/[y(1+y)]<0$ for $y>0$, the entropy reaches its maximum when the mean occupations are equally distributed among the principal channels. Its minimum corresponds to the concentration of the entire occupation in a single channel. For $N$ principal squeezing channels, the resulting entropy bounds are $f(C)\leq S\leq Nf(C/N)$. In single-field inflation, the two bounds coincide. The introduction of additional scalar fields increases the maximum attainable entropy at fixed Krylov complexity. In particular, the condition $S>2f(C/2)$ provides a sufficient criterion for identifying the occupation of a third principal channel. Our results show that the Krylov entropy exceeds this two-channel upper bound at late times after horizon exit. The third squeezing channel therefore
provides an independent contribution to the quantum correlations of the six-mode squeezed state.

The effective number of channels $N_{\rm eff}=1/\sum_s p_s^2$ measures how evenly the complexity is distributed, with $p_s=\bar n_s/C$ for $C>0$. The Cauchy--Schwarz inequality gives $1\leq N_{\rm eff}\leq N$, with equality at the upper bound for equal occupations. After horizon exit, $N_{\rm eff}$ approaches unity as the first channel dominates. The effective count thus measures the concentration of complexity rather than the number of occupied channels.

\subsection{Lanczos coefficients and operator growth}
\label{subsec:three_field_lanczos_coefficients}

Lanczos coefficients measure the coupling between adjacent Krylov levels. The choice of generator determines what spreads along the chain. The Hamiltonian generates a chain of states from the vacuum \cite{Balasubramanian:2022tpr}. Its commutator with a probe generates a chain of operators. The operator growth hypothesis relates a sustained large-$j$ law $b_j^{\rm op}\sim\alpha j$ to exponential operator spreading under suitable stationary dynamics \cite{Parker:2018yvk,Caputa:2021sib,Avdoshkin:2022xuw}. We examine both chains to determine whether inflationary amplification requires access to increasingly complex operators.

At each conformal time we freeze the full Hamiltonian in Eq.~\eqref{eq:matrix_form_six_mode_hamiltonian}. The first state coefficient satisfies $b_{1,\bm k}^2=\langle\hat H^2\rangle_0-\langle\hat H\rangle_0^2=\operatorname{Tr}(\mathcal B_{\bm k}^2)$. Its square measures the vacuum energy variance through all six pairing amplitudes. The second step also reaches two-pair states. The corresponding matrix elements follow from \appref{app:bare_first_lanczos} and \appref{app:bare_second_lanczos}. For the operator chain we choose an equal superposition of the three canonical fields in one real standing wave. We use the symmetrized ground-state inner product wherever the frozen oscillator frequencies are positive. The normalized operators obey
\begin{equation}
    \begin{split}
\mathcal L_\eta O_j&=[\hat H(\eta),O_j]
=b_{j+1}^{\rm op}O_{j+1}+b_j^{\rm op}O_{j-1},\\
b_{j+1}^{\rm op}&=\|\mathcal L_\eta O_j-b_j^{\rm op}O_{j-1}\|_\eta ,
\qquad b_0^{\rm op}=0 ,
    \end{split}
    \label{eq:opchain}
\end{equation}
where $j$ counts commutator steps at fixed $\eta$. The three fields and their momenta span an invariant space. The chain thus terminates by the sixth step. To follow the actual evolution across horizon exit, we also compute the squared commutator response $\mathcal D_{\bm k}$ in \appref{app:response}. It measures how strongly the final fields respond to changes in the initial canonical variables.

\begin{plotblock}
    \centering
    \includegraphics[width=.99\linewidth]{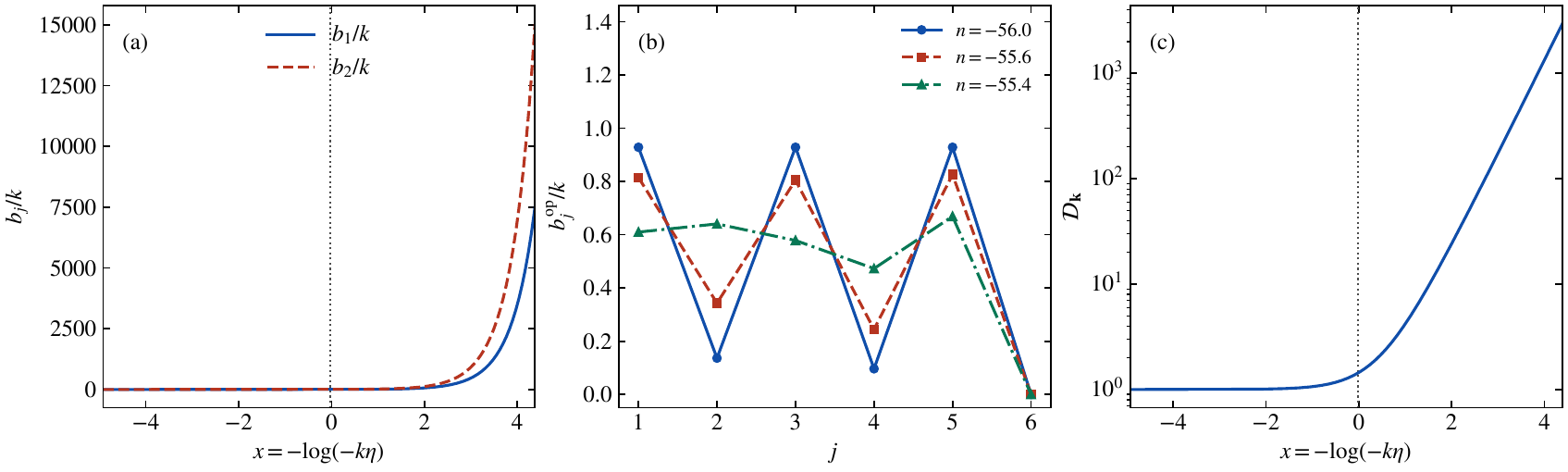}
    \caption{State spreading and operator growth in three-field inflation. Panel (a) shows the couplings $b_{1,\bm k}/k$ and $b_{2,\bm k}/k$ between successive instantaneous vacuum Krylov levels. Panel (b) shows the operator coefficients $b_j^{\rm op}/k$ versus commutator index $j$ at $n=-56.0,-55.6,-55.4$. Panel (c) shows the squared response $\mathcal D_{\bm k}$ of the fields to initial canonical perturbations on a logarithmic scale. In (a) and (c) the horizontal variable is $x=-\log(-k\eta)$ and the dotted line marks $k=aH$.}

    \label{fig:three_field_lanczos_coefficients_evolution}
\end{plotblock}

Fig.~\ref{fig:three_field_lanczos_coefficients_evolution}(a) shows that both state Lanczos coefficients increase rapidly after horizon exit. The growth of $b_{1,\bm k}$ reflects the increasing energy fluctuations of the reference vacuum, while the larger magnitude of $b_{2,\bm k}$ indicates stronger transitions toward higher Krylov levels. This enhancement originates from the increasing factor $(aH/k)^2$ in the normalized pairing matrix $\mathcal B_{\bm k}/k$, which facilitates quantum state spreading during inflation. Panel (b) shows that the operator Lanczos coefficients exhibit an alternating dependence on the recursion index. The variation between neighboring coefficients decreases as the perturbations approach horizon exit. According to the operator growth hypothesis, the asymptotic linear growth $b_j^{\rm op}\simeq\alpha j$ leads to exponential growth of operator Krylov complexity, $C_{\rm K}^{\rm op}(t)\sim e^{2\alpha t}$. Under the corresponding dynamical assumptions, the Lyapunov exponent characterizing quantum chaotic behavior is bounded by $\lambda_L\leq2\alpha$ \cite{Parker:2018yvk,Caputa:2021sib,Avdoshkin:2022xuw}. In the present three-field system, repeated commutation with the quadratic Hamiltonian preserves the linear space spanned by the canonical fields and their conjugate momenta. The operator Lanczos chain therefore terminates after a finite number of recursion steps. Meanwhile, panel (c) shows that the squared commutator response $\mathcal D_{\bm k}$ grows rapidly after horizon exit. The expansion term $-a''/a$ reduces the effective squared frequencies and generates an unstable direction in the canonical perturbation system. The resulting amplification enhances the sensitivity of the quantum fluctuations to their initial conditions.

Inter-field couplings redistribute the linear operator components among field directions. Within this closed space, inflationary squeezing amplifies the response without the sustained operator growth associated with quantum chaos \cite{Hashimoto:2020xfr}.

\section{Two-field and single-field limits}
\label{sec:kinematic_three_field}

To verify the consistency of the six-mode squeezed state, we investigate its reduction to two-field and single-field inflation. In multi-field inflation, the background trajectory defines an adiabatic direction along the field velocity and two entropy directions orthogonal to it \cite{Peterson:2011yt,Cicoli:2021yhb}. We introduce the orthogonal transformation $\mathsf E=(e_{\parallel},e_1,e_2)$, where $e_{\parallel}^{I}=\dot{\bar\varphi}^{I}/
\dot{\bar\varphi}$ and $\dot{\bar\varphi}=(\delta_{IJ}\dot{\bar\varphi}^{I}\dot{\bar\varphi}^{J})^{1/2}$. The canonical perturbations in the adiabatic and entropy basis are given by $q=\mathsf E^Tv$. The corresponding pairing matrix transforms as $Z_{\rm kin}=\mathsf E^TZ_{\rm field}\mathsf E$. Since the orthogonal transformation preserves the singular values of the pairing matrix, the total Krylov complexity and Krylov entropy remain invariant under this change of field basis.

For the scalar potential considered in this work, the conditions $\bar\sigma=\dot{\bar\sigma}=0$ restrict the background trajectory to the $(\phi,\chi)$ plane. This configuration is preserved by the background equations since $V_{,\sigma}=0$ on this plane. Furthermore, the mixed effective masses $\mathcal C_{\phi\sigma}$ and $\mathcal C_{\chi\sigma}$ vanish. Choosing the second entropy direction along the $\sigma$ axis eliminates its derivative couplings to the remaining perturbations. The six-mode squeezed state consequently factorizes into a coupled four-mode squeezed state and an independent two-mode squeezed state.

The remaining adiabatic and entropy perturbations are described by $v_{\parallel}=z\mathcal R$ and $v_{s_1}=aQ_{s_1}$, respectively, where $z=a\dot{\bar\varphi}/H$ and $\mathcal R$ denotes the comoving curvature perturbation. The coupling between these two perturbations is retained through the bending of the background trajectory and the off-diagonal effective mass. The resulting four-mode squeezed state is given in \appref{eq:recovered_four_mode_state}. This construction recovers the coupled curvature and entropy sectors of two-field inflation~\cite{Li:2026cry}. The corresponding Krylov complexity and Krylov entropy are
\begin{equation}
    \begin{split}
C_{{\rm K},\bm k}^{(2)}
&=\sinh^2r_{1,\bm k}+\sinh^2r_{2,\bm k},\\
S_{{\rm K},\bm k}^{(2)}
&=\sum_{s=1}^{2}\bigg[
\cosh^2r_{s,\bm k}\log\bigg(\cosh^2r_{s,\bm k}\bigg)
-\sinh^2r_{s,\bm k}\log\bigg(\sinh^2r_{s,\bm k}\bigg)
\bigg],
    \end{split}
    \label{eq:kinematic_two_field_complexity}
\end{equation}
where $r_{1,\bm k}$ and $r_{2,\bm k}$ denote the two principal squeezing strengths of the coupled four-mode state. The decoupled second entropy direction contributes independently to the total complexity and entropy. Restricting the calculation to the active sector recovers the two-field expressions. The same reduction holds for the complete state when the spectator remains unsqueezed. 

The single-field limit follows by further restricting the background trajectory to the $\phi$ direction and retaining
only the adiabatic perturbation. The remaining quantum state reduces to a two-mode squeezed vacuum associated with the opposite momenta $\bm k$ and $-\bm k$. Its Krylov complexity is $C_{{\rm K},\bm k}^{(1)}=\sinh^2r_{\bm k}$ and its Krylov
entropy is $S_{{\rm K},\bm k}^{(1)}
=\cosh^2r_{\bm k}\log(\cosh^2r_{\bm k})
-\sinh^2r_{\bm k}\log(\sinh^2r_{\bm k})$. These results reproduce the standard single-field expressions \cite{Li:2024kfm}. The successive reduction from six-mode to four-mode and two-mode squeezed states provides a consistency check of the three-field framework.

\section{Conclusions}
\label{sec:conclusions_outlook}

In this work, we investigated the quantum dynamics of primordial perturbations in three-field inflation through Krylov complexity, Krylov entropy and Lanczos coefficients. Starting from the quadratic action of three interacting scalar perturbations, we derived the six-mode Hamiltonian and constructed the corresponding squeezed vacuum incorporating all same-field and cross-field pairing contributions. The resulting six-mode squeezed state is characterized by three squeezing strengths, three squeezing angles and six real mixing parameters. This construction extends the two-mode and four-mode descriptions of inflationary quantum fluctuations to three interacting scalar fields. The recovery of the coupled two-field and single-field results further verifies the consistency of the present framework.

The Lanczos coefficients reveal the dynamical origin of quantum state spreading during inflation and its connection with quantum chaos. The growth of the first two state Lanczos coefficients after horizon exit reflects the enhancement of transition amplitudes between successive Krylov levels. Meanwhile, the rapid growth of the unequal-time squared commutator indicates an increasing sensitivity of primordial perturbations to their initial conditions. The operator Lanczos chain, however, terminates after a finite number of recursion steps because the quadratic Hamiltonian preserves the linear operator space spanned by the canonical fields and their conjugate momenta. These results demonstrate that inflationary squeezing can simultaneously enhance quantum state spreading and dynamical sensitivity within a finite-dimensional linear operator space. This provides a distinction between the dynamical instability induced by cosmological expansion and the sustained operator growth associated with quantum chaos.

The evolution of Krylov entropy further reveals the multichannel structure of primordial quantum correlations. In the large-squeezing regime, the entropy contribution of each principal channel approaches $2r_s+1-\log4$, leading to approximately linear growth of Krylov entropy at late times. The weaker squeezing channels retain appreciable entropy contributions even when their relative contributions to Krylov complexity become strongly suppressed. For the six-mode squeezed vacuum, the joint Krylov entropy coincides with the entanglement entropy between opposite-momentum sectors. We further derived the Krylov entropy bounds at fixed Krylov complexity and found that the late-time Krylov entropy exceeds the maximum attainable value of a two-channel system with the same Krylov complexity. This result establishes that the dominance of a single channel in Krylov complexity can coexist with a genuinely multichannel distribution of quantum entanglement. The Krylov entropy bound therefore provides a quantitative criterion for identifying additional squeezing channels through the joint analysis of Krylov complexity and entropy.

Finally, we find that the approximately exponential growth of Krylov complexity observed in single-field and coupled two-field inflation persists in the three-field scenario considered here. This common behavior originates from the amplification of quantum fluctuations driven by the inflationary expansion. In the large-squeezing regime, the Krylov complexity satisfies $C_{\rm K}^{(3)}\simeq\sum_s e^{2r_s}/4$. The approximately linear growth of the squeezing strengths with $x$ therefore translates into exponential growth of Krylov complexity. The introduction of additional scalar degrees of freedom modifies the distribution of Krylov complexity among the principal squeezing channels. The hierarchy of the effective masses leads to unequal amplification rates and eventually establishes the dominance of the most strongly squeezed channel. This result suggests that the leading growth of Krylov complexity is governed by the fastest growing squeezing direction rather than by the number of available field degrees of freedom alone. Furthermore, the persistence of exponential growth across the inflationary scenarios considered here demonstrates the robustness of the characteristic late-time growth of Krylov complexity against an increase in the number of scalar degrees of freedom. This finding extends our understanding of Krylov complexity as a measure of inflationary quantum state spreading from single-field to multi-field systems.

\appendix
\titleformat{\section}{\normalsize\bfseries}{Appendix~\thesection}{.7em}{}
\small\compactmath
\setcounter{section}{0}

\calcsection{Expansion of the potential and the quadratic action}

Introduce a scalar parameter $t$ and expand $V(\bar\varphi+tQ)$ about $t=0$. The coefficient of $t^m$ is $(Q_I\partial_I)^m V/m!$ evaluated on the background. Sum over ordered indices before combining $V_{,IJ}=V_{,JI}$. For a mixed monomial the second-order coefficient is $g_{\rm int}(\bar\varphi_J^2 Q_I^2+4\bar\varphi_I\bar\varphi_J Q_IQ_J+\bar\varphi_I^2 Q_J^2)$. Setting $t=1$ gives
\begin{align}
V(\bar\phi+Q_{\phi},\bar\chi+Q_{\chi}&,\bar\sigma+Q_{\sigma})
=V(\bar\phi,\bar\chi,\bar\sigma)\notag\\&+\Bigg[\frac{\lambda_{\phi}}{2}\left(3\bar\phi^{5}-4\mu_{\phi}\bar\phi^{3}+\mu_{\phi}^{2}\bar\phi\right)+2g_{\rm int}\bar\phi\left(\bar\chi^{2}+\bar\sigma^{2}\right)
\Bigg]Q_{\phi}\notag\\
&
+\Bigg[\frac{\lambda_{\chi}}{2}\left(3\bar\chi^{5}-4\mu_{\chi}\bar\chi^{3}+\mu_{\chi}^{2}\bar\chi\right)+2g_{\rm int}\bar\chi\left(\bar\phi^{2}+\bar\sigma^{2}\right)\Bigg]Q_{\chi}\notag\\
&+
\Bigg[\frac{\lambda_{\sigma}}{2}\left(3\bar\sigma^{5}-4\mu_{\sigma}\bar\sigma^{3}+\mu_{\sigma}^{2}\bar\sigma\right)
+2g_{\rm int}\bar\sigma\left(\bar\phi^{2}+\bar\chi^{2}\right)\Bigg]Q_{\sigma}\notag\\
&+\frac{1}{2}\Bigg[\frac{\lambda_{\phi}}{2}\left(15\bar\phi^{4}-12\mu_{\phi}\bar\phi^{2}+\mu_{\phi}^{2}\right)+2g_{\rm int}
\left(\bar\chi^{2}+\bar\sigma^{2}\right)\Bigg]Q_{\phi}^{2}\notag\\
&+
\frac{1}{2}\Bigg[\frac{\lambda_{\chi}}{2}\left(15\bar\chi^{4}-12\mu_{\chi}\bar\chi^{2}+\mu_{\chi}^{2}\right)+2g_{\rm int}
\left(\bar\phi^{2}+\bar\sigma^{2}\right)\Bigg]Q_{\chi}^{2}\notag\\
&+
\frac{1}{2}\Bigg[\frac{\lambda_{\sigma}}{2}\left(15\bar\sigma^{4}-12\mu_{\sigma}\bar\sigma^{2}+\mu_{\sigma}^{2}\right)+2g_{\rm int}\left(\bar\phi^{2}+\bar\chi^{2}\right)\Bigg]Q_{\sigma}^{2}\notag\\
&+4g_{\rm int}\bar\phi\bar\chi Q_{\phi}Q_{\chi}+4g_{\rm int}\bar\phi\bar\sigma Q_{\phi}Q_{\sigma}+4g_{\rm int}\bar\chi\bar\sigma
Q_{\chi}Q_{\sigma}+\mathcal{O}(Q^{3}).
\label{eq:potential_quadratic_expansion}
\end{align}
Insert $N=1+\alpha$, $N_i=\partial_i\beta$ and $h_{ij}=a^2\delta_{ij}$ into the ADM action. Expand $N^{-1}=1-\alpha+\alpha^2+O(\alpha^3)$. For each field, square $\dot{\bar\varphi}_I+\dot Q_I-a^{-2}\partial_i\beta\,\partial_i Q_I$ before multiplying by $N^{-1}$. In the gravitational part use $NK^i{}_j=H\delta^i_j-a^{-2}\partial^i\partial_j\beta$. Collect terms of total degree two in $(Q_I,\alpha,\beta)$ to obtain
\begin{align}
S_{\rm ADM}^{(2)}&=\frac{1}{2}\int dt\,d^{3}x\,a^{3}\Bigg\{\dot Q_{\phi}^{\,2}+\dot Q_{\chi}^{\,2}+\dot Q_{\sigma}^{\,2}-\frac{\partial_{i}Q_{\phi}\partial_{i}Q_{\phi}
+\partial_{i}Q_{\chi}\partial_{i}Q_{\chi}+\partial_{i}Q_{\sigma}\partial_{i}Q_{\sigma}}{a^{2}}
\notag\\&
-V_{,\phi\phi}Q_{\phi}^{2}-V_{,\chi\chi}Q_{\chi}^{2}-V_{,\sigma\sigma}Q_{\sigma}^{2}-2V_{,\phi\chi}Q_{\phi}Q_{\chi}-2V_{,\phi\sigma}Q_{\phi}Q_{\sigma}
-2V_{,\chi\sigma}Q_{\chi}Q_{\sigma}\notag\\
&-
2\alpha\Big(\dot{\bar\phi}\dot Q_{\phi}+\dot{\bar\chi}\dot Q_{\chi}+\dot{\bar\sigma}\dot Q_{\sigma}+V_{,\phi}Q_{\phi}+V_{,\chi}Q_{\chi}+V_{,\sigma}Q_{\sigma}\Big)+\big(\dot{\bar\phi}^{\,2}+\dot{\bar\chi}^{\,2}+\dot{\bar\sigma}^{\,2}
\notag\\&
-6M_{\rm Pl}^{2}H^{2}\big)\alpha^{2}-\frac{2}{a^{2}}\Big(\dot{\bar\phi}\,\partial_{i}\beta\,\partial_{i}Q_{\phi}+\dot{\bar\chi}\,\partial_{i}\beta\,\partial_{i}Q_{\chi}
+\dot{\bar\sigma}\,\partial_{i}\beta\,\partial_{i}Q_{\sigma}\Big)-\frac{4M_{\rm Pl}^{2}H}{a^{2}}\notag\\
&
\times\alpha\partial^{2}\beta+\frac{M_{\rm Pl}^{2}}{a^{4}}\left[\left(\partial_{i}\partial_{j}\beta\right)\left(\partial_{i}\partial_{j}\beta\right)
-\left(\partial^{2}\beta\right)^{2}\right]\Bigg\}.
\label{eq:quadratic_action_before_constraints}
\end{align}
Integrate the shift terms by parts in space. The integral of $(\partial_i\partial_j\beta)^2-(\partial^2\beta)^2$ vanishes for periodic fields or vanishing boundary terms. Variation of $\beta$ gives $\partial^2(2M_{\rm Pl}^2H\alpha-\sum_I\dot{\bar\varphi}_I Q_I)=0$. For $k\ne0$ use Eq.~\eqref{eq:lapse_constraint}. In the lapse variation replace $\sum_I\dot{\bar\varphi}_I^2-6M_{\rm Pl}^2H^2$ by $-2V$ to recover Eq.~\eqref{eq:shift_constraint}.

\calcsection{Potential derivatives on the homogeneous background}

For each self-interaction expand $F_I(y)=\lambda_I(y^6-2\mu_I y^4+\mu_I^2y^2)/4$. Evaluate $F_I'$ and $F_I''$ at $y=\bar\varphi_I$. Differentiate each unordered mixed monomial once with respect to each field for $I\ne J$. This gives
\begin{align}
&V_{,\phi}=\frac{\lambda_{\phi}}{2}\left(3\bar\phi^{5}-4\mu_{\phi}\bar\phi^{3}+\mu_{\phi}^{2}\bar\phi\right)+2g_{\rm int}\bar\phi\left(\bar\chi^{2}+\bar\sigma^{2}\right),
\notag\\
&V_{,\chi}=\frac{\lambda_{\chi}}{2}\left(3\bar\chi^{5}-4\mu_{\chi}\bar\chi^{3}+\mu_{\chi}^{2}\bar\chi\right)+2g_{\rm int}\bar\chi\left(\bar\phi^{2}+\bar\sigma^{2}\right),
\notag\\
&V_{,\sigma}=\frac{\lambda_{\sigma}}{2}\left(3\bar\sigma^{5}-4\mu_{\sigma}\bar\sigma^{3}+\mu_{\sigma}^{2}\bar\sigma\right)+2g_{\rm int}\bar\sigma\left(\bar\phi^{2}+\bar\chi^{2}\right),
\notag\\
&V_{,\phi\phi}=\frac{\lambda_{\phi}}{2}\left(15\bar\phi^{4}-12\mu_{\phi}\bar\phi^{2}+\mu_{\phi}^{2}\right)+2g_{\rm int}\left(\bar\chi^{2}+\bar\sigma^{2}\right),
\notag\\
&V_{,\chi\chi}=\frac{\lambda_{\chi}}{2}\left(15\bar\chi^{4}-12\mu_{\chi}\bar\chi^{2}+\mu_{\chi}^{2}\right)+2g_{\rm int}\left(\bar\phi^{2}+\bar\sigma^{2}\right),
\notag\\
&V_{,\sigma\sigma}=\frac{\lambda_{\sigma}}{2}\left(15\bar\sigma^{4}-12\mu_{\sigma}\bar\sigma^{2}+\mu_{\sigma}^{2}\right)+2g_{\rm int}
\left(\bar\phi^{2}+\bar\chi^{2}\right),
\notag\\
&V_{,\phi\chi}=V_{,\chi\phi}=4g_{\rm int}\bar\phi\bar\chi, ~V_{,\phi\sigma}=V_{,\sigma\phi}=4g_{\rm int}\bar\phi\bar\sigma,
~V_{,\chi\sigma}=V_{,\sigma\chi}=4g_{\rm int}\bar\chi\bar\sigma.
\label{app:potential_derivatives_full}
\end{align}

\calcsection{Explicit effective-mass components}
\label{app:explicit_effective_mass_components}

Set $u_I=\dot{\bar\varphi}_I$. The product rule gives $a^{-3}d(a^3u_Iu_J/H)/dt=3u_Iu_J+(\dot u_Iu_J+u_I\dot u_J)/H-u_Iu_J\dot H/H^2$. Insert $\dot u_I=-3Hu_I-V_{,I}$ and $\dot H=-\sum_L u_L^2/(2M_{\rm Pl}^2)$. Subtraction of this derivative divided by $M_{\rm Pl}^2$ from $V_{,IJ}$ yields $V_{,IJ}+3u_Iu_J/M_{\rm Pl}^2+(u_IV_{,J}+u_JV_{,I})/(HM_{\rm Pl}^2)-u_Iu_J\sum_Lu_L^2/(2M_{\rm Pl}^4H^2)$. Substitution of the background derivatives gives

\begin{equation}
    \begin{split}
        \mathcal{C}_{\phi\phi}&=\frac{\lambda_{\phi}}{2}\left(15\bar\phi^{4}-12\mu_{\phi}\bar\phi^{2}+\mu_{\phi}^{2}\right)+2g_{\rm int}
\left(\bar\chi^{2}+\bar\sigma^{2}\right)+\frac{3\dot{\bar\phi}^{\,2}}{M_{\rm Pl}^{2}}
+\frac{2\dot{\bar\phi}}{M_{\rm Pl}^{2}H}
\\&\times\Bigg[\frac{\lambda_{\phi}}{2}\left(3\bar\phi^{5}-4\mu_{\phi}\bar\phi^{3}+\mu_{\phi}^{2}\bar\phi\right)
+2g_{\rm int}\bar\phi\left(\bar\chi^{2}+\bar\sigma^{2}\right)\Bigg]-
\frac{\dot{\bar\phi}^{\,2}\left(\dot{\bar\phi}^{\,2}+\dot{\bar\chi}^{\,2}+\dot{\bar\sigma}^{\,2}\right)}{2M_{\rm Pl}^{4}H^{2}},
\label{eq:Cphiphi}
    \end{split}
\end{equation}

\begin{equation}
    \begin{split}
        \mathcal{C}_{\chi\chi}={}&\frac{\lambda_{\chi}}{2}\left(15\bar\chi^{4}-12\mu_{\chi}\bar\chi^{2}+\mu_{\chi}^{2}\right)+2g_{\rm int}
\left(\bar\phi^{2}+\bar\sigma^{2}\right)+\frac{3\dot{\bar\chi}^{\,2}}{M_{\rm Pl}^{2}}+
\frac{2\dot{\bar\chi}}{M_{\rm Pl}^{2}H}\\
&\times\Bigg[\frac{\lambda_{\chi}}{2}\left(3\bar\chi^{5}-4\mu_{\chi}\bar\chi^{3}+\mu_{\chi}^{2}\bar\chi
\right)+2g_{\rm int}\bar\chi\left(\bar\phi^{2}+\bar\sigma^{2}\right)\Bigg]-
\frac{\dot{\bar\chi}^{\,2}\left(\dot{\bar\phi}^{\,2}+\dot{\bar\chi}^{\,2}+\dot{\bar\sigma}^{\,2}\right)}{2M_{\rm Pl}^{4}H^{2}},
\label{eq:Cchichi}
    \end{split}
\end{equation}

\begin{equation}
    \begin{split}
        \mathcal{C}_{\sigma\sigma}={}&\frac{\lambda_{\sigma}}{2}\left(15\bar\sigma^{4}-12\mu_{\sigma}\bar\sigma^{2}+\mu_{\sigma}^{2}\right)+2g_{\rm int}
\left(\bar\phi^{2}+\bar\chi^{2}\right)+\frac{3\dot{\bar\sigma}^{\,2}}{M_{\rm Pl}^{2}}+
\frac{2\dot{\bar\sigma}}{M_{\rm Pl}^{2}H}\\
&\times\Bigg[\frac{\lambda_{\sigma}}{2}\left(3\bar\sigma^{5}-4\mu_{\sigma}\bar\sigma^{3}+\mu_{\sigma}^{2}\bar\sigma\right)
+2g_{\rm int}\bar\sigma\left(\bar\phi^{2}+\bar\chi^{2}\right)\Bigg]-
\frac{\dot{\bar\sigma}^{\,2}\left(\dot{\bar\phi}^{\,2}+\dot{\bar\chi}^{\,2}+\dot{\bar\sigma}^{\,2}\right)}{2M_{\rm Pl}^{4}H^{2}},
\label{eq:Csigmasigma}
    \end{split}
\end{equation}

\begin{equation}
    \begin{split}
        \mathcal{C}_{\phi\chi}&=4g_{\rm int}\bar\phi\bar\chi+\frac{3\dot{\bar\phi}\dot{\bar\chi}}{M_{\rm Pl}^{2}}+
\frac{\dot{\bar\phi}}{M_{\rm Pl}^{2}H}\Bigg[\frac{\lambda_{\chi}}{2}\left(3\bar\chi^{5}-4\mu_{\chi}\bar\chi^{3}+\mu_{\chi}^{2}\bar\chi\right)+2g_{\rm int}\bar\chi
\left(\bar\phi^{2}+\bar\sigma^{2}\right)\Bigg]\\
&+
\frac{\dot{\bar\chi}}{M_{\rm Pl}^{2}H}\Bigg[\frac{\lambda_{\phi}}{2}\left(3\bar\phi^{5}-4\mu_{\phi}\bar\phi^{3}+\mu_{\phi}^{2}\bar\phi\right)+2g_{\rm int}\bar\phi
\left(\bar\chi^{2}+\bar\sigma^{2}\right)\Bigg]-
\frac{\dot{\bar\phi}\dot{\bar\chi}\left(\dot{\bar\phi}^{\,2}+\dot{\bar\chi}^{\,2}+\dot{\bar\sigma}^{\,2}\right)}{2M_{\rm Pl}^{4}H^{2}}=\mathcal{C}_{\chi\phi},
\label{eq:Cphichi}
    \end{split}
\end{equation}

\begin{equation}
    \begin{split}
        \mathcal{C}_{\phi\sigma}&=4g_{\rm int}\bar\phi\bar\sigma+\frac{3\dot{\bar\phi}\dot{\bar\sigma}}{M_{\rm Pl}^{2}}+
\frac{\dot{\bar\phi}}{M_{\rm Pl}^{2}H}\Bigg[\frac{\lambda_{\sigma}}{2}\left(3\bar\sigma^{5}-4\mu_{\sigma}\bar\sigma^{3}+\mu_{\sigma}^{2}\bar\sigma
\right)+2g_{\rm int}\bar\sigma\left(\bar\phi^{2}+\bar\chi^{2}\right)\Bigg]\\
&+
\frac{\dot{\bar\sigma}}{M_{\rm Pl}^{2}H}\Bigg[\frac{\lambda_{\phi}}{2}\left(3\bar\phi^{5}-4\mu_{\phi}\bar\phi^{3}+\mu_{\phi}^{2}\bar\phi\right)+2g_{\rm int}\bar\phi\left(\bar\chi^{2}+\bar\sigma^{2}\right)\Bigg]-
\frac{\dot{\bar\phi}\dot{\bar\sigma}\left(\dot{\bar\phi}^{\,2}+\dot{\bar\chi}^{\,2}+\dot{\bar\sigma}^{\,2}\right)}{2M_{\rm Pl}^{4}H^{2}}=\mathcal{C}_{\sigma\phi},
\label{eq:Cphisigma}
\end{split}
\end{equation}

\begin{equation}
    \begin{split}
        \mathcal{C}_{\chi\sigma}&=4g_{\rm int}\bar\chi\bar\sigma+\frac{3\dot{\bar\chi}\dot{\bar\sigma}}{M_{\rm Pl}^{2}}+\frac{\dot{\bar\chi}}{M_{\rm Pl}^{2}H}\Bigg[\frac{\lambda_{\sigma}}{2}\left(3\bar\sigma^{5}-4\mu_{\sigma}\bar\sigma^{3}+\mu_{\sigma}^{2}\bar\sigma\right)
+2g_{\rm int}\bar\sigma\left(\bar\phi^{2}+\bar\chi^{2}\right)\Bigg]\\
&+
\frac{\dot{\bar\sigma}}{M_{\rm Pl}^{2}H}\Bigg[\frac{\lambda_{\chi}}{2}\left(3\bar\chi^{5}-4\mu_{\chi}\bar\chi^{3}+\mu_{\chi}^{2}\bar\chi\right)+2g_{\rm int}\bar\chi\left(\bar\phi^{2}+\bar\sigma^{2}\right)\Bigg]-
\frac{\dot{\bar\chi}\dot{\bar\sigma}\left(\dot{\bar\phi}^{\,2}+\dot{\bar\chi}^{\,2}+\dot{\bar\sigma}^{\,2}\right)}{2M_{\rm Pl}^{4}H^{2}}=\mathcal{C}_{\sigma\chi}.
\label{eq:Cchisigma}
    \end{split}
\end{equation}

\calcsection{Six-mode Hamiltonian with defined kernels}

Using $a''/a=a^{2}\bigg(2H^{2}
-(\dot{\bar\phi}^{\,2}+\dot{\bar\chi}^{\,2}
+\dot{\bar\sigma}^{\,2})/(2M_{\rm Pl}^{2})\bigg)$, the three diagonal and three off-diagonal kernels are
\begin{equation}
    \begin{split}
&\mathcal B_{\phi\phi,\bm k}=\frac{a^{2}}{2k}
\bigg[\mathcal C_{\phi\phi}-2H^{2}
+\frac{\dot{\bar\phi}^{\,2}+\dot{\bar\chi}^{\,2}
+\dot{\bar\sigma}^{\,2}}{2M_{\rm Pl}^{2}}\bigg],~~~~~
\mathcal B_{\chi\chi,\bm k}=\frac{a^{2}}{2k}
\bigg[\mathcal C_{\chi\chi}-2H^{2}
+\frac{\dot{\bar\phi}^{\,2}+\dot{\bar\chi}^{\,2}
+\dot{\bar\sigma}^{\,2}}{2M_{\rm Pl}^{2}}\bigg],
\\&
\mathcal B_{\sigma\sigma,\bm k}=\frac{a^{2}}{2k}
\bigg[\mathcal C_{\sigma\sigma}-2H^{2}
+\frac{\dot{\bar\phi}^{\,2}+\dot{\bar\chi}^{\,2}
+\dot{\bar\sigma}^{\,2}}{2M_{\rm Pl}^{2}}\bigg],~
\mathcal B_{\phi\chi,\bm k}=\frac{a^{2}}{2k}\mathcal C_{\phi\chi},
~~ \mathcal B_{\phi\sigma,\bm k}
=\frac{a^{2}}{2k}\mathcal C_{\phi\sigma},~
\mathcal B_{\chi\sigma,\bm k}=\frac{a^{2}}{2k}\mathcal C_{\chi\sigma}.
\label{app:kernel_definitions}
    \end{split}
\end{equation}
Use $v_{I,\bm k}=(\hat a_{I,\bm k}+\hat a^\dagger_{I,-\bm k})/\sqrt{2k}$ and $\pi_{I,\bm k}=-i\sqrt{k/2}(\hat a_{I,\bm k}-\hat a^\dagger_{I,-\bm k})$. Add the two Fourier contributions at $\pm\bm k$ before normal ordering. The free kinetic and gradient terms cancel in the pair sector. The remaining bilinear $v_{I,\bm k}v_{J,-\bm k}$ supplies $1/(2k)$. Commute $\hat a_I$ through $\hat a_J^\dagger$ at equal momentum using $[\hat a_I,\hat a_J^\dagger]=\delta_{IJ}$. Combining the two orderings for $I\ne J$ gives
\begin{align}
\hat H_{\{\bm k,-\bm k\}}&=
\bigg(k+\mathcal B_{\phi\phi,\bm k}\bigg)
\bigg(\hat a_{\phi,\bm k}^{\dagger}\hat a_{\phi,\bm k}
+\hat a_{\phi,-\bm k}^{\dagger}\hat a_{\phi,-\bm k}+1\bigg)+\mathcal B_{\phi\phi,\bm k}
\bigg(\hat a_{\phi,\bm k}\hat a_{\phi,-\bm k}
+\hat a_{\phi,\bm k}^{\dagger}\hat a_{\phi,-\bm k}^{\dagger}\bigg)\notag\\
&+\bigg(k+\mathcal B_{\chi\chi,\bm k}\bigg)
\bigg(\hat a_{\chi,\bm k}^{\dagger}\hat a_{\chi,\bm k}
+\hat a_{\chi,-\bm k}^{\dagger}\hat a_{\chi,-\bm k}+1\bigg)+\mathcal B_{\chi\chi,\bm k}
\bigg(\hat a_{\chi,\bm k}\hat a_{\chi,-\bm k}
+\hat a_{\chi,\bm k}^{\dagger}\hat a_{\chi,-\bm k}^{\dagger}\bigg)\notag\\
&+\bigg(k+\mathcal B_{\sigma\sigma,\bm k}\bigg)
\bigg(\hat a_{\sigma,\bm k}^{\dagger}\hat a_{\sigma,\bm k}
+\hat a_{\sigma,-\bm k}^{\dagger}\hat a_{\sigma,-\bm k}+1\bigg)+\mathcal B_{\sigma\sigma,\bm k}
\bigg(\hat a_{\sigma,\bm k}\hat a_{\sigma,-\bm k}
+\hat a_{\sigma,\bm k}^{\dagger}\hat a_{\sigma,-\bm k}^{\dagger}\bigg)\notag\\
&+\mathcal B_{\phi\chi,\bm k}
\bigg(\hat a_{\phi,\bm k}^{\dagger}\hat a_{\chi,\bm k}
+\hat a_{\chi,\bm k}^{\dagger}\hat a_{\phi,\bm k}
+\hat a_{\phi,-\bm k}^{\dagger}\hat a_{\chi,-\bm k}+\hat a_{\chi,-\bm k}^{\dagger}\hat a_{\phi,-\bm k}
+\hat a_{\phi,\bm k}\hat a_{\chi,-\bm k}
+\hat a_{\chi,\bm k}\hat a_{\phi,-\bm k}\notag\\
&\qquad~~~~~+\hat a_{\phi,\bm k}^{\dagger}\hat a_{\chi,-\bm k}^{\dagger}
+\hat a_{\chi,\bm k}^{\dagger}\hat a_{\phi,-\bm k}^{\dagger}\bigg)\notag\\
&+\mathcal B_{\phi\sigma,\bm k}
\bigg(\hat a_{\phi,\bm k}^{\dagger}\hat a_{\sigma,\bm k}
+\hat a_{\sigma,\bm k}^{\dagger}\hat a_{\phi,\bm k}
+\hat a_{\phi,-\bm k}^{\dagger}\hat a_{\sigma,-\bm k}+\hat a_{\sigma,-\bm k}^{\dagger}\hat a_{\phi,-\bm k}
+\hat a_{\phi,\bm k}\hat a_{\sigma,-\bm k}
+\hat a_{\sigma,\bm k}\hat a_{\phi,-\bm k}\notag\\
&\qquad~~~~~+\hat a_{\phi,\bm k}^{\dagger}\hat a_{\sigma,-\bm k}^{\dagger}
+\hat a_{\sigma,\bm k}^{\dagger}\hat a_{\phi,-\bm k}^{\dagger}\bigg)\notag\\
&+\mathcal B_{\chi\sigma,\bm k}
\bigg(\hat a_{\chi,\bm k}^{\dagger}\hat a_{\sigma,\bm k}
+\hat a_{\sigma,\bm k}^{\dagger}\hat a_{\chi,\bm k}
+\hat a_{\chi,-\bm k}^{\dagger}\hat a_{\sigma,-\bm k}+\hat a_{\sigma,-\bm k}^{\dagger}\hat a_{\chi,-\bm k}
+\hat a_{\chi,\bm k}\hat a_{\sigma,-\bm k}
+\hat a_{\sigma,\bm k}\hat a_{\chi,-\bm k}\notag\\
&\qquad~~~~~+\hat a_{\chi,\bm k}^{\dagger}\hat a_{\sigma,-\bm k}^{\dagger}
+\hat a_{\sigma,\bm k}^{\dagger}\hat a_{\chi,-\bm k}^{\dagger}\bigg).
\label{app:bare_six_mode_hamiltonian}
\end{align}

\calcsection{From the unitary generator to the six-mode amplitudes}

Suppress the momentum label and denote the exponent in Eq.~\eqref{eq:original_field_six_mode_operator} by $G$. With $R=(\Lambda\Lambda^\dagger)^{1/2}$, the commutators are $[G,\hat{\boldsymbol a}_+]=\Lambda\hat{\boldsymbol a}_-^{\dagger T}$ and $[G,\hat{\boldsymbol a}_-^{\dagger T}]=\Lambda^\dagger\hat{\boldsymbol a}_+$. Apply the Baker--Campbell--Hausdorff expansion $e^G A e^{-G}=\sum_{m\ge0}\operatorname{ad}_G^m(A)/m!$, with $\operatorname{ad}_G(A)=[G,A]$. Two successive commutators multiply the annihilator column by $R^2$. Summing the even and odd orders separately gives
\begin{equation}
    \begin{split}
e^G\hat{\boldsymbol a}_+e^{-G}=\sum_{j=0}^\infty\bigg[
\frac{R^{2j}}{(2j)!}\hat{\boldsymbol a}_+
+\frac{R^{2j}\Lambda}{(2j+1)!}\hat{\boldsymbol a}_-^{\dagger T}\bigg]=\cosh R\,\hat{\boldsymbol a}_+
+\frac{\sinh R}{R}\Lambda\hat{\boldsymbol a}_-^{\dagger T},
    \end{split}
    \label{app:generator_transform}
\end{equation}
where the matrix functions use their continuous limits at zero. This operator annihilates the squeezed vacuum. Commuting $\hat{\boldsymbol a}_+$ through the creation exponential gives $Z\hat{\boldsymbol a}_-^{\dagger T}$ on the state. Equating the coefficients and writing $\Lambda=U\operatorname{diag}(r_se^{i\varphi_s})U^T$ gives
\begin{equation}
    \begin{split}
Z&=-\frac{\tanh R}{R}\Lambda=-U\operatorname{diag}(e^{i\varphi_s}\tanh r_s)U^T,\\
\mathcal N&=\sqrt{\det(\mathbb I_3-ZZ^\dagger)}=\prod_s(\cosh r_s)^{-1},
    \end{split}
    \label{app:generator_pairing}
\end{equation}
where the matrix function acts on the spectrum of $R$. For normalization only, introduce $\hat c^\dagger_{s,\pm\bm k}=\sum_I U_{Is}\hat a^\dagger_{I,\pm\bm k}$. A pair raised $m$ times gives $m!|m,m\rangle_s$. The factorial cancels the exponential coefficient. Each norm sum is $\sum_{m\ge0}\tanh^{2m}r_s=\cosh^2r_s$. Multiplying the three sums gives the stated normalization \cite{Botero:2003wov}.

Write $F=\sum_{IJ}Z_{IJ}\hat a_{I,+}^\dagger\hat a_{J,-}^\dagger$. Since $[[\hat a_{I,+},F],F]=0$, use $\hat a_{I,+}e^F=e^F(\hat a_{I,+}+\sum_M Z_{IM}\hat a_{M,-}^\dagger)$. Apply the analogous identity for $\hat a_{J,-}$ first. Commuting the second annihilator through the resulting creator gives
\begin{equation}
    \begin{split}
\hat a_{I,+}\hat a_{J,-}|\Psi\rangle
=\sum_L Z_{LJ}\hat a_{I,+}\hat a_{L,+}^\dagger|\Psi\rangle=\bigg[Z_{IJ}+\sum_{L,M}Z_{LJ}Z_{IM}
\hat a_{L,+}^\dagger\hat a_{M,-}^\dagger\bigg]|\Psi\rangle,
    \end{split}
    \label{app:contraction}
\end{equation}
where the scalar comes from $[\hat a_{I,+},\hat a_{L,+}^\dagger]=\delta_{IL}$. Contraction with the real symmetric $\mathcal B$ produces $\operatorname{Tr}(\mathcal B Z)$ and $Z\mathcal B Z$. Acting with a single annihilator in the two number-conserving terms produces $\mathcal A Z$ and $Z\mathcal A^T$. The derivative of the creation exponential gives only $Z'$ because its generators commute.

\calcsection{Numerical evolution and continuous channel labels}

Use $w_I=d\bar\varphi_I/dn$ and eliminate $H$ by $H^2=V/(3M_{\rm Pl}^2-\sum_I w_I^2/2)$. Integrate $dw_I/dn=-(3-\epsilon_H)w_I-V_{,I}/H^2$ up to the first upward crossing of $\epsilon_H=1$. Set $\eta(n_{\rm end})=0$ and integrate $d\eta/dn=e^{-n}/H$ backward. The initial conditions in Sec.~\ref{sec:three_field_hamiltonian} give $H_*\simeq2.87542\times10^{-5}$ in reduced Planck units at $n_*=-55$. Integrating backward from $\eta(n_{\rm end})=0$ gives $k\eta_*\simeq-1.02144$. The horizon marker therefore lies at $x_*=-\log(-k\eta_*)\simeq-0.021216$ in every figure.

For a check independent of the nonlinear equation, propagate the first block column of the canonical transformation,
\begin{equation}
    \begin{split}
i\frac{d}{d\eta}\begin{pmatrix}P\\ Q^*\end{pmatrix}
&=\begin{pmatrix}\mathcal A&\mathcal B\\-\mathcal B&-\mathcal A\end{pmatrix}
\begin{pmatrix}P\\ Q^*\end{pmatrix},\qquad
P(\eta_0)=\mathbb I_3,\quad Q(\eta_0)=0,
    \end{split}
    \label{eq:six_mode_heisenberg_matrix_evolution}
\end{equation}
Use $PP^\dagger-QQ^\dagger=\mathbb I_3$ and $PQ^T=QP^T$ to invert the transformation. The initial annihilator condition gives $P^\dagger Z=Q^T$. Solve this linear system for $Z$. Since $Q^T Q^*=P^\dagger P-\mathbb I_3$, multiplication by the adjoint gives $ZZ^\dagger=\mathbb I_3-(PP^\dagger)^{-1}$. Thus an eigenvector $u_s$ of $QQ^\dagger$ with eigenvalue $\nu_s$ has eigenvalue $\nu_s/(1+\nu_s)$ under $ZZ^\dagger$. For a nonzero resolved channel use
\begin{equation}
    \begin{split}
r_s&=\operatorname{arsinh}\sqrt{\nu_s},\quad
\varphi_s=\arg[-u_s^\dagger Z u_s^*],\quad
\mathcal N=\prod_s(1+\nu_s)^{-1/2},
    \end{split}
    \label{app:tracking}
\end{equation}
where the minus sign follows from the convention for the creation exponential. At exit we order the strengths from largest to smallest and make the largest component of each column real and positive. We proceed in both time directions. At each step we maximize the sum of absolute overlaps over the six permutations and rephase each column to make its matched overlap positive. This discretizes parallel transport. The initial vacuum fixes no angles or directions.

In the chart used in Fig.~\ref{fig:squeezing_parameters_evolution} the denominators $U_{\phi1}$ and $U_{\sigma2}$ are nonzero. Orthogonality gives
\begin{equation}
    \begin{split}
u_1&\propto(1,w_1,w_2)^T,\quad
u_2\propto\bigg(w_3,-\frac{w_3+w_2^*}{w_1^*},1\bigg)^T,\quad
u_3\propto(u_1\times u_2)^*,
    \end{split}
    \label{app:chart}
\end{equation}
where $w_1\ne0$ on the sampled nonvacuum interval. Normalize each column and impose the same phase prescription. A different nonzero component can be chosen as pivot outside this chart. For $(I,J,s)=(\chi,\phi,1),(\sigma,\phi,1),(\phi,\sigma,2)$ in order, the quotient rule gives
\begin{equation}
    \begin{split}
w_j'=\frac{\sum_t(U_{It}-w_jU_{Jt})K_{ts}}{U_{Js}},\quad
(\operatorname{Re}w_j)'=\operatorname{Re}(w_j'),\quad
(\operatorname{Im}w_j)'=\operatorname{Im}(w_j'),
    \end{split}
    \label{app:chart_rates}
\end{equation}
where the term with $t=s$ cancels. These six real rates follow from Eq.~\eqref{eq:three_mixing_generators}. They describe the change in the field composition of the state.

\calcsection{Six-mode squeezed wavefunction in the original field basis}
We omit the common phase $e^{i\gamma_{\bm k}}$ in the wavefunctions below. Expanding the six symmetric amplitudes in Eq.~\eqref{eq:six_mode_state_with_Z_entries} gives

\begin{align}
|\Psi_{6,\bm k}\rangle&=
\frac{1}{\cosh r_{1,\bm k}\cosh r_{2,\bm k}\cosh r_{3,\bm k}}\exp\bigg\{
\notag\\&
-\bigg(U_{\phi1,\bm k}^{2}e^{i\varphi_{1,\bm k}}\tanh r_{1,\bm k}
+U_{\phi2,\bm k}^{2}e^{i\varphi_{2,\bm k}}\tanh r_{2,\bm k}+U_{\phi3,\bm k}^{2}e^{i\varphi_{3,\bm k}}\tanh r_{3,\bm k}\bigg)
\hat a_{\phi,\bm k}^{\dagger}\hat a_{\phi,-\bm k}^{\dagger}\notag\\
&
-\bigg(U_{\chi1,\bm k}^{2}e^{i\varphi_{1,\bm k}}\tanh r_{1,\bm k}
+U_{\chi2,\bm k}^{2}e^{i\varphi_{2,\bm k}}\tanh r_{2,\bm k}+U_{\chi3,\bm k}^{2}e^{i\varphi_{3,\bm k}}\tanh r_{3,\bm k}\bigg)
\hat a_{\chi,\bm k}^{\dagger}\hat a_{\chi,-\bm k}^{\dagger}\notag\\
&
-\bigg(U_{\sigma1,\bm k}^{2}e^{i\varphi_{1,\bm k}}\tanh r_{1,\bm k}
+U_{\sigma2,\bm k}^{2}e^{i\varphi_{2,\bm k}}\tanh r_{2,\bm k}+U_{\sigma3,\bm k}^{2}e^{i\varphi_{3,\bm k}}\tanh r_{3,\bm k}\bigg)
\hat a_{\sigma,\bm k}^{\dagger}\hat a_{\sigma,-\bm k}^{\dagger}
\notag\\
&-\bigg(U_{\phi1,\bm k}U_{\chi1,\bm k}e^{i\varphi_{1,\bm k}}\tanh r_{1,\bm k}
+U_{\phi2,\bm k}U_{\chi2,\bm k}e^{i\varphi_{2,\bm k}}\tanh r_{2,\bm k}
+U_{\phi3,\bm k}U_{\chi3,\bm k}e^{i\varphi_{3,\bm k}}\tanh r_{3,\bm k}\bigg)\notag\\
&\qquad\times\bigg(\hat a_{\phi,\bm k}^{\dagger}\hat a_{\chi,-\bm k}^{\dagger}
+\hat a_{\chi,\bm k}^{\dagger}\hat a_{\phi,-\bm k}^{\dagger}\bigg)\notag\\
&-\bigg(U_{\phi1,\bm k}U_{\sigma1,\bm k}e^{i\varphi_{1,\bm k}}\tanh r_{1,\bm k}
+U_{\phi2,\bm k}U_{\sigma2,\bm k}e^{i\varphi_{2,\bm k}}\tanh r_{2,\bm k}
+U_{\phi3,\bm k}U_{\sigma3,\bm k}e^{i\varphi_{3,\bm k}}\tanh r_{3,\bm k}\bigg)\notag\\
&\qquad\times\bigg(\hat a_{\phi,\bm k}^{\dagger}\hat a_{\sigma,-\bm k}^{\dagger}
+\hat a_{\sigma,\bm k}^{\dagger}\hat a_{\phi,-\bm k}^{\dagger}\bigg)\notag\\
&-\bigg(U_{\chi1,\bm k}U_{\sigma1,\bm k}e^{i\varphi_{1,\bm k}}\tanh r_{1,\bm k}
+U_{\chi2,\bm k}U_{\sigma2,\bm k}e^{i\varphi_{2,\bm k}}\tanh r_{2,\bm k}
+U_{\chi3,\bm k}U_{\sigma3,\bm k}e^{i\varphi_{3,\bm k}}\tanh r_{3,\bm k}\bigg)\notag\\
&\qquad\times\bigg(\hat a_{\chi,\bm k}^{\dagger}\hat a_{\sigma,-\bm k}^{\dagger}
+\hat a_{\sigma,\bm k}^{\dagger}\hat a_{\chi,-\bm k}^{\dagger}\bigg)
\bigg\}|0\rangle.
\label{app:bare_six_mode_state}
\end{align}
Expand $e^F=\prod_{I,J}\exp(Z_{IJ}\hat a_{I,+}^\dagger\hat a_{J,-}^\dagger)$ using commutativity. For each ordered entry use the Taylor coefficient $Z_{IJ}^{t_{IJ}}/t_{IJ}!$. This yields
\begin{equation}
    \begin{split}
&\exp\bigg[\sum_{I,J}Z_{IJ,\bm k}\hat a_{I,\bm k}^{\dagger}\hat a_{J,-\bm k}^{\dagger}\bigg]=\prod_{I,J\in\{\phi,\chi,\sigma\}}
\sum_{t_{IJ}=0}^{\infty}\frac{Z_{IJ,\bm k}^{\,t_{IJ}}}{t_{IJ}!}
\bigg(\hat a_{I,\bm k}^{\dagger}\hat a_{J,-\bm k}^{\dagger}\bigg)^{t_{IJ}},\\
&~~~~~~~~~~~~~~~~n_I=\sum_{J=\phi,\chi,\sigma}t_{IJ},
\quad m_J=\sum_{I=\phi,\chi,\sigma}t_{IJ}.
\label{app:pairing_multinomial_step}
    \end{split}
\end{equation}
The first equality assigns an independent nonnegative counter to every ordered field pair. The second line counts how many creation operators act in each of the six physical modes. In particular, $t_{\phi\chi}$ and $t_{\chi\phi}$ refer to different final momentum states despite sharing the same amplitude $Z_{\phi\chi,\bm k}$. For fixed occupations, only counters satisfying these row and column conditions contribute. Converting the resulting products of creation operators into normalized Fock states supplies the factor $\sqrt{n_{\phi}!n_{\chi}!n_{\sigma}!m_{\phi}!m_{\chi}!m_{\sigma}!}$. The coefficient of every original-field occupation state is therefore explicit. For nonnegative integers $n_{\phi},n_{\chi},n_{\sigma}$ and $m_{\phi},m_{\chi},m_{\sigma}$, let the nine nonnegative integers $t_{\phi\phi},t_{\phi\chi},t_{\phi\sigma},t_{\chi\phi}, t_{\chi\chi},t_{\chi\sigma},t_{\sigma\phi},t_{\sigma\chi}, t_{\sigma\sigma}$ obey $t_{\phi\phi}+t_{\phi\chi}+t_{\phi\sigma}=n_{\phi}$, $t_{\chi\phi}+t_{\chi\chi}+t_{\chi\sigma}=n_{\chi}$, $t_{\sigma\phi}+t_{\sigma\chi}+t_{\sigma\sigma}=n_{\sigma}$, $t_{\phi\phi}+t_{\chi\phi}+t_{\sigma\phi}=m_{\phi}$, $t_{\phi\chi}+t_{\chi\chi}+t_{\sigma\chi}=m_{\chi}$, and $t_{\phi\sigma}+t_{\chi\sigma}+t_{\sigma\sigma}=m_{\sigma}$. Then the exact occupation-basis wavefunction is
\begin{align}
&\langle n_{\phi},n_{\chi},n_{\sigma},m_{\phi},m_{\chi},m_{\sigma}|\Psi_{6,\bm k}\rangle=\frac{\sqrt{n_{\phi}!n_{\chi}!n_{\sigma}!m_{\phi}!m_{\chi}!m_{\sigma}!}}
{\cosh r_{1,\bm k}\cosh r_{2,\bm k}\cosh r_{3,\bm k}}
\sum_{\substack{t_{IJ}\ge0\notag\\\sum_Jt_{IJ}=n_I\notag\\\sum_It_{IJ}=m_J}}\Bigg\{\notag\\
&\times\frac{\bigg(-U_{\phi1,\bm k}^{2}e^{i\varphi_{1,\bm k}}\tanh r_{1,\bm k}
-U_{\phi2,\bm k}^{2}e^{i\varphi_{2,\bm k}}\tanh r_{2,\bm k}
-U_{\phi3,\bm k}^{2}e^{i\varphi_{3,\bm k}}\tanh r_{3,\bm k}\bigg)^{t_{\phi\phi}}}{t_{\phi\phi}!}\notag\\
&\times\frac{\bigg(-U_{\chi1,\bm k}^{2}e^{i\varphi_{1,\bm k}}\tanh r_{1,\bm k}
-U_{\chi2,\bm k}^{2}e^{i\varphi_{2,\bm k}}\tanh r_{2,\bm k}
-U_{\chi3,\bm k}^{2}e^{i\varphi_{3,\bm k}}\tanh r_{3,\bm k}\bigg)^{t_{\chi\chi}}}{t_{\chi\chi}!}\notag\\
&\times\frac{\bigg(-U_{\sigma1,\bm k}^{2}e^{i\varphi_{1,\bm k}}\tanh r_{1,\bm k}
-U_{\sigma2,\bm k}^{2}e^{i\varphi_{2,\bm k}}\tanh r_{2,\bm k}
-U_{\sigma3,\bm k}^{2}e^{i\varphi_{3,\bm k}}\tanh r_{3,\bm k}\bigg)^{t_{\sigma\sigma}}}{t_{\sigma\sigma}!}\notag\\
&\times\frac{\bigg(-U_{\phi1,\bm k}U_{\chi1,\bm k}e^{i\varphi_{1,\bm k}}\tanh r_{1,\bm k}
-U_{\phi2,\bm k}U_{\chi2,\bm k}e^{i\varphi_{2,\bm k}}\tanh r_{2,\bm k}
-U_{\phi3,\bm k}U_{\chi3,\bm k}e^{i\varphi_{3,\bm k}}\tanh r_{3,\bm k}\bigg)^{t_{\phi\chi}+t_{\chi\phi}}}{t_{\phi\chi}!t_{\chi\phi}!}\notag\\
&\times\frac{\bigg(-U_{\phi1,\bm k}U_{\sigma1,\bm k}e^{i\varphi_{1,\bm k}}\tanh r_{1,\bm k}
-U_{\phi2,\bm k}U_{\sigma2,\bm k}e^{i\varphi_{2,\bm k}}\tanh r_{2,\bm k}
-U_{\phi3,\bm k}U_{\sigma3,\bm k}e^{i\varphi_{3,\bm k}}\tanh r_{3,\bm k}\bigg)^{t_{\phi\sigma}+t_{\sigma\phi}}}{t_{\phi\sigma}!t_{\sigma\phi}!}\notag\\
&\times\frac{\bigg(-U_{\chi1,\bm k}U_{\sigma1,\bm k}e^{i\varphi_{1,\bm k}}\tanh r_{1,\bm k}
-U_{\chi2,\bm k}U_{\sigma2,\bm k}e^{i\varphi_{2,\bm k}}\tanh r_{2,\bm k}
-U_{\chi3,\bm k}U_{\sigma3,\bm k}e^{i\varphi_{3,\bm k}}\tanh r_{3,\bm k}\bigg)^{t_{\chi\sigma}+t_{\sigma\chi}}}{t_{\chi\sigma}!t_{\sigma\chi}!}\Bigg\}.
\label{app:bare_original_fock_amplitude}
\end{align}
The summation symbol in \appref{app:bare_original_fock_amplitude} stands for the nine ordered counters in \appref{app:pairing_multinomial_step}, subject to the six occupation constraints stated immediately above it. The sum is zero when its occupation constraints have no nonnegative solution.
Keep $t_{IJ}$ and $t_{JI}$ independent when replacing $Z_{JI}$ by $Z_{IJ}$. For each row and column use $(a^\dagger)^m|0\rangle=\sqrt{m!}|m\rangle$. The resulting prefactor is $\sqrt{\prod_I n_I!\prod_J m_J!}$.

The Fock coefficient can be tested in the lowest nontrivial sectors. The amplitudes of the states containing only $\hat a_{\phi,\bm k}^{\dagger}\hat a_{\chi,-\bm k}^{\dagger}|0\rangle$ and only $\hat a_{\chi,\bm k}^{\dagger}\hat a_{\phi,-\bm k}^{\dagger}|0\rangle$ both equal the normalization times $Z_{\phi\chi,\bm k}$. For one $\phi$ and one $\chi$ quantum at each momentum, the amplitude is the normalization times $Z_{\phi\phi,\bm k}Z_{\chi\chi,\bm k}+Z_{\phi\chi,\bm k}^{2}$. The first term creates two same-field pairs. The second term creates two cross-field pairs with opposite orderings. This interference is lost if the state is replaced by a product of three squeezing operator in the original field basis.

The operator state also determines the Schr\"odinger wavefunction of the canonical field amplitudes. The nullifier $\bigg(\hat a_{I,\bm k}-\sum_JZ_{IJ,\bm k} \hat a_{J,-\bm k}^{\dagger}\bigg)|\Psi_{6,\bm k}\rangle=0$ follows by commuting an annihilator through the pair exponential. Using the canonical definitions $v_{I,\bm k}=
\bigg(\hat a_{I,\bm k}+\hat a_{I,-\bm k}^{\dagger}\bigg)/\sqrt{2k}$ and $\pi_{I,\bm k}=-i\sqrt{k/2}
\bigg(\hat a_{I,\bm k}-\hat a_{I,-\bm k}^{\dagger}\bigg)$, we use $\pi_{I,\bm k}=-i\partial/\partial v_{I,\bm k}^{*}$ in the field-amplitude representation. Acting with the nullifier
on $\psi_{\bm k}$ gives a first-order equation that determines its dependence on all three complex field amplitudes,
\begin{equation}
    \begin{split}
\bigg(\mathbb I_{3}+Z_{\bm k}\bigg)
\frac{\partial\psi_{\bm k}}
{\partial\boldsymbol v_{\bm k}^{*}}
={}&-k\bigg(\mathbb I_{3}-Z_{\bm k}\bigg)
\boldsymbol v_{\bm k}\psi_{\bm k}.
\label{app:coordinate_nullifier_equation}
    \end{split}
\end{equation}
Use $\boldsymbol v_{-\bm k}=\boldsymbol v_{\bm k}^*$ and multiply the differential equation by $(\mathbb I_3+Z_{\bm k})^{-1}$. Integrating the logarithmic derivative gives $-\boldsymbol v^\dagger\Omega\boldsymbol v$ up to a constant. The conjugate momentum-sector equation fixes the remaining dependence on $\boldsymbol v$. For $A=\Omega+\Omega^\dagger$ use $\int_{\mathbb C^3}d^6v\,e^{-v^\dagger Av}=\pi^3/\det A$. Positivity follows from $(\mathbb I_3+Z)^\dagger A(\mathbb I_3+Z)=2k(\mathbb I_3-Z^\dagger Z)$.

Write the integration phase as $\gamma^{(v)}_{\bm k}$. In the coordinate representation the constant term in the Schr\"odinger equation gives $(\gamma^{(v)}_{\bm k})'=-\operatorname{Re}\operatorname{Tr}\Omega_{\bm k}$. The normalized result is
\begin{equation}
    \begin{split}
\psi_{\bm k}(\boldsymbol v_{\bm k},\eta)={}&e^{i\gamma^{(v)}_{\bm k}(\eta)}
\frac{\det[2\operatorname{Re}\Omega_{\bm k}(\eta)]^{1/2}}{\pi^{3/2}}
\exp[-\boldsymbol v_{\bm k}^{\dagger}\Omega_{\bm k}(\eta)\boldsymbol v_{\bm k}],\\
\Omega_{\bm k}={}&k(\mathbb I_{3}-Z_{\bm k})(\mathbb I_{3}+Z_{\bm k})^{-1}.
\label{eq:original_field_six_mode_coordinate_wavefunction}
    \end{split}
\end{equation}

\calcsection{Four-mode limit of the squeezed vacuum}

Set $Z_{\phi\sigma}=Z_{\chi\sigma}=0$. Then $Z=Z_{\rm act}\oplus Z_{\sigma\sigma}$ and $\det(\mathbb I_3-ZZ^\dagger)=(1-|Z_{\sigma\sigma}|^2)\det(\mathbb I_2-Z_{\rm act}Z_{\rm act}^\dagger)$. Split the exponential into commuting factors. Projecting on the normalized active sector, or setting $Z_{\sigma\sigma}=0$ and omitting its vacuum factor, gives
\begin{equation}
\begin{aligned}
|\Psi_{4,\bm{k}}\rangle_{\phi\chi}&=\frac{1}{\cosh r_{1,\bm{k}}\cosh r_{2,\bm{k}}}\exp\Bigg\{
\\
&-\Big(U_{\phi1,\bm{k}}^{2}e^{i\varphi_{1,\bm{k}}}\tanh r_{1,\bm{k}}+U_{\phi2,\bm{k}}^{2}e^{i\varphi_{2,\bm{k}}}\tanh r_{2,\bm{k}}\Big)\hat a_{\phi,\bm{k}}^{\dagger}\hat a_{\phi,-\bm{k}}^{\dagger}
\\
&-\Big(U_{\chi1,\bm{k}}^{2}e^{i\varphi_{1,\bm{k}}}\tanh r_{1,\bm{k}}+U_{\chi2,\bm{k}}^{2}e^{i\varphi_{2,\bm{k}}}\tanh r_{2,\bm{k}}\Big)\hat a_{\chi,\bm{k}}^{\dagger}\hat a_{\chi,-\bm{k}}^{\dagger}
\\
&-\Big(U_{\phi1,\bm{k}}U_{\chi1,\bm{k}}e^{i\varphi_{1,\bm{k}}}\tanh r_{1,\bm{k}}+U_{\phi2,\bm{k}}U_{\chi2,\bm{k}}e^{i\varphi_{2,\bm{k}}}\tanh r_{2,\bm{k}}\Big)
\\
&\times\left(\hat a_{\phi,\bm{k}}^{\dagger}\hat a_{\chi,-\bm{k}}^{\dagger}+\hat a_{\chi,\bm{k}}^{\dagger}\hat a_{\phi,-\bm{k}}^{\dagger}\right)\Bigg\}|0\rangle .
\end{aligned}
\label{eq:recovered_four_mode_state}
\end{equation}
For one remaining direction put $r_2=0$ and align the first column with $\phi$. Expanding the remaining exponential yields $\sum_{m\ge0}(-e^{i\varphi_1}\tanh r_1)^m |m,m\rangle/\cosh r_1$.

\calcsection{Component equations for the pairing matrix}
Substitute $\mathcal A=k\mathbb I_3+\mathcal B$ into Eq.~\eqref{eq:six_mode_matrix_riccati_equation}. Group the four terms containing $\mathcal B$ into $(\mathbb I_3+Z)\mathcal B(\mathbb I_3+Z)$. With $T_{IJ}=\delta_{IJ}+Z_{IJ}$ the entry $iZ'_{IJ}-2kZ_{IJ}$ equals $\sum_L\mathcal B_{LL}T_{IL}T_{JL}+\sum_{L<M}\mathcal B_{LM}(T_{IL}T_{JM}+T_{IM}T_{JL})$. Expanding the six independent entries gives
\begin{equation}
    \begin{split}
iZ_{\phi\phi,\bm{k}}'&=2kZ_{\phi\phi,\bm{k}}+\frac{a^{2}\mathcal{C}_{\phi\phi}-a''/a}{2k}(1+Z_{\phi\phi,\bm{k}})^{2}+\frac{a^{2}\mathcal{C}_{\chi\chi}-a''/a}{2k}Z_{\phi\chi,\bm{k}}^{2}+\frac{a^{2}\mathcal{C}_{\sigma\sigma}-a''/a}{2k}
Z_{\phi\sigma,\bm{k}}^{2}
\\&
+\frac{a^{2}\mathcal{C}_{\phi\chi}}{k}Z_{\phi\chi,\bm{k}}(1+Z_{\phi\phi,\bm{k}})+\frac{a^{2}\mathcal{C}_{\phi\sigma}}{k}Z_{\phi\sigma,\bm{k}}(1+Z_{\phi\phi,\bm{k}})
+\frac{a^{2}\mathcal{C}_{\chi\sigma}}{k}Z_{\phi\chi,\bm{k}}Z_{\phi\sigma,\bm{k}},
\label{eq:riccati_phiphi}
    \end{split}
\end{equation}
\begin{equation}
    \begin{split}
iZ_{\chi\chi,\bm{k}}'&=2kZ_{\chi\chi,\bm{k}}+\frac{a^{2}\mathcal{C}_{\phi\phi}-a''/a}{2k}Z_{\phi\chi,\bm{k}}^{2}+\frac{a^{2}\mathcal{C}_{\chi\chi}-a''/a}{2k}
(1+Z_{\chi\chi,\bm{k}})^{2}+\frac{a^{2}\mathcal{C}_{\sigma\sigma}-a''/a}{2k}
Z_{\chi\sigma,\bm{k}}^{2}
\\&
+\frac{a^{2}\mathcal{C}_{\phi\chi}}{k}Z_{\phi\chi,\bm{k}}(1+Z_{\chi\chi,\bm{k}})+\frac{a^{2}\mathcal{C}_{\phi\sigma}}{k}Z_{\phi\chi,\bm{k}}Z_{\chi\sigma,\bm{k}}
+\frac{a^{2}\mathcal{C}_{\chi\sigma}}{k}Z_{\chi\sigma,\bm{k}}(1+Z_{\chi\chi,\bm{k}}),
\label{eq:riccati_chichi}
    \end{split}
\end{equation}
\begin{equation}
    \begin{split}
iZ_{\sigma\sigma,\bm{k}}'&=2kZ_{\sigma\sigma,\bm{k}}+\frac{a^{2}\mathcal{C}_{\phi\phi}-a''/a}{2k}Z_{\phi\sigma,\bm{k}}^{2}+\frac{a^{2}\mathcal{C}_{\chi\chi}-a''/a}{2k}
Z_{\chi\sigma,\bm{k}}^{2}+\frac{a^{2}\mathcal{C}_{\sigma\sigma}-a''/a}{2k}(1+Z_{\sigma\sigma,\bm{k}})^{2}
\\&
+\frac{a^{2}\mathcal{C}_{\phi\chi}}{k}Z_{\phi\sigma,\bm{k}}Z_{\chi\sigma,\bm{k}}+\frac{a^{2}\mathcal{C}_{\phi\sigma}}{k}Z_{\phi\sigma,\bm{k}}
(1+Z_{\sigma\sigma,\bm{k}})+\frac{a^{2}\mathcal{C}_{\chi\sigma}}{k}Z_{\chi\sigma,\bm{k}}(1+Z_{\sigma\sigma,\bm{k}}),
\label{eq:riccati_sigmasigma}
    \end{split}
\end{equation}
\begin{equation}
    \begin{split}
iZ_{\phi\chi,\bm{k}}'&=2kZ_{\phi\chi,\bm{k}}+\frac{a^{2}\mathcal{C}_{\phi\phi}-a''/a}{2k}Z_{\phi\chi,\bm{k}}(1+Z_{\phi\phi,\bm{k}})+\frac{a^{2}\mathcal{C}_{\chi\chi}-a''/a}{2k}Z_{\phi\chi,\bm{k}}(1+Z_{\chi\chi,\bm{k}})\\
&+\frac{a^{2}\mathcal{C}_{\sigma\sigma}-a''/a}{2k}Z_{\phi\sigma,\bm{k}}Z_{\chi\sigma,\bm{k}}+\frac{a^{2}\mathcal{C}_{\phi\chi}}{2k}
\left[(1+Z_{\phi\phi,\bm{k}})(1+Z_{\chi\chi,\bm{k}})+Z_{\phi\chi,\bm{k}}^{2}\right]\\
&+\frac{a^{2}\mathcal{C}_{\phi\sigma}}{2k}\left[Z_{\chi\sigma,\bm{k}}(1+Z_{\phi\phi,\bm{k}})+Z_{\phi\chi,\bm{k}}Z_{\phi\sigma,\bm{k}}\right]+\frac{a^{2}\mathcal{C}_{\chi\sigma}}{2k}\left[Z_{\phi\sigma,\bm{k}}(1+Z_{\chi\chi,\bm{k}})+Z_{\phi\chi,\bm{k}}Z_{\chi\sigma,\bm{k}}\right],
\label{eq:riccati_phichi}
    \end{split}
\end{equation}
\begin{equation}
    \begin{split}
iZ_{\phi\sigma,\bm{k}}'&=2kZ_{\phi\sigma,\bm{k}}+\frac{a^{2}\mathcal{C}_{\phi\phi}-a''/a}{2k}Z_{\phi\sigma,\bm{k}}(1+Z_{\phi\phi,\bm{k}})+\frac{a^{2}\mathcal{C}_{\chi\chi}-a''/a}{2k}Z_{\phi\chi,\bm{k}}Z_{\chi\sigma,\bm{k}}
\\
&+\frac{a^{2}\mathcal{C}_{\sigma\sigma}-a''/a}{2k}Z_{\phi\sigma,\bm{k}}(1+Z_{\sigma\sigma,\bm{k}})+\frac{a^{2}\mathcal{C}_{\phi\chi}}{2k}\left[Z_{\chi\sigma,\bm{k}}(1+Z_{\phi\phi,\bm{k}})+Z_{\phi\chi,\bm{k}}Z_{\phi\sigma,\bm{k}}\right]
\\
&+\frac{a^{2}\mathcal{C}_{\phi\sigma}}{2k}\left[(1+Z_{\phi\phi,\bm{k}})(1+Z_{\sigma\sigma,\bm{k}})+Z_{\phi\sigma,\bm{k}}^{2}\right]+\frac{a^{2}\mathcal{C}_{\chi\sigma}}{2k}
\left[Z_{\phi\chi,\bm{k}}(1+Z_{\sigma\sigma,\bm{k}})+Z_{\phi\sigma,\bm{k}}Z_{\chi\sigma,\bm{k}}\right],
\label{eq:riccati_phisigma}
    \end{split}
\end{equation}
\begin{equation}
    \begin{split}
iZ_{\chi\sigma,\bm{k}}'&=2kZ_{\chi\sigma,\bm{k}}+\frac{a^{2}\mathcal{C}_{\phi\phi}-a''/a}{2k}Z_{\phi\chi,\bm{k}}Z_{\phi\sigma,\bm{k}}+\frac{a^{2}\mathcal{C}_{\chi\chi}-a''/a}{2k}Z_{\chi\sigma,\bm{k}}(1+Z_{\chi\chi,\bm{k}})
\\
&+\frac{a^{2}\mathcal{C}_{\sigma\sigma}-a''/a}{2k}Z_{\chi\sigma,\bm{k}}(1+Z_{\sigma\sigma,\bm{k}})+\frac{a^{2}\mathcal{C}_{\phi\chi}}{2k}\left[Z_{\phi\sigma,\bm{k}}(1+Z_{\chi\chi,\bm{k}})+Z_{\phi\chi,\bm{k}}Z_{\chi\sigma,\bm{k}}\right]
\\
&+\frac{a^{2}\mathcal{C}_{\phi\sigma}}{2k}\left[Z_{\phi\chi,\bm{k}}(1+Z_{\sigma\sigma,\bm{k}})+Z_{\phi\sigma,\bm{k}}Z_{\chi\sigma,\bm{k}}\right]+\frac{a^{2}\mathcal{C}_{\chi\sigma}}{2k}
\left[(1+Z_{\chi\chi,\bm{k}})(1+Z_{\sigma\sigma,\bm{k}})+Z_{\chi\sigma,\bm{k}}^{2}\right].
\label{eq:riccati_chisigma}
    \end{split}
\end{equation}

\calcsection{Pairing amplitudes and evolution of the principal basis}

Insert $d_s=e^{i\varphi_s}\tanh r_s$ into $Z=-\sum_s d_s u_su_s^T$ and collect each ordered field pair. The entries are
\begin{align}
&~~~~~~~~~~~Z_{\phi\phi,\bm{k}}=-U_{\phi1,\bm{k}}^{2}e^{i\varphi_{1,\bm{k}}}\tanh r_{1,\bm{k}}-U_{\phi2,\bm{k}}^{2}e^{i\varphi_{2,\bm{k}}}\tanh r_{2,\bm{k}}-U_{\phi3,\bm{k}}^{2}e^{i\varphi_{3,\bm{k}}}\tanh r_{3,\bm{k}},
\notag\\&
~~~~~~~~~~~Z_{\chi\chi,\bm{k}}=-U_{\chi1,\bm{k}}^{2}e^{i\varphi_{1,\bm{k}}}\tanh r_{1,\bm{k}}-U_{\chi2,\bm{k}}^{2}e^{i\varphi_{2,\bm{k}}}\tanh r_{2,\bm{k}}-U_{\chi3,\bm{k}}^{2}e^{i\varphi_{3,\bm{k}}}\tanh r_{3,\bm{k}},
\notag\\&
~~~~~~~~~~~Z_{\sigma\sigma,\bm{k}}=-U_{\sigma1,\bm{k}}^{2}e^{i\varphi_{1,\bm{k}}}\tanh r_{1,\bm{k}}-U_{\sigma2,\bm{k}}^{2}e^{i\varphi_{2,\bm{k}}}\tanh r_{2,\bm{k}}-U_{\sigma3,\bm{k}}^{2}e^{i\varphi_{3,\bm{k}}}\tanh r_{3,\bm{k}},
\notag\\&
Z_{\phi\chi,\bm{k}}=-U_{\phi1,\bm{k}}U_{\chi1,\bm{k}}e^{i\varphi_{1,\bm{k}}}\tanh r_{1,\bm{k}}-U_{\phi2,\bm{k}}U_{\chi2,\bm{k}}e^{i\varphi_{2,\bm{k}}}\tanh r_{2,\bm{k}}-U_{\phi3,\bm{k}}U_{\chi3,\bm{k}}e^{i\varphi_{3,\bm{k}}}\tanh r_{3,\bm{k}},
\notag\\&
Z_{\phi\sigma,\bm{k}}=-U_{\phi1,\bm{k}}U_{\sigma1,\bm{k}}e^{i\varphi_{1,\bm{k}}}\tanh r_{1,\bm{k}}-U_{\phi2,\bm{k}}U_{\sigma2,\bm{k}}e^{i\varphi_{2,\bm{k}}}\tanh r_{2,\bm{k}}-U_{\phi3,\bm{k}}U_{\sigma3,\bm{k}}e^{i\varphi_{3,\bm{k}}}\tanh r_{3,\bm{k}},
\notag\\&
Z_{\chi\sigma,\bm{k}}=-U_{\chi1,\bm{k}}U_{\sigma1,\bm{k}}e^{i\varphi_{1,\bm{k}}}\tanh r_{1,\bm{k}}-U_{\chi2,\bm{k}}U_{\sigma2,\bm{k}}e^{i\varphi_{2,\bm{k}}}\tanh r_{2,\bm{k}}-U_{\chi3,\bm{k}}U_{\sigma3,\bm{k}}e^{i\varphi_{3,\bm{k}}}\tanh r_{3,\bm{k}}.
\label{eq:explicit_Z_to_squeezing_parameters}
\end{align}
Projecting $iZ_{\bm k}'$ onto the principal basis gives the diagonal entries
\begin{align}
\mathcal W_{11,\bm{k}}&=i\Big[(U_{\phi1,\bm{k}}^{*})^{2}Z_{\phi\phi,\bm{k}}'+(U_{\chi1,\bm{k}}^{*})^{2}Z_{\chi\chi,\bm{k}}'+(U_{\sigma1,\bm{k}}^{*})^{2}Z_{\sigma\sigma,\bm{k}}'+2U_{\phi1,\bm{k}}^{*}U_{\chi1,\bm{k}}^{*}Z_{\phi\chi,\bm{k}}'\notag\\
&
~~~~~~~~~~~~~~~~~~~~~~~~~~~~~~~~~~~+2U_{\phi1,\bm{k}}^{*}U_{\sigma1,\bm{k}}^{*}Z_{\phi\sigma,\bm{k}}'+2U_{\chi1,\bm{k}}^{*}U_{\sigma1,\bm{k}}^{*}Z_{\chi\sigma,\bm{k}}'\Big],
\notag\\
\mathcal W_{22,\bm{k}}&=i\Big[(U_{\phi2,\bm{k}}^{*})^{2}Z_{\phi\phi,\bm{k}}'+(U_{\chi2,\bm{k}}^{*})^{2}Z_{\chi\chi,\bm{k}}'+(U_{\sigma2,\bm{k}}^{*})^{2}Z_{\sigma\sigma,\bm{k}}'+2U_{\phi2,\bm{k}}^{*}U_{\chi2,\bm{k}}^{*}Z_{\phi\chi,\bm{k}}'
\notag\\
&~~~~~~~~~~~~~~~~~~~~~~~~~~~~~~~~~~~+2U_{\phi2,\bm{k}}^{*}U_{\sigma2,\bm{k}}^{*}Z_{\phi\sigma,\bm{k}}'+2U_{\chi2,\bm{k}}^{*}U_{\sigma2,\bm{k}}^{*}Z_{\chi\sigma,\bm{k}}'\Big],
\notag\\
\mathcal W_{33,\bm{k}}&=i\Big[(U_{\phi3,\bm{k}}^{*})^{2}Z_{\phi\phi,\bm{k}}'+(U_{\chi3,\bm{k}}^{*})^{2}Z_{\chi\chi,\bm{k}}'+(U_{\sigma3,\bm{k}}^{*})^{2}Z_{\sigma\sigma,\bm{k}}'+2U_{\phi3,\bm{k}}^{*}U_{\chi3,\bm{k}}^{*}Z_{\phi\chi,\bm{k}}'
\notag\\
&~~~~~~~~~~~~~~~~~~~~~~~~~~~~~~~~~~~+2U_{\phi3,\bm{k}}^{*}U_{\sigma3,\bm{k}}^{*}Z_{\phi\sigma,\bm{k}}'+2U_{\chi3,\bm{k}}^{*}U_{\sigma3,\bm{k}}^{*}Z_{\chi\sigma,\bm{k}}'\Big].
\label{eq:explicit_W_diagonal_entries}
\end{align}
The symmetry of the projected matrix leaves three independent off-diagonal entries.
\begin{align}
\mathcal W_{12,\bm{k}}&=i\Big[U_{\phi1,\bm{k}}^{*}U_{\phi2,\bm{k}}^{*}Z_{\phi\phi,\bm{k}}'+U_{\chi1,\bm{k}}^{*}U_{\chi2,\bm{k}}^{*}Z_{\chi\chi,\bm{k}}'
+U_{\sigma1,\bm{k}}^{*}U_{\sigma2,\bm{k}}^{*}Z_{\sigma\sigma,\bm{k}}'
\notag\\
&+(U_{\phi1,\bm{k}}^{*}U_{\chi2,\bm{k}}^{*}+U_{\chi1,\bm{k}}^{*}U_{\phi2,\bm{k}}^{*})Z_{\phi\chi,\bm{k}}'+(U_{\phi1,\bm{k}}^{*}U_{\sigma2,\bm{k}}^{*}
+U_{\sigma1,\bm{k}}^{*}U_{\phi2,\bm{k}}^{*})Z_{\phi\sigma,\bm{k}}'
\notag\\
&+(U_{\chi1,\bm{k}}^{*}U_{\sigma2,\bm{k}}^{*}+U_{\sigma1,\bm{k}}^{*}U_{\chi2,\bm{k}}^{*})Z_{\chi\sigma,\bm{k}}'\Big],
\notag\\
\mathcal W_{13,\bm{k}}&=i\Big[U_{\phi1,\bm{k}}^{*}U_{\phi3,\bm{k}}^{*}Z_{\phi\phi,\bm{k}}'+U_{\chi1,\bm{k}}^{*}U_{\chi3,\bm{k}}^{*}Z_{\chi\chi,\bm{k}}'
+U_{\sigma1,\bm{k}}^{*}U_{\sigma3,\bm{k}}^{*}Z_{\sigma\sigma,\bm{k}}'
\notag\\
&+(U_{\phi1,\bm{k}}^{*}U_{\chi3,\bm{k}}^{*}+U_{\chi1,\bm{k}}^{*}U_{\phi3,\bm{k}}^{*})Z_{\phi\chi,\bm{k}}'+(U_{\phi1,\bm{k}}^{*}U_{\sigma3,\bm{k}}^{*}
+U_{\sigma1,\bm{k}}^{*}U_{\phi3,\bm{k}}^{*})Z_{\phi\sigma,\bm{k}}'\notag\\
&+(U_{\chi1,\bm{k}}^{*}U_{\sigma3,\bm{k}}^{*}
+U_{\sigma1,\bm{k}}^{*}U_{\chi3,\bm{k}}^{*})Z_{\chi\sigma,\bm{k}}'\Big],
\notag\\
\mathcal W_{23,\bm{k}}&=i\Big[U_{\phi2,\bm{k}}^{*}U_{\phi3,\bm{k}}^{*}Z_{\phi\phi,\bm{k}}'+U_{\chi2,\bm{k}}^{*}U_{\chi3,\bm{k}}^{*}Z_{\chi\chi,\bm{k}}'
+U_{\sigma2,\bm{k}}^{*}U_{\sigma3,\bm{k}}^{*}Z_{\sigma\sigma,\bm{k}}'
\notag\\
&+(U_{\phi2,\bm{k}}^{*}U_{\chi3,\bm{k}}^{*}+U_{\chi2,\bm{k}}^{*}U_{\phi3,\bm{k}}^{*})Z_{\phi\chi,\bm{k}}'+(U_{\phi2,\bm{k}}^{*}U_{\sigma3,\bm{k}}^{*}
+U_{\sigma2,\bm{k}}^{*}U_{\phi3,\bm{k}}^{*})Z_{\phi\sigma,\bm{k}}'
\notag\\
&+(U_{\chi2,\bm{k}}^{*}U_{\sigma3,\bm{k}}^{*}+U_{\sigma2,\bm{k}}^{*}U_{\chi3,\bm{k}}^{*})Z_{\chi\sigma,\bm{k}}'\Big].
\label{eq:explicit_W_off_diagonal_entries}
\end{align}
For $s<t$ let $z=K_{st}$. Use $K_{ts}=-z^*$ to obtain $d_t z-d_s z^*=i\mathcal W_{st}$. Multiply by $d_t^*$ and add $d_s$ times the conjugate equation. The result is $(|d_t|^2-|d_s|^2)z=i(d_t^*\mathcal W_{st}-d_s\mathcal W_{st}^*)$. For distinct singular values divide by this difference and substitute into $U'_{Is}=\sum_t U_{It}K_{ts}$ with $K_{ss}=0$.
\begin{align}
&U_{\phi1,\bm{k}}'=-U_{\phi2,\bm{k}}K_{12,\bm{k}}^{*}-U_{\phi3,\bm{k}}K_{13,\bm{k}}^{*},~~~
U_{\phi2,\bm{k}}'=U_{\phi1,\bm{k}}K_{12,\bm{k}}-U_{\phi3,\bm{k}}K_{23,\bm{k}}^{*},~~
\notag\\
&U_{\phi3,\bm{k}}'=U_{\phi1,\bm{k}}K_{13,\bm{k}}+U_{\phi2,\bm{k}}K_{23,\bm{k}},~~~~~
U_{\chi1,\bm{k}}'=-U_{\chi2,\bm{k}}K_{12,\bm{k}}^{*}-U_{\chi3,\bm{k}}K_{13,\bm{k}}^{*},
\notag\\
&U_{\chi2,\bm{k}}'=U_{\chi1,\bm{k}}K_{12,\bm{k}}-U_{\chi3,\bm{k}}K_{23,\bm{k}}^{*},~~~~~
U_{\chi3,\bm{k}}'=U_{\chi1,\bm{k}}K_{13,\bm{k}}+U_{\chi2,\bm{k}}K_{23,\bm{k}},
\notag\\
&
U_{\sigma1,\bm{k}}'=-U_{\sigma2,\bm{k}}K_{12,\bm{k}}^{*}-U_{\sigma3,\bm{k}}K_{13,\bm{k}}^{*},
~~~U_{\sigma2,\bm{k}}'=U_{\sigma1,\bm{k}}K_{12,\bm{k}}-U_{\sigma3,\bm{k}}K_{23,\bm{k}}^{*},
\notag\\&
U_{\sigma3,\bm{k}}'=U_{\sigma1,\bm{k}}K_{13,\bm{k}}+U_{\sigma2,\bm{k}}K_{23,\bm{k}}.
\label{eq:nine_output_rotation_equations}
\end{align}
Each column tracks one principal direction in the original field basis.

\calcsection{Principal squeezing strengths and angles}

Use the solution of \appref{eq:riccati_phiphi} to \appref{eq:riccati_chisigma}. For each column compute $d_s=-u_s^\dagger Zu_s^*$ and combine $Z_{IJ}=Z_{JI}$ before evaluating $r_s=\operatorname{artanh}|d_s|$ and $\varphi_s=\arg d_s$. The resulting expressions are
\begin{align}
r_{1,\bm k}={}&\operatorname{arctanh}\bigg|
\bigg(U_{\phi1,\bm k}^{*}\bigg)^{2}Z_{\phi\phi,\bm k}
+\bigg(U_{\chi1,\bm k}^{*}\bigg)^{2}Z_{\chi\chi,\bm k}
+\bigg(U_{\sigma1,\bm k}^{*}\bigg)^{2}Z_{\sigma\sigma,\bm k}\notag\\
&+2U_{\phi1,\bm k}^{*}U_{\chi1,\bm k}^{*}Z_{\phi\chi,\bm k}
+2U_{\phi1,\bm k}^{*}U_{\sigma1,\bm k}^{*}Z_{\phi\sigma,\bm k}
+2U_{\chi1,\bm k}^{*}U_{\sigma1,\bm k}^{*}Z_{\chi\sigma,\bm k}\bigg|,\notag\\
\varphi_{1,\bm k}={}&\operatorname{Arg}\bigg[
-\bigg(U_{\phi1,\bm k}^{*}\bigg)^{2}Z_{\phi\phi,\bm k}
-\bigg(U_{\chi1,\bm k}^{*}\bigg)^{2}Z_{\chi\chi,\bm k}
-\bigg(U_{\sigma1,\bm k}^{*}\bigg)^{2}Z_{\sigma\sigma,\bm k}\notag\\
&-2U_{\phi1,\bm k}^{*}U_{\chi1,\bm k}^{*}Z_{\phi\chi,\bm k}
-2U_{\phi1,\bm k}^{*}U_{\sigma1,\bm k}^{*}Z_{\phi\sigma,\bm k}
-2U_{\chi1,\bm k}^{*}U_{\sigma1,\bm k}^{*}Z_{\chi\sigma,\bm k}\bigg].
\label{app:bare_squeezing_one}
\end{align}
\begin{align}
r_{2,\bm k}={}&\operatorname{arctanh}\bigg|
\bigg(U_{\phi2,\bm k}^{*}\bigg)^{2}Z_{\phi\phi,\bm k}
+\bigg(U_{\chi2,\bm k}^{*}\bigg)^{2}Z_{\chi\chi,\bm k}
+\bigg(U_{\sigma2,\bm k}^{*}\bigg)^{2}Z_{\sigma\sigma,\bm k}\notag\\
&+2U_{\phi2,\bm k}^{*}U_{\chi2,\bm k}^{*}Z_{\phi\chi,\bm k}
+2U_{\phi2,\bm k}^{*}U_{\sigma2,\bm k}^{*}Z_{\phi\sigma,\bm k}
+2U_{\chi2,\bm k}^{*}U_{\sigma2,\bm k}^{*}Z_{\chi\sigma,\bm k}\bigg|,\notag\\
\varphi_{2,\bm k}={}&\operatorname{Arg}\bigg[
-\bigg(U_{\phi2,\bm k}^{*}\bigg)^{2}Z_{\phi\phi,\bm k}
-\bigg(U_{\chi2,\bm k}^{*}\bigg)^{2}Z_{\chi\chi,\bm k}
-\bigg(U_{\sigma2,\bm k}^{*}\bigg)^{2}Z_{\sigma\sigma,\bm k}\notag\\
&-2U_{\phi2,\bm k}^{*}U_{\chi2,\bm k}^{*}Z_{\phi\chi,\bm k}
-2U_{\phi2,\bm k}^{*}U_{\sigma2,\bm k}^{*}Z_{\phi\sigma,\bm k}
-2U_{\chi2,\bm k}^{*}U_{\sigma2,\bm k}^{*}Z_{\chi\sigma,\bm k}\bigg].
\label{app:bare_squeezing_two}
\end{align}
\begin{align}
r_{3,\bm k}={}&\operatorname{arctanh}\bigg|
\bigg(U_{\phi3,\bm k}^{*}\bigg)^{2}Z_{\phi\phi,\bm k}
+\bigg(U_{\chi3,\bm k}^{*}\bigg)^{2}Z_{\chi\chi,\bm k}
+\bigg(U_{\sigma3,\bm k}^{*}\bigg)^{2}Z_{\sigma\sigma,\bm k}\notag\\
&+2U_{\phi3,\bm k}^{*}U_{\chi3,\bm k}^{*}Z_{\phi\chi,\bm k}
+2U_{\phi3,\bm k}^{*}U_{\sigma3,\bm k}^{*}Z_{\phi\sigma,\bm k}
+2U_{\chi3,\bm k}^{*}U_{\sigma3,\bm k}^{*}Z_{\chi\sigma,\bm k}\bigg|,\notag\\
\varphi_{3,\bm k}={}&\operatorname{Arg}\bigg[
-\bigg(U_{\phi3,\bm k}^{*}\bigg)^{2}Z_{\phi\phi,\bm k}
-\bigg(U_{\chi3,\bm k}^{*}\bigg)^{2}Z_{\chi\chi,\bm k}
-\bigg(U_{\sigma3,\bm k}^{*}\bigg)^{2}Z_{\sigma\sigma,\bm k}\notag\\
&-2U_{\phi3,\bm k}^{*}U_{\chi3,\bm k}^{*}Z_{\phi\chi,\bm k}
-2U_{\phi3,\bm k}^{*}U_{\sigma3,\bm k}^{*}Z_{\phi\sigma,\bm k}
-2U_{\chi3,\bm k}^{*}U_{\sigma3,\bm k}^{*}Z_{\chi\sigma,\bm k}\bigg].
\label{app:bare_squeezing_three}
\end{align}
Differentiate $d_s=-u_s^\dagger Zu_s^*$. Both vector derivatives vanish in this diagonal projection because $K_{ss}=0$. Thus $d_s'=i\mathcal W_{ss}$. Differentiate the polar form to obtain $e^{-i\varphi_s}d_s'=r_s'/\cosh^2r_s+i\varphi_s'\tanh r_s$. Equate real and imaginary parts and expand $\mathcal W_{ss}=iu_s^\dagger Z'u_s^*$ for $r_s>0$.
\begin{align}
r_{s,\bm k}'={}&-\cosh^{2}r_{s,\bm k}
\operatorname{Im}\bigg\{ie^{-i\varphi_{s,\bm k}}\bigg[
\bigg(U_{\phi s,\bm k}^{*}\bigg)^{2}Z_{\phi\phi,\bm k}'
+\bigg(U_{\chi s,\bm k}^{*}\bigg)^{2}Z_{\chi\chi,\bm k}'\notag\\
&+\bigg(U_{\sigma s,\bm k}^{*}\bigg)^{2}Z_{\sigma\sigma,\bm k}'
+2U_{\phi s,\bm k}^{*}U_{\chi s,\bm k}^{*}Z_{\phi\chi,\bm k}'
+2U_{\phi s,\bm k}^{*}U_{\sigma s,\bm k}^{*}Z_{\phi\sigma,\bm k}'\notag\\
&+2U_{\chi s,\bm k}^{*}U_{\sigma s,\bm k}^{*}Z_{\chi\sigma,\bm k}'
\bigg]\bigg\},\notag\\
\varphi_{s,\bm k}'={}&\coth r_{s,\bm k}
\operatorname{Re}\bigg\{ie^{-i\varphi_{s,\bm k}}\bigg[
\bigg(U_{\phi s,\bm k}^{*}\bigg)^{2}Z_{\phi\phi,\bm k}'
+\bigg(U_{\chi s,\bm k}^{*}\bigg)^{2}Z_{\chi\chi,\bm k}'\notag\\
&+\bigg(U_{\sigma s,\bm k}^{*}\bigg)^{2}Z_{\sigma\sigma,\bm k}'
+2U_{\phi s,\bm k}^{*}U_{\chi s,\bm k}^{*}Z_{\phi\chi,\bm k}'
+2U_{\phi s,\bm k}^{*}U_{\sigma s,\bm k}^{*}Z_{\phi\sigma,\bm k}'\notag\\
&+2U_{\chi s,\bm k}^{*}U_{\sigma s,\bm k}^{*}Z_{\chi\sigma,\bm k}'
\bigg]\bigg\},\qquad s=1,2,3.
\label{app:bare_strength_angle_evolution}
\end{align}

At the vacuum the regular complex pairing matrix is evolved instead. 

\calcsection{Krylov complexity and entropy in the principal-pair basis}

Expand each principal exponential in powers of $-d_s\hat c^\dagger_{s,+}\hat c^\dagger_{s,-}$. The two factors $\sqrt{n_s!}$ cancel the Taylor denominator $n_s!$. The coefficient of the joint state is $\prod_s(-d_s)^{n_s}/\cosh r_s$ up to a common phase. Set $q_s=|d_s|^2$. Taking the modulus squared gives $\prod_s(1-q_s)q_s^{n_s}$ with $\sum_{n\ge0}q_s^n=(1-q_s)^{-1}$. Hence
\begin{equation}
    \begin{split}
P_{n_1n_2n_3,\bm k}={}&
\frac{\tanh^{2n_1}r_{1,\bm k}
\tanh^{2n_2}r_{2,\bm k}
\tanh^{2n_3}r_{3,\bm k}}
{\cosh^{2}r_{1,\bm k}\cosh^{2}r_{2,\bm k}
\cosh^{2}r_{3,\bm k}}.
\label{app:bare_occupation_probability}
    \end{split}
\end{equation}
Differentiate the geometric series to obtain $\bar n_s=(1-q_s)q_s\,d(1-q_s)^{-1}/dq_s=q_s/(1-q_s)$. Insert $\langle c_s^\dagger c_t\rangle=\delta_{st}\bar n_s$ into the inverse rotation. Keeping one momentum sign gives
\begin{equation}
    \begin{split}
\langle\hat a_{\phi,\bm k}^{\dagger}\hat a_{\phi,\bm k}\rangle={}&
|U_{\phi1,\bm k}|^{2}\sinh^{2}r_{1,\bm k}
+|U_{\phi2,\bm k}|^{2}\sinh^{2}r_{2,\bm k}
+|U_{\phi3,\bm k}|^{2}\sinh^{2}r_{3,\bm k},\\
\langle\hat a_{\chi,\bm k}^{\dagger}\hat a_{\chi,\bm k}\rangle={}&
|U_{\chi1,\bm k}|^{2}\sinh^{2}r_{1,\bm k}
+|U_{\chi2,\bm k}|^{2}\sinh^{2}r_{2,\bm k}
+|U_{\chi3,\bm k}|^{2}\sinh^{2}r_{3,\bm k},\\
\langle\hat a_{\sigma,\bm k}^{\dagger}\hat a_{\sigma,\bm k}\rangle={}&
|U_{\sigma1,\bm k}|^{2}\sinh^{2}r_{1,\bm k}
+|U_{\sigma2,\bm k}|^{2}\sinh^{2}r_{2,\bm k}
+|U_{\sigma3,\bm k}|^{2}\sinh^{2}r_{3,\bm k}.
\label{app:bare_field_occupations}
    \end{split}
\end{equation}
Sum over $I$ and use $\sum_I|U_{Is}|^2=1$. Differentiate $\bar n_s=\sinh^2r_s$ to obtain $\bar n_s'=\sinh(2r_s)r_s'$. The sum and its derivative are
\begin{equation}
    \begin{split}
C_{{\rm K},\bm k}^{(3)}={}&
\langle\hat a_{\phi,\bm k}^{\dagger}\hat a_{\phi,\bm k}\rangle
+\langle\hat a_{\chi,\bm k}^{\dagger}\hat a_{\chi,\bm k}\rangle
+\langle\hat a_{\sigma,\bm k}^{\dagger}\hat a_{\sigma,\bm k}\rangle\\
={}&\sinh^{2}r_{1,\bm k}
+\sinh^{2}r_{2,\bm k}
+\sinh^{2}r_{3,\bm k},\\
\frac{d C_{{\rm K},\bm k}^{(3)}}{d\eta}={}&
\sinh\bigg(2r_{1,\bm k}\bigg)r_{1,\bm k}'
+\sinh\bigg(2r_{2,\bm k}\bigg)r_{2,\bm k}'
+\sinh\bigg(2r_{3,\bm k}\bigg)r_{3,\bm k}'.
\label{app:bare_pair_complexity}
    \end{split}
\end{equation}

Tracing out the opposite momentum gives $\rho_+=\sum_{\boldsymbol n}P_{\boldsymbol n}|\boldsymbol n\rangle\langle\boldsymbol n|$. Insert $\log P_{\boldsymbol n}=\sum_s[\log(1-q_s)+n_s\log q_s]$ into $-\sum_{\boldsymbol n}P_{\boldsymbol n}\log P_{\boldsymbol n}$. Each geometric sum yields $-\log(1-q_s)-\bar n_s\log q_s=f(\bar n_s)$. Use $f'(y)=\log(1+1/y)$ for $y>0$ to obtain
\begin{align}
S_{{\rm K},\bm k}^{(3)}&=
\cosh^{2}r_{1,\bm k}\log\bigg(\cosh^{2}r_{1,\bm k}\bigg)
-\sinh^{2}r_{1,\bm k}\log\bigg(\sinh^{2}r_{1,\bm k}\bigg)\notag\\
&+\cosh^{2}r_{2,\bm k}\log\bigg(\cosh^{2}r_{2,\bm k}\bigg)
-\sinh^{2}r_{2,\bm k}\log\bigg(\sinh^{2}r_{2,\bm k}\bigg)\notag\\
&+\cosh^{2}r_{3,\bm k}\log\bigg(\cosh^{2}r_{3,\bm k}\bigg)
-\sinh^{2}r_{3,\bm k}\log\bigg(\sinh^{2}r_{3,\bm k}\bigg),
\notag\\
\frac{d S_{{\rm K},\bm k}^{(3)}}{d\eta}&=
\sinh\bigg(2r_{1,\bm k}\bigg)
\log\bigg(\frac{\cosh^{2}r_{1,\bm k}}{\sinh^{2}r_{1,\bm k}}\bigg)
r_{1,\bm k}'+\sinh\bigg(2r_{2,\bm k}\bigg)
\log\bigg(\frac{\cosh^{2}r_{2,\bm k}}{\sinh^{2}r_{2,\bm k}}\bigg)
r_{2,\bm k}'\notag\\
&+\sinh\bigg(2r_{3,\bm k}\bigg)
\log\bigg(\frac{\cosh^{2}r_{3,\bm k}}{\sinh^{2}r_{3,\bm k}}\bigg)
r_{3,\bm k}'.
\label{app:bare_pair_entropy}
\end{align}
Take $0\log0=0$ by continuity. For $C>0$ apply Jensen's inequality to $f''(y)=-1/[y(1+y)]<0$ to obtain $S/N\le f(C/N)$. Write $\bar n_s=p_s C+(1-p_s)0$ and sum $f(\bar n_s)\ge p_sf(C)$ to obtain the lower bound. For at most two nonzero entries take $N=2$ and pad with a zero if necessary. Finally $\sum_s p_s^2\le1$ and $(\sum_s p_s)^2\le N\sum_s p_s^2$ give the bounds on $N_{\rm eff}$.

\calcsection{Instantaneous Lanczos coefficients}
At fixed $\eta$ take $|K_{0,\bm k}\rangle=|0\rangle$, $|K_{-1,\bm k}\rangle=0$ and $b_{0,\bm k}=0$. The vacuum recursion is
\begin{equation}
    \begin{split}
&~~~~~~~~~~~~~~~a_{j,\bm k}=\langle K_{j,\bm k}|
\hat H_{\{\bm k,-\bm k\}}|K_{j,\bm k}\rangle,\\
&|R_{j+1,\bm k}\rangle
=\bigg(\hat H_{\{\bm k,-\bm k\}}-a_{j,\bm k}\bigg)
|K_{j,\bm k}\rangle
-b_{j,\bm k}|K_{j-1,\bm k}\rangle,\\
&b_{j+1,\bm k}
=\sqrt{\langle R_{j+1,\bm k}|R_{j+1,\bm k}\rangle},
\qquad
|K_{j+1,\bm k}\rangle
=\frac{|R_{j+1,\bm k}\rangle}{b_{j+1,\bm k}},
    \end{split}
    \label{eq:three_field_lanczos_recursion}
\end{equation}
where $j$ denotes the Krylov level and $|R_{j+1,\bm k}\rangle$ represents the component orthogonal to the previously generated Krylov states. Its norm determines the transition amplitude to the next level. The conformal-time dependence is implicit in all quantities. The recursion terminates when $b_{j+1,\bm k}=0$.

The trace term cancels in the first Lanczos residual. Only pair creation survives on the vacuum. The nine ordered pair states are orthogonal. The two momentum assignments for each distinct pair of fields give equal squared amplitudes. With the kernels in \appref{app:kernel_definitions} we obtain
\begin{equation}
    \begin{split}
b_{1,\bm k}^2=\mathcal B_{\phi\phi,\bm k}^2+\mathcal B_{\chi\chi,\bm k}^2+\mathcal B_{\sigma\sigma,\bm k}^2+2\bigg(\mathcal B_{\phi\chi,\bm k}^2+\mathcal B_{\phi\sigma,\bm k}^2+\mathcal B_{\chi\sigma,\bm k}^2\bigg).
    \end{split}
    \label{app:bare_first_lanczos}
\end{equation}
For the second step diagonalize the real symmetric $\mathcal B_{\bm k}$ by a common orthogonal rotation of both momentum sectors. Let $\lambda_i$ denote its eigenvalues and write $T_m=\sum_i\lambda_i^m$. With $|1_i\rangle$ denoting one pair in channel $i$, we have $|K_1\rangle=\sum_i\lambda_i|1_i\rangle/\sqrt{T_2}$. The number term shifts the vacuum energy by $2(k+\lambda_i)$ on this state component. Hence $a_1=a_0+2k+2T_3/T_2$. Subtracting $a_1|K_1\rangle$ and $b_1|0\rangle$ leaves
\begin{equation}
\begin{split}
|R_2\rangle&=\frac{2}{\sqrt{T_2}}\bigg[
\sum_i\lambda_i(\lambda_i-T_3/T_2)|1_i\rangle
+\sum_i\lambda_i^2|2_i\rangle+\sum_{i<j}\lambda_i\lambda_j|1_i1_j\rangle\bigg],\\
b_2^2&=4(T_4/T_2-T_3^2/T_2^2)+2T_2+2T_4/T_2 .
\end{split}
\end{equation}
Here $|2_i\rangle$ contains two pairs in one channel. The factor two comes from the two bosonic ladder factors for identical pairs and from the two orderings for distinct pairs. Expanding the traces in the field basis gives

\begin{align}
b_{2,\bm k}^{2}&=2b_{1,\bm k}^{2}+\frac{6}{b_{1,\bm k}^{2}}\bigg\{
\bigg(\mathcal B_{\phi\phi,\bm k}^{2}+\mathcal B_{\phi\chi,\bm k}^{2}
+\mathcal B_{\phi\sigma,\bm k}^{2}\bigg)^{2}+\bigg(\mathcal B_{\chi\chi,\bm k}^{2}
+\mathcal B_{\phi\chi,\bm k}^{2}
+\mathcal B_{\chi\sigma,\bm k}^{2}\bigg)^{2}
\notag\\&+\bigg(\mathcal B_{\sigma\sigma,\bm k}^{2}
+\mathcal B_{\phi\sigma,\bm k}^{2}+\mathcal B_{\chi\sigma,\bm k}^{2}\bigg)^{2}+2\bigg[\mathcal B_{\phi\chi,\bm k}
\bigg(\mathcal B_{\phi\phi,\bm k}+\mathcal B_{\chi\chi,\bm k}\bigg)
+\mathcal B_{\phi\sigma,\bm k}\mathcal B_{\chi\sigma,\bm k}\bigg]^{2}\notag\\
&+2\bigg[\mathcal B_{\phi\sigma,\bm k}\bigg(\mathcal B_{\phi\phi,\bm k}
+\mathcal B_{\sigma\sigma,\bm k}\bigg)+\mathcal B_{\phi\chi,\bm k}
\mathcal B_{\chi\sigma,\bm k}\bigg]^{2}+2\bigg[\mathcal B_{\chi\sigma,\bm k}
\bigg(\mathcal B_{\chi\chi,\bm k}+\mathcal B_{\sigma\sigma,\bm k}\bigg)
\notag\\
&+\mathcal B_{\phi\chi,\bm k}\mathcal B_{\phi\sigma,\bm k}\bigg]^{2}\bigg\}-\frac{4}{b_{1,\bm k}^{4}}\bigg\{\mathcal B_{\phi\phi,\bm k}^{3}+\mathcal B_{\chi\chi,\bm k}^{3}+\mathcal B_{\sigma\sigma,\bm k}^{3}+6\mathcal B_{\phi\chi,\bm k}
\mathcal B_{\phi\sigma,\bm k}\mathcal B_{\chi\sigma,\bm k}\notag\\
&+3\bigg(\mathcal B_{\phi\phi,\bm k}+\mathcal B_{\chi\chi,\bm k}\bigg)
\mathcal B_{\phi\chi,\bm k}^{2}+3\bigg(\mathcal B_{\phi\phi,\bm k}
+\mathcal B_{\sigma\sigma,\bm k}\bigg)\mathcal B_{\phi\sigma,\bm k}^{2}+3\bigg(\mathcal B_{\chi\chi,\bm k}+\mathcal B_{\sigma\sigma,\bm k}\bigg)
\mathcal B_{\chi\sigma,\bm k}^{2}\bigg\}^{2}.
\label{app:bare_second_lanczos}
\end{align}
Use $T_3=\sum_i\mathcal B_{ii}^3+3\sum_{i<j}(\mathcal B_{ii}+\mathcal B_{jj})\mathcal B_{ij}^2+6\mathcal B_{\phi\chi}\mathcal B_{\chi\sigma}\mathcal B_{\sigma\phi}$ and $T_4=\sum_{ij}[(\mathcal B^2)_{ij}]^2$.
Take the positive square root in \appref{app:bare_second_lanczos}. Stop at the vacuum when $T_2=0$.

\calcsection{Operator recursion and unequal-time commutators}

Choose the cosine standing wave $v_I=(v_{I,\bm k}+v_{I,-\bm k})/\sqrt{2}$ and the same combination of momenta in a finite volume. The sine wave evolves independently with identical coefficients. Define $X=\sqrt{k}\,v$, $P=\pi/\sqrt{k}$ and $Y=(X^T,P^T)^T$. With $[X_I,P_J]=i\delta_{IJ}$ the oscillator Hamiltonian and its commutators are
\begin{equation}
    \begin{split}
D&=\mathbb I_3+2\mathcal B_{\bm k}/k,\qquad
\hat H_{\rm cos}=\frac{k}{2}(P^TP+X^TDX),\\
\mathcal L_\eta X&=-ikP,\qquad \mathcal L_\eta P=ikDX,\qquad
\mathcal L_\eta^{2m}X=k^{2m}D^m X .
    \end{split}
\end{equation}
Here the powers refer to a fixed time. The characteristic polynomial of $D$ expresses $D^3$ in terms of $\mathbb I_3,D,D^2$. Hence $\mathcal L_\eta^6O_0$ lies in the span of $O_0,\mathcal L_\eta^2O_0,\mathcal L_\eta^4O_0$ for any linear field seed.

For $D>0$ write $D=R\,\operatorname{diag}(\nu_1^2,\nu_2^2,\nu_3^2)R^T$ with $\nu_s>0$. The frozen vacuum $|g_\eta\rangle$ defines $(A|B)_\eta=\langle g_\eta|\{A^\dagger,B\}|g_\eta\rangle/2$. Stationarity makes $\mathcal L_\eta$ self-adjoint in this product. In the normal coordinates $\widetilde X=R^TX$ each field is $(a_s+a_s^\dagger)/\sqrt{2\nu_s}$. The two terms have eigenvalues $-k\nu_s$ and $k\nu_s$ under $\mathcal L_\eta$. For $u=(1,1,1)^T/\sqrt{3}$ the normalized seed and its spectral weights are
\begin{equation}
    \begin{split}
&O_0=\frac{u^TX}{\sqrt{\sum_s (R^Tu)_s^2/(2\nu_s)}},\quad
\omega_{s,\pm}=\pm k\nu_s,\\
&\rho_{s,\pm}=\frac{(R^Tu)_s^2/\nu_s}{2\sum_t (R^Tu)_t^2/\nu_t},
\quad (O_0|\mathcal L_\eta^m O_0)_\eta
=\sum_{s,\pm}\rho_{s,\pm}\omega_{s,\pm}^m .
    \end{split}
    \label{app:opmeasure}
\end{equation}
Equal weights at opposite frequencies eliminate the diagonal recursion coefficients. Set $h_{-1}=0$ and $h_0=1$. Orthogonalizing successive powers of $\omega$ gives
\begin{equation}
    \begin{split}
&~~~~~~~~~~~g_{j+1}(\omega)=\omega h_j(\omega)-b_j^{\rm op}h_{j-1}(\omega),\\
&(b_{j+1}^{\rm op})^2=\sum_{s,\pm}\rho_{s,\pm}
|g_{j+1}(\omega_{s,\pm})|^2,\quad
h_{j+1}=g_{j+1}/b_{j+1}^{\rm op}.
    \end{split}
\end{equation}
Normalize only for a nonzero residual. With $\mu_m=(O_0|\mathcal L_\eta^mO_0)_\eta$ this gives $(b_1^{\rm op})^2=\mu_2$ and $(b_2^{\rm op})^2=\mu_4/\mu_2-\mu_2$. Six distinct nodes with nonzero weights give $b_6^{\rm op}=0$. Degeneracies or zero weights shorten the chain. For numerical evaluation form the diagonal matrix of the six frequencies and initialize the vector with components $\sqrt{\rho_{s,\pm}}$. At each iteration subtract the projections on all earlier vectors twice and take the Euclidean norm. Check the tridiagonal eigenvalues against $\{\pm k\nu_s\}$.

For the time-dependent problem write $Y(\eta)=M(\eta,\eta_i)Y(\eta_i)$ with $M(\eta_i,\eta_i)=\mathbb I_6$. The Heisenberg equations give
\begin{equation}
    \begin{split}
&M'=k\begin{pmatrix}0&\mathbb I_3\\-D(\eta)&0\end{pmatrix}M,\qquad
J=\begin{pmatrix}0&\mathbb I_3\\-\mathbb I_3&0\end{pmatrix},\\
&[Y_a(\eta),Y_b(\eta_i)]=i(MJ)_{ab}\hat{\mathbb I},\qquad MJM^T=J .
    \end{split}
\end{equation}
Using $JJ^T=\mathbb I_6$ and writing $M_{XX}$ and $M_{XP}$ for the upper blocks gives
\begin{equation}
    \begin{split}
\mathcal D_{\bm k}(\eta)
=-\frac13\sum_{I=1}^3\sum_{b=1}^6
\langle[X_I(\eta),Y_b(\eta_i)]^2\rangle=\frac13\operatorname{Tr}\bigg(M_{XX}M_{XX}^T+M_{XP}M_{XP}^T\bigg).
    \end{split}
    \label{app:response}
\end{equation}
For $M(\eta_i)=\mathbb I_6$ one obtains $\mathcal D_{\bm k}(\eta_i)=1$. Integrate the matrix entries in $n$ by dividing the conformal-time right-hand side by $aH$. Compute the squared norms of the first three rows at each sample and check $MJM^T-J$ against zero.

\subsection*{Acknowledgments}

This work was supported by the National Natural Science Foundation of China under Grant Nos. 12665017, 12665009, and 12265010. Additional support was provided by the Guizhou Provincial Natural Science Foundation under Grant No. 2025YJSKYJJ178, the Natural Science Foundation of Guizhou Minzu University under Grant No. GZMUBS7, the Hunan Provincial Department of Education Project under Grant No. 25B0480, and the Guizhou Provincial Department of Science and Technology under Grant Nos. MS[2025]219 and CXTD[2025]030.

\bibliographystyle{unsrtnat}
\bibliography{refs}

\end{document}